\documentclass[12pt,a4paper]{article}
\usepackage[UKenglish]{babel}
\usepackage{amsmath,amssymb,mathtools}
\usepackage{graphicx}
\usepackage[colorlinks=true,linkcolor=blue,citecolor=blue,urlcolor=blue]{hyperref}
\usepackage[left=2.5cm,right=2.5cm,top=2.5cm,bottom=3cm]{geometry}
\usepackage{float}
\usepackage{enumitem}
\usepackage{xcolor}
\usepackage{microtype}
\usepackage{setspace}
\usepackage{comment}
\numberwithin{equation}{section}
\usepackage[numbers,sort&compress]{natbib}
\allowdisplaybreaks

\newcommand{\RR}{\mathbb{R}}
\newcommand{\Tr}{\mathrm{Tr}}
\newcommand{\VSS}{V_{\rm SS}}
\newcommand{\cVSS}{\check{V}_{\rm SS}}
\newcommand{\hVSS}{\hat{V}_{\rm SS}}
\newcommand{\Vtree}{V_{\rm red}}
\newcommand{\cVred}{\check V_{\rm red}}
\newcommand{\dd}{\mathrm{d}}
\newcommand{\ii}{\mathrm{i}}
\newcommand{\ee}{\mathrm{e}}

\newcommand{\that}{\hat T}
\newcommand{\bhat}{\hat \beta}
\newcommand{\fhat}{\hat f}
\newcommand{\shat}{\hat s}
\newcommand{\cVhat}{\hat c_V}
\newcommand{\HH}{\mathcal H}

\newcommand{\cs}{\check s}
\newcommand{\ccV}{\check c_V}
\newcommand{\Vol}{\mathcal V_d}

\newcommand{\topic}[1]{\par\medskip\noindent\textbf{#1.}\quad}

\newcommand{\imag}{\operatorname{Im}}

\newcommand{\includeorplaceholder}[2]{%
  \IfFileExists{#2}{\includegraphics[width=#1\textwidth]{#2}}{%
    \fbox{\parbox[c][0.32\textheight][c]{0.82\textwidth}{%
      \centering\textbf{Figure placeholder}\\[4pt]%
      Image file not present.\\[2pt]%
      {\small Expected file: \texttt{\detokenize{#2}}}}}}}
\definecolor{chggreen}{RGB}{0,140,0}

\begin{document}
\begin{titlepage}
\begin{center}
\rightline{\small }
\vskip 8 mm
{\large \bf
Unitarity/thermodynamic bounds on\\ Scherk--Schwarz potentials I}
\vskip 11 mm
{\large
Alek Bedroya,$^{a}$
Nicolas Patino,$^{b}$
and Paul J.~Steinhardt$^{b}$
}
\vskip 8 mm
{\small\it
$^{a}$Leinweber Forum for Theoretical Physics, Princeton University, Princeton, NJ 08544, USA\\
\vspace{2mm}
$^{b}$Department of Physics, Princeton University, Princeton, NJ 08544, USA
}
\end{center}

\vskip 10mm
\begin{abstract}
We identify conditions for which the scalar potential of a Scherk--Schwarz compactification with $d\geq3$ noncompact dimensions is related to the thermal free-energy density of the $(d{+}1)$-dimensional parent theory by $\VSS=\beta f$, where $\beta$ is the circumference of the circle and the inverse temperature. We find the relation between the canonically normalized radion field $\rho$ in the Scherk--Schwarz picture and temperature in the thermodynamic picture and argue that it is protected under loop-corrections. Using this relation for real potentials, we find two bounds on the scalar potential along $\rho$ when Wilson-line axions are set to zero: (i) $-\partial_\rho \VSS<c_d\VSS$ and (ii) $\partial_\rho^2\VSS+\tfrac{d+2}{2}c_d\,\partial_\rho\VSS+\tfrac{d}{2}c_d^2\VSS<0$ in $d$-dimensional reduced Planck units with $c_d=2/\sqrt{(d-1)(d-2)}$. The inequalities can be derived either from unitarity or from thermodynamic positivity of entropy and specific heat. We use the inequalities to show that all critical points of the Scherk--Schwarz potential are perturbatively unstable and prove the refined de Sitter conjecture with explicit constants for Scherk--Schwarz compactifications. A corollary is that it is impossible to realize inflation in the Scherk--Schwarz landscape, and dark energy in this corner must be time-varying. Notably, the slope upper bound $c_4=\sqrt{2/3}$ matches the range preferred by current observations. We also show that axions descending from higher-dimensional gauge fields cannot be tachyonic for trivial holonomy and are strictly massive if charge completeness holds. In a companion paper, we extend our work to twisted compactifications and complex potentials, and we show that our results are non-trivially satisfied in weakly-coupled string theory.

\end{abstract}

\end{titlepage}

\tableofcontents
\newpage
\section{Introduction and summary}
\label{sec:intro}

Quantum gravity is usually associated with ultraviolet physics, such as the Planck scale, the string scale, and the regime in which semiclassical black holes cease to exist, whereas a scalar potential appears to govern infrared phenomena such as spacetime curvature, moduli stabilization, dark energy, and vacuum structure. The Swampland program explains why this separation of ultraviolet and infrared physics is too naive: in a theory of quantum gravity, parameters are promoted to dynamical fields, and motion in field space changes not only the value of the scalar potential but also the spectrum of states, the gravitational cutoff, and the validity of the low-energy effective theory \cite{Vafa:2005ui,Ooguri:2006in,ArkaniHamed:2006dz}. Many proposed constraints on scalar potentials, including the de Sitter conjecture, the Trans-Planckian Censorship Conjecture, and related holographic bounds, are deliberately formulated to apply broadly across quantum-gravitational theories \cite{Obied:2018sgi,Ooguri:2018wrx,Bedroya:2019snp,Bedroya:2025holographic,Bedroya:2022tbh,Bedroya:2024zta,Bedroya:2025ltj}. In this work, we take a complementary approach: rather than asking what can be said about every scalar potential, we use the additional microscopic structure available in a specific and controlled corner of the string landscape to derive stronger results.

We focus on Scherk--Schwarz compactifications, where supersymmetry is broken by imposing different boundary conditions for bosons and fermions around a spatial circle \cite{Scherk:1979zr,Rohm:1983aq,Ferrara:1987es,Kounnas:1989dk,Antoniadis:1990ew}. String theory also contains theories that are already nonsupersymmetric in the ultraviolet, including the $SO(16)\times SO(16)$ heterotic string, the $USp(32)$ orientifold, the type $0'B$ orientifold, and more recent asymmetric-orbifold constructions \cite{AlvarezGaume:1986jb,Dixon:1986iz,Sugimoto:1999tx,Sagnotti:1995ga,Sagnotti:1997xm,Baykara:2024nns}. In such theories, however, the supersymmetry-breaking scale and the vacuum energy are typically tied directly to the string scale. Scherk--Schwarz compactifications provide a more conservative setting in which the ultraviolet theory is supersymmetric and the breaking scale is controlled by the circle radius, with supersymmetry restored in the decompactification limit. The question we study is the following: in a Scherk--Schwarz compactification, how much freedom is there in choosing the form of the lower-dimensional potential for the radion and the Wilson-line axions of the circle? Although supersymmetry breaking provides our main motivation and application, none of our arguments assume supersymmetry or string theory: everything below applies to any unitary theory compactified on a circle with periodic bosons and antiperiodic fermions.

The key idea is a simple correspondence. For $d\geq 3$ noncompact dimensions, the Euclidean geometry used to compute the lower-dimensional potential associated with a spatial Scherk--Schwarz circle of circumference $\beta$, namely $\RR^d \times S^1_\beta$ with antiperiodic fermion boundary conditions around $S^1_\beta$, is the same Euclidean geometry used to define a thermal partition function at temperature $T=\beta^{-1}$.  Consequently, the one-particle-irreducible (1PI) effective Scherk--Schwarz potential $\VSS$ is related to the free energy density $f$ of the $(d{+}1)$-dimensional theory at temperature $T$ by
\begin{equation}
\VSS(\rho,\phi)=\beta f(T,\phi), \qquad \rho=\sqrt{\frac{d-1}{d-2}}\log\left(\beta M_{d+1}\right)
\label{eq:intro-Vbetaf}
\end{equation}
where $\rho$ is the canonically normalized radion, chosen so that increasing $\rho$ increases the circle size and decreases the temperature; $\phi^i$ denote the remaining moduli; and $M_{d+1}$ is the reduced Planck mass in $d+1$ dimensions. Similarly, Wilson-line axions $a^I$ arising from the higher-dimensional gauge fields around the circle correspond to imaginary chemical potentials $\mu^I$ in the grand-canonical ensemble, 
\begin{equation}
    \VSS(\rho,\phi,a)=\beta\,f(T,\phi,\mu) , \qquad \mu^I = \frac{ia^I}{\beta}.
\end{equation}
We refer to these identities as the Scherk--Schwarz/thermodynamic correspondence.

Away from the large-radius regime, the radius of the compactified dimension is not an a priori observable of the lower-dimensional theory, and we define the circumference $\beta$ through the canonically normalized radion by the relation in \eqref{eq:intro-Vbetaf}, normalized at large radius, where the Kaluza--Klein masses make it sharp. We show that local higher-dimensional corrections do not change this relation, that loop corrections to the kinetic term of the radion can be moved into terms with four or more derivatives, and that the definition passes a calibration on an exact background with a known temperature: the reduction of Minkowski space written in polar coordinates, whose temperature is the Unruh temperature.

Using either the Scherk--Schwarz/thermodynamic correspondence or the unitarity of the higher-dimensional theory, we can derive constraints on the Scherk--Schwarz potential. We find three inequalities that apply wherever the effective potential is real and Wilson-line axions are set to zero. Passing to the $d$-dimensional Einstein frame, the first two are the slope and curvature bounds
\begin{equation}
\partial_{\rho}\VSS>- c_d\,\VSS ,
\qquad
\partial_{\rho}^2\VSS+\frac{d+2}{2}c_d\,\partial_\rho\VSS+\frac d2c_d^2\,\VSS<0 ,
\label{eq:intro-bounds}
\end{equation}
in $d$-dimensional Planck units, with
\begin{equation}
    c_d = \frac{2}{\sqrt{(d-1)(d-2)}} = \frac{2\alpha_d}{d-2}, \qquad \alpha_d = \sqrt{\frac{d-2}{d-1}},
\end{equation}
and the third is the positive definiteness of the mass matrix of the Wilson-line axions $a^I$ of the circle at trivial holonomy,
\begin{equation}
\left.\frac{\partial^2\VSS}{\partial a^I\partial a^J}\right|_{a=0}\succ0 .
\label{eq:intro-axion-bound}
\end{equation}
None of these is a generic de Sitter-type bound. They are sharp statements about the directions in field space that control the size and the holonomies of the Scherk--Schwarz circle.

We give two independent derivations of these inequalities, the first from thermodynamics and the second from unitarity. The thermodynamic derivation uses the correspondence to obtain identities relating the potential to the entropy density $s$, specific heat $c_V$, and charge susceptibility $\chi$ of the parent thermal ensemble,
\begin{equation}
\begin{gathered}
\partial_{\rho}\VSS
=
-c_d\,\VSS+\alpha_d\, s,
\qquad
\partial_{\rho}^2\VSS+\frac{d+2}{2}c_d\,\partial_\rho\VSS+\frac d2c_d^2\,\VSS=-\alpha_d^2\,c_V,
\\
\left.\frac{\partial^2\VSS}{\partial a^I\partial a^J}\right|_{a=0}=\frac{\chi_{IJ}}{\beta},
\end{gathered}
\label{eq:intro-identities}
\end{equation}
where $s$, $c_V$, and $\chi$ are measured in the lower-dimensional Einstein-frame units used for the potential. The three inequalities then follow from positivity of entropy, specific heat, and charge susceptibility. 

The unitarity derivation uses only the Euclidean path integral $Z(\beta,\phi)$ and reflection positivity. The path integral on a cylinder of length $s_i$, with both of its ends left open, prepares a state $|\Psi_{s_i}\rangle$, and gluing two such cylinders closes the circle, $Z(s_i+s_j)=\langle\Psi_{s_i}|\Psi_{s_j}\rangle$. Reflection positivity therefore implies that the inner products of these states form a positive-semidefinite matrix, $\sum_{i,j}\overline{c_i}c_jZ(s_i+s_j)\geq0$ for any complex $c_i$, which requires neither a trace nor a factorized Hilbert space. It implies the log-convexity of $Z(\beta,\phi)$ and the positivity of the charge-sector decomposition of $Z(\beta,\phi,a)$, neither of which depends on the normalization of $Z$, so they apply also when the algebra of observables is of type II or III. The slope bound requires in addition a trace that counts every state with weight one, which exists at finite volume, and we derive all three inequalities at finite volume before taking the infinite-volume limit, in which they become inequalities between densities. That two derivations of such different origin, unitarity and thermodynamics, give the same inequalities increases our confidence in them.

We then rephrase the unitarity argument in two ways that are easier to understand and more intuitive. The first stays within the Euclidean path integral: reflection positivity makes the kernel of the Euclidean evolution along the circle a positive operator, cutting and gluing circles gives the composition law $K_{\beta_1+\beta_2}=K_{\beta_1}K_{\beta_2}$, and closing the circle with a diagonal contraction gives the replica inequality $Z(n\beta,\phi)\leq Z(\beta,\phi)^n$, and with it the slope bound, in a single step. The second uses the Hilbert space of a unitary Lorentzian theory and no path integral at all, so it applies to any real perturbative 1PI effective action that describes unitary time evolution, in the sense made precise in Section~\ref{subsec:pfromnp}.

Let us comment more carefully on the regime of validity of our inequalities. For some regions of field space, the thermal partition function and the effective potential can formally diverge. In these cases, a corresponding canonical ensemble description does not exist. For example, this divergence can be due to the loop contribution of a tachyon. Even though the potential can be made finite using analytic continuation, the resulting potential is necessarily complex, which is why we emphasize the reality of the potential. When the potential is real, the canonical ensemble used by our thermodynamic arguments exists, and our bounds apply. We will study the applicability of our bounds to complex potentials in the companion paper~\cite{PartII}. Note that, at a given order in perturbation theory, the potential may be both tachyonic and real. It is only at higher-loop order that the tachyon renders the potential complex. Therefore, our bounds apply to real perturbative effective potentials that describe unitary dynamics, which may or may not be tachyonic. 

For example, the one-loop potential is the free energy of the free gas of the tree-level spectrum, and hence itself the logarithm of a positive trace, even where its own curvature makes the radion tachyonic. More precisely, if $g$ is a coupling that organizes the perturbative expansion, the perturbative states around a homogeneous semiclassical state are those that can be reached from it by processes whose Euclidean action is polynomially bounded as $g\to0$, which excludes non-perturbative processes such as the creation of solitons or tunneling. They span a perturbative Hilbert space, smaller than the full one, and the perturbative potential is the potential of the thermal ensemble over this Hilbert space, whose asymptotic expansion in $g$ is the perturbative series. The perturbative potential is therefore itself the logarithm of a positive thermal trace, and it obeys the bounds for the same reason as the exact potential. These are statements about this function, and not about the individual coefficients of its asymptotic expansion.

The inequalities have immediate consequences for the shape of the potential. At large radius, the potential is the dimensional reduction of the parent vacuum energy, which marginally violates the slope bound, plus the Casimir contribution of the Scherk--Schwarz circle. The bounds force the latter to be negative and steeper than the former. Trusting the two leading terms of this expansion when the parent vacuum energy is positive, the potential has a maximum at a computable radius. 

More generally, we integrate the two bounds. The result is that any positive potential followed towards smaller radius must reach a local maximum along the radion direction within a bounded radion distance, as long as the potential remains real. At that maximum, the radion is tachyonic. The companion paper~\cite{PartII} shows that there is one other possibility: at sufficiently small radius, a tachyonic state may appear that only exists in the compactified theory, and which in top-down string examples we identify with the winding tachyon of the Hagedorn transition. The potential is no longer real where it appears, and the integrated bounds no longer apply. We also show that positivity of the specific heat is the stronger of the two radion inequalities since the entropy is the integral of $c_V/T$ from zero temperature. 

Now let $\rho=\rho_c$ be a radion critical point, $\partial_\rho\VSS(\rho_c)=0$. Evaluated at $\rho_c$, the identities \eqref{eq:intro-identities} give
\begin{equation}\label{eq:intro-critical}
\VSS(\rho_c)
=
\frac{d-2}{2}\,s(\rho_c)
>0,
\qquad
\partial_{\rho}^2\VSS(\rho_c)
=
-\frac{d-2}{d-1}\,c_{V}(\rho_c)
-
\frac{d}{d-1}\,s(\rho_c)
<0 .
\end{equation}
Thus, a critical point of a real Scherk--Schwarz potential is tachyonic in the radion direction, and a critical point at which the potential is complex is always unstable in some direction, since the imaginary part of a potential is the signal of a tachyon in one of the fields that enter its computation. Within the class of theories to which our arguments apply, the Scherk--Schwarz corner of the landscape therefore contains no perturbatively stable vacuum. 

The class is the following: the parent theory must admit an off-shell formulation around a Minkowski background, so its free energy, and the Scherk--Schwarz potential, are defined as functions of the constant backgrounds, even where those backgrounds do not solve the equations of motion. Quantum field theories coupled to gravity in the effective-theory sense have such a formulation. So do string theories on backgrounds of the form $\RR^{1,d}\times M$ with $M$ a Calabi--Yau or other Ricci-flat manifold, for which string field theory provides the off-shell 1PI effective action. This formulation also holds, at present perturbatively, in the presence of fluxes. String theories whose internal manifold is curved, such as $AdS_5\times S^5$, have no worldsheet description around $\RR^{1,d}\times S^5$ and are not covered. This distinction, developed in the companion paper~\cite{PartII}, separates anti-de Sitter vacua of the KKLT type~\cite{Kachru:2003aw}, which arise from a scalar potential defined around Minkowski space, from anti-de Sitter vacua of the Freund--Rubin type~\cite{Freund:1980xh,Maldacena:1997re}, which do not; only theories of the first kind are within reach of our arguments. The conclusion is complementary to recent work finding isolated critical points in Scherk--Schwarz compactifications of M-theory by using the unbroken duality group and fixed points in moduli space \cite{Baykara:2026jzs}. Whenever such a critical point admits the real Scherk--Schwarz/thermodynamic interpretation, the radion component of its Hessian is negative.

The bounds also have direct implications for cosmology. Dark energy in the Scherk--Schwarz corner cannot be a cosmological constant; it must be time-varying. For $\VSS>0$, the slope bound gives $|\partial_\rho\VSS|/\VSS<c_4=\sqrt{2/3}\simeq0.82$, which is precisely the upper end of the range of slopes preferred by recent fits of evolving dark energy and fading dark matter to the DESI data~\cite{DESI2025,Bedroya:2025fwh}, in which the rolling field is naturally the radion of a mesoscopic extra dimension~\cite{Montero:2022prj}; the same identification does not, however, account for the small preferred value of the coupling of the dark-matter mass to the rolling field, as we discuss. The radion cannot be the inflaton: the observed spectral tilt and the upper bound on the tensor-to-scalar ratio require a slow-roll parameter $|\eta|\lesssim0.02$, whereas the curvature bound forces $\eta<-1.17$ for $d=4$. If inflation proceeds along another direction of field space, its overlap with the radion must be tuned small, and the tachyonic radion terminates inflation after $\mathcal O(10)$ e-folds, when its quantum fluctuations have grown to Planckian size, unless both they and its initial displacement are tuned away. The curvature bound proves the refined de Sitter conjecture~\cite{Ooguri:2018wrx,Garg:2018reu} along the radion direction with explicit constants in the single-inequality form that was anticipated in~\cite{Andriot:2018mav,Andriot:2018wzk}, and the slope bound proves the Anti-Trans-Planckian Censorship Conjecture~\cite{Andriot:2022xjh} bound for negative potentials in the interior of moduli space. 

The rest of the paper is organized as follows. Section~\ref{sec:thermal-ss} establishes the Scherk--Schwarz/thermodynamic correspondence and the Einstein-frame dictionary. Section~\ref{sec:temperature} defines the radius, and with it the temperature, away from the large-radius regime, specifies the direction of the radion when there are other moduli, and tests the definition against local higher-dimensional corrections, loop corrections, the reduction of Minkowski space in polar coordinates, and Euclidean black holes. Section~\ref{sec:bounds} derives the three bounds from thermodynamics and then from unitarity, first using only the inner products of states prepared by the Euclidean path integral, which also applies to type II and III algebras, and then rephrasing this argument within the Euclidean path integral and in the Hilbert space; it then shows that the perturbative potential is the potential of the thermal ensemble over the perturbative Hilbert space, for which the bounds are strict. Here, we also show that positivity gives no inequalities on higher derivatives of the potential in infinite volume, and we prove that the bounds do not generally apply outside the Scherk--Schwarz corner. Section~\ref{sec:lowT} analyzes the low-temperature structure of the potential. Section~\ref{sec:implications} shows that every critical point of a real Scherk--Schwarz potential is unstable and works out the implications for dark energy, inflation, and the Swampland conjectures, and Section~\ref{sec:conclusions} concludes. Appendix~\ref{app:potentials} reviews the different notions of effective potential and explains why they can be computed in an off-shell Minkowski background, and Appendix~\ref{app:reduction} collects the dimensional-reduction formulas. 

Throughout this paper, we assume that the effective potential is real. In a companion paper~\cite{PartII}, we classify the tachyons that can appear in Scherk--Schwarz theories and consider the complex potentials that result from regulating their infrared divergences. When the only tachyons are the radion and the massless scalars of the parent, we extend the bounds to the real part of such complex potentials, under the assumption that, on scales much shorter than the Hubble scale, the thermal state of the parent theory is described by a microscopic thermal ensemble. Then, we verify the bounds for the one-loop potentials of the heterotic, type IIA, and type IIB string
theories, and we track the potentials through the Hagedorn transition. Finally, we examine the generalizations to other spin structures, twisted circles, and more general internal geometries.

\section{The Scherk--Schwarz/thermodynamic correspondence}
\label{sec:thermal-ss}

\subsection{The Euclidean identity}
\label{subsec:thermal-ss-correspondence}

Consider a consistent $(d{+}1)$-dimensional theory on $\RR^{1,d}$ with $d\geq3$ and moduli $\phi^i$. Suppose we compactify a spatial coordinate $y$ with circumference $\beta$, imposing Scherk--Schwarz boundary conditions \cite{Scherk:1979zr,Rohm:1983aq}
\begin{equation}
\Phi(y+\beta)=+\Phi(y), \qquad \Psi(y+\beta)=-\Psi(y)
\label{eq:ss-bc}
\end{equation}
for bosons $\Phi$ and fermions $\Psi$. For constant backgrounds, the Euclidean effective action of the lower-dimensional theory is the spacetime volume times the effective potential. Thus, the lower-dimensional effective potential $\VSS$ is defined by the Euclidean path integral on $\RR^d\times S^1_\beta$,
\begin{equation}
\exp\!\bigl[-\Vol\,\VSS(\beta,\phi)\bigr] = \int_{\substack{\text{bosons periodic}\\ \text{fermions antiperiodic}}} \mathcal D\Phi\,\mathcal D\Psi\; \exp\!\Bigl[ -S_E\left[\Phi,\Psi;\RR^d\times S^1_\beta\right] \Bigr],
\label{eq:ss-potential-definition}
\end{equation}
where $\Vol$ is the regulated volume of the $d$-dimensional Euclidean spacetime. 

Now consider instead the Lorentzian higher-dimensional theory at temperature $T$, this time with no spatial compactification. Its canonical thermal partition function is
\begin{equation}
Z(\beta,\phi) = \Tr\,\ee^{-\beta H(\phi)} = \exp\!\bigl[-\beta\,\Vol\,f(T,\phi)\bigr], \qquad T=\beta^{-1},
\label{eq:thermal-partition-function}
\end{equation}
where now $\Vol$ is the noncompact spatial volume, and the second equality defines the free-energy density $f$. In the Euclidean description~\cite{LaineVuorinen}, the thermal path integral is evaluated on $S^1_\beta\times\RR^d$, with bosons periodic and fermions antiperiodic around the Euclidean thermal circle,
\begin{equation}
Z(\beta,\phi) = \int_{\substack{\text{bosons periodic}\\ \text{fermions antiperiodic}}} \mathcal D\Phi\,\mathcal D\Psi\; \exp\!\Bigl[ -S_E\left[\Phi,\Psi;S^1_\beta\times\RR^d\right] \Bigr].
\label{eq:thermal-path-integral}
\end{equation}
The antiperiodicity of the fermions is not an additional input. It is what the trace over a Fock space of fermions produces when written as a path integral over Grassmann variables, as we review in Section~\ref{subsec:unitarity-bounds}. Once the theory has been continued to Euclidean signature, the local path integral does not distinguish whether the circle was originally temporal or spatial.  What matters is the Euclidean geometry and the spin structure around the circle.

The Euclidean manifolds and boundary conditions in \eqref{eq:thermal-path-integral} and \eqref{eq:ss-potential-definition} are identical. Therefore,
\begin{equation}
\boxed{ \VSS(\rho,\phi)=\beta\,f(T,\phi) }\,, \qquad \rho=\sqrt{\frac{d-1}{d-2}}\log\left(\beta M_{d+1}\right),
\label{eq:Veqbetaf}
\end{equation}
where $\rho$ is the canonically normalized radion and $M_{d+1}$ is the reduced Planck mass in $d+1$ dimensions. The factor of $\beta$ has a simple origin: in the thermal interpretation, the extensive variable is the full Euclidean volume $\beta\Vol$ of $S^1_\beta\times\RR^d$, whereas in the compactification interpretation it is the volume $\Vol$ of the noncompact directions alone. The potential is the free-energy density integrated over the circle. If one writes the circle radius as $R$, then $\beta=2\pi R$. Note that we do not assume a dynamical origin for the thermal state. In fact, such a state is challenging to create using cosmological evolution, since gravity does not interact strongly enough to reach thermal equilibrium on cosmological time scales. However, that does not affect the validity of our arguments. We simply consider the state with a thermal distribution to be our initial condition.

The same identity holds in the presence of Wilson-line axions and chemical potentials. Consider a consistent $(d{+}1)$-dimensional theory on $\mathbb{R}^{1,d}$ that has a gauge symmetry with commuting (Cartan) generators $Q_I$. Again, we compactify a spatial coordinate $y$ on a Scherk--Schwarz circle with circumference $\beta$. Suppose there is a constant background gauge field $A^I_y$ around the circle. A constant field is pure gauge locally but has holonomy $\Omega_y=\ee^{\ii a^IQ_I}$ around the Scherk--Schwarz circle, where $a^I =\beta  A^I$. A gauge transformation with parameter $\lambda=-a^Iy/\beta$ removes the field locally and trades it for the twisted boundary conditions
\begin{equation}
\Phi_q(y+\beta)=\ee^{\ii a^Iq_I}\Phi_q(y), \qquad \Psi_q(y+\beta)=-\ee^{\ii a^Iq_I}\Psi_q(y)
\end{equation}
for bosons and fermions of charge $q_I$, respectively. The same twisted boundary condition is produced by inserting the operator $\ee^{\ii a^IQ_I}$ into the trace, so the Scherk--Schwarz potential is given by
\begin{align}
\exp\!\bigl[-\Vol\,\VSS(\rho,\phi,a)\bigr]&=\int_{\substack{\Phi_q(y+\beta)=\ee^{\ii a^Iq_I}\Phi_q(y)\\ \Psi_q(y+\beta)=-\ee^{\ii a^Iq_I}\Psi_q(y)}} \mathcal D\Phi\,\mathcal D\Psi\; \exp\!\Bigl[ -S_E\left[\Phi,\Psi;\RR^d\times S^1_\beta\right] \Bigr]\nonumber\\
&=\Tr\Bigl[\ee^{\ii a^IQ_I}\,\ee^{-\beta H(\phi)}\Bigr]=\Tr\Bigl[\ee^{-\beta H(\phi)+\ii a^I Q_I}\Bigr],
\label{eq:Veqbetaf-holonomy}
\end{align}
where $a^I$ are the dimensionless Wilson-line axions that result from dimensional reduction of the higher-dimensional gauge fields around the Scherk--Schwarz circle.

Similarly, the grand-canonical partition function for the Lorentzian higher-dimensional theory at temperature $T$ is given by 
\begin{equation}
    Z_\text{gc}(\beta,\phi,\mu)=\Tr\Bigl[\ee^{-\beta (H(\phi)-\mu^I Q_I)}\Bigr]=\exp\!\bigl[-\beta\,\Vol\,f(T,\phi,\mu)\bigr].
    \label{eq:Zgc}
\end{equation}
The traces \eqref{eq:Veqbetaf-holonomy} and \eqref{eq:Zgc} are equivalent when 
\begin{equation}
    \beta\mu^I=\ii a^I.
\end{equation}
Thus, the Scherk--Schwarz/thermodynamic correspondence identity extends to 
\begin{equation}
\boxed{ \VSS(\rho,\phi,a)=\beta\,f(T,\phi,\mu) }\,, \qquad \mu^I = \frac{ia^I}{\beta},
\label{eq:Veqbetaf_gc}
\end{equation}
where the dimensionless Wilson-line axions $a^I$ correspond to imaginary chemical potentials $\mu^I$. The chemical potentials, like the temperature, are set by the asymptotic values of the axions and radion; the path integral includes fluctuations of these fields of compact support, but not a sum over their asymptotic values, and the potential defined by \eqref{eq:ss-potential-definition} and \eqref{eq:Veqbetaf-holonomy} is a function of those asymptotic values.

The correspondence above treats the free-energy density and the Scherk--Schwarz potential as quantities computed on the same Minkowski reference background. This raises two related questions. What becomes of the correspondence if the higher-dimensional theory does not admit a static Minkowski background? Even when the parent theory does admit such a background, how should the lower-dimensional potential be defined beyond one loop if the generated potential backreacts on the geometry and causes the radion to roll? In both cases, the Minkowski background used for the Wick rotation does not solve the full equations of motion. The thermal free energy has the same status: a homogeneous thermal state has pressure $p=-f$ and energy density $\varepsilon=f+Ts$, so its stress tensor sources the higher-dimensional Einstein equations, and hot Minkowski space is not an exact static solution.

One might instead attempt to compute the free energy directly from a Euclidean continuation of the backreacted cosmological solution. A generic time-dependent homogeneous spacetime, however, does not admit a simple real Wick rotation. For example,
\begin{equation}\dd s_L^2=-\dd t^2+a^2(t)\dd\mathbf x^2\qquad\longrightarrow\qquad \dd s_E^2=\dd t_E^2+a^2(-\ii t_E)\dd\mathbf x^2,\label{eq:FRW-wick-rotation}\end{equation}
and $a(-\ii t_E)$ is generally complex. Complex metrics can sometimes define admissible saddles, but additional conditions are required to specify an acceptable integration cycle \cite{Kontsevich:2021dmb,Witten:2021nzp}. Furthermore, an arbitrary FRW solution does not admit a double Wick rotation that turns it into a static zero-temperature Scherk--Schwarz compactification.

As we explain below, we do not need to consider the time-dependent background at all. Instead, the resolution is that both sides of \eqref{eq:Veqbetaf} and \eqref{eq:Veqbetaf_gc} are the 1PI effective action evaluated on a constant background, an off-shell quantity that is defined without solving the equations of motion. Its definition, the distinction between the non-perturbative and the perturbative 1PI potentials, and the reason why both can be computed in an off-shell Minkowski background, are reviewed in Appendix~\ref{app:potentials}. String field theory provides a precise ultraviolet-complete prescription for the string case, as explained in the companion paper~\cite{PartII}. Both the Scherk--Schwarz potential and the free energy are computed on a Minkowski background, with the classical response of the metric to the quantum stress tensor postponed. This does not mean that gravity has been omitted from the calculation. Gravitons and all other states run in the loops that contribute to $\VSS$ and $f$; what is postponed on both sides is the same backreaction.

Thus, the identity \eqref{eq:Veqbetaf} is a statement about one Euclidean quantity read in two ways, and it holds whenever that quantity can be computed. If the theory admits a loop or genus expansion around a Minkowski background, both sides are computed from the same integrand at every order, so
\begin{equation}
\VSS^{(n)}(\rho,\phi)=\beta f^{(n)}(T,\phi)\qquad\text{for every }n .
\label{eq:order-by-order}
\end{equation}
This is an asymptotic expansion in the coupling that organizes the loop or genus expansion. In Section~\ref{subsec:pfromnp}, we show that the function of which it is the asymptotic expansion, the perturbative potential, is the potential of a thermal ensemble over the perturbative states, so that the bounds below apply to it, rather than to the individual coefficients $\VSS^{(n)}$. If the Euclidean path integral exists non-perturbatively, so does \eqref{eq:Veqbetaf}. What is needed on both sides is that the potential and the free energy be calculable around a Minkowski background.

The Scherk--Schwarz/thermodynamic correspondence is not, by itself, an assumption of weak coupling, large radius, or supersymmetry. The nontrivial question is instead when $f = \beta^{-1}\VSS$ can be interpreted as the thermodynamic free-energy density of an ordinary canonical ensemble, one with a convergent thermal partition function. Since nonzero Wilson-line axions $a^I$ correspond to imaginary chemical potentials $\beta\mu^I=\ii a^I$, the partition function $Z_\text{gc}$ only describes a stable grand-canonical ensemble at $a^I=0$, where the chemical potential is real. The point $a^I=0$ is thus special for Wilson-line axions because, for this field value, higher-dimensional gauge fields are turned off.  

Alternatively, a thermal interpretation may not exist when the partition function diverges. After regulating ultraviolet, infinite-volume, and massless mode divergences in the Euclidean path integral, the only remaining source of divergence is when the lower-dimensional theory has a tachyon.\footnote{For the purposes of our discussion, we assume that a well-defined prescription to calculate the Euclidean path integral exists (see~\cite{Gross:1982cv,Marolf:2022ntb} for the discussion of negative modes).} Since tachyonic divergences necessarily contribute an imaginary component to the potential, the partition function $Z(\beta_0,\phi_0)$ is convergent whenever the potential $\VSS$ is real and finite in an open neighborhood around the point $(\rho_0, \phi_0)$ in field space. Equivalently, when the effective action expanded around a mean field value is real, all derivatives of the potential are real, so we know the path integral here converges. 

Thus, wherever the potential is real and Wilson-line axions are set to zero, the corresponding free-energy density $f=\beta^{-1}\VSS$ admits the ordinary canonical-ensemble interpretation. In this regime, we define
\begin{equation}
s = -\left.\frac{\partial f}{\partial T}\right|_{\phi}, \qquad \varepsilon = f+Ts, \qquad {c_V} = \left.\frac{\partial \varepsilon}{\partial T}\right|_{\phi} = T\left.\frac{\partial s}{\partial T}\right|_{\phi} = -T\left.\frac{\partial^2 f}{\partial T^2}\right|_{\phi},
\label{eq:s-rho-cv-def}
\end{equation} 
where derivatives are taken with respect to fixed moduli $\phi^i$. Here, $s$ is the entropy density, $\varepsilon$ is the energy density, and $c_V$ is the specific heat density. Throughout this paper, we use \eqref{eq:Veqbetaf} and \eqref{eq:Veqbetaf-holonomy} to derive thermodynamic bounds that apply only where the potential is real and $a=0$; the classification of the ways in which the potential can become complex, the extension of our results to some of them, and generalizations to nontrivial holonomy are the subject of the companion paper~\cite{PartII}.

\subsection{Einstein-frame dictionary}
\label{subsec:frames}

We now translate the identity $\VSS=\beta f$ into the $d$-dimensional Einstein frame.  This step is essential because stability of the Scherk--Schwarz compactification is a statement about the lower-dimensional radion potential, and because the identity \eqref{eq:Veqbetaf} relates quantities with different mass dimensions: $f$ has dimension $d+1$, and $\VSS$ has dimension $d$. The derivations of the reduction formulas quoted here are collected in Appendix~\ref{app:reduction}.

Let $M_{d+1}$ and $M_d$ denote the reduced Planck masses in $(d{+}1)$ and $d$ spacetime dimensions.  Reducing the $(d{+}1)$-dimensional Einstein--Hilbert action $\frac{M_{d+1}^{d-1}}{2}\int\dd^{d+1}x\sqrt{-g}\,R$ on a circle of physical circumference $\beta$ and comparing with the $d$-dimensional Einstein--Hilbert action $\frac{M_d^{d-2}}{2}\int\dd^dx\sqrt{-g}\,R$ gives
\begin{equation}
\boxed{ M_d^{d-2} = M_{d+1}^{d-1}\beta = M_{d+1}^{d-1}T^{-1} }\, .
\label{eq:planck-relation}
\end{equation}
It is useful to define dimensionless higher-dimensional thermodynamic variables,
\begin{equation}
\that \equiv \frac{T}{M_{d+1}} = \hat \beta^{-1}, \qquad \fhat \equiv \frac{f}{M_{d+1}^{d+1}}, \qquad \shat \equiv \frac{s}{M_{d+1}^{d}}, \qquad {\hat{c}_V} \equiv \frac{{c_V}}{M_{d+1}^{d}},
\label{eq:dimensionless-definitions}
\end{equation}
where the thermal quantities are normalized using the higher-dimensional Planck scale $M_{d+1}$. By contrast, $\VSS$ should be normalized by the lower-dimensional Planck scale because it is the Einstein-frame potential of the $d$-dimensional theory and gravitational stability is naturally formulated in that frame. We therefore define
\begin{equation}
\cVSS \equiv \frac{\VSS}{M_d^d}.
\label{eq:Udef}
\end{equation}
From \eqref{eq:planck-relation},
\begin{equation}
    M_d^d = M_{d+1}^{d}\,\that^{-d/(d-2)}.
\end{equation}
Using $\VSS=\beta f=M_{d+1}^{d}\,\that^{-1}\fhat$ and dividing by $M_d^d$, we find
\begin{equation}
\boxed{ \cVSS = \fhat\,\that^{2/(d-2)} } \,.
\label{eq:U-boxed}
\end{equation}
The factor $\that^{2/(d-2)}$ is precisely the Weyl-rescaling factor that converts the higher-dimensional free-energy density into the $d$-dimensional Einstein-frame potential.

Next we identify the canonically normalized radion.  A convenient Einstein-frame metric ansatz is
\begin{equation}
\dd s_{d+1}^2 = \ee^{-c_d\rho}\, \tilde g_{\mu\nu}\dd x^\mu\dd x^\nu + \ee^{2\alpha_d\rho}\dd y^2,
\qquad y\sim y+M_{d+1}^{-1},
\label{eq:metric-ansatz}
\end{equation}
where $\tilde g_{\mu\nu}$ is the $d$-dimensional Einstein-frame metric, the physical circumference is $\beta=M_{d+1}^{-1}\ee^{\alpha_d\rho}$, and
\begin{equation}
\alpha_d \equiv \sqrt{\frac{d-2}{d-1}}, \qquad c_d \equiv \frac{2}{\sqrt{(d-1)(d-2)}} =\frac{2\alpha_d}{d-2}
\label{eq:alpha-c-def}
\end{equation}
are two dimension-dependent constants. The choice of coordinate period $M_{d+1}^{-1}$ simply fixes the origin of $\rho$. As shown in Appendix~\ref{app:reduction}, dimensional reduction on this ansatz gives
\begin{equation}
S \supset \frac{M_d^{d-2}}{2} \int \dd^d x\,\sqrt{-\tilde g} \left[ \tilde R - (\partial\rho)^2 +\cdots \right],
\label{eq:radion-kinetic}
\end{equation}
with $M_d$ the constant Planck mass of the Einstein frame; the relative coefficient $-c_d$ between the two warp factors removes the $\rho$-dependence in front of $\tilde R$, and the value of $\alpha_d$ makes the kinetic term canonical. We choose the sign convention in which the canonically normalized radion $\rho$ increases with the circle size, i.e., decreases with $T$:
\begin{equation}
\boxed{ \rho = \alpha_d^{-1}\, \log\bhat=-\alpha_d^{-1}\log\that }\,.
\label{eq:phi-def}
\end{equation}
Thus $\rho \rightarrow +\infty$ is the decompactification limit, where any higher-dimensional supersymmetry is restored, and $\rho\to-\infty$ is the small-circle, high-temperature limit. The relation \eqref{eq:phi-def} follows from the dimensional reduction of the two-derivative Einstein--Hilbert action, and we explain in Section~\ref{sec:temperature} how $\beta$ is defined away from the large-radius regime, where higher-derivative and loop corrections to the action of the radion could otherwise modify it. With this convention,
\begin{equation}
    \boxed{ \partial_{\rho} = \alpha_d\, \bhat\,\partial_{\bhat} = -\alpha_d \that \, \partial_{\that} } \, .
\end{equation}

The Weyl factors in \eqref{eq:U-boxed} are simple exponentials of the radion,
\begin{equation}
\that^{2/(d-2)}=\ee^{-c_d\rho},\qquad \that^{d/(d-2)}=\ee^{-\frac{d}{2}c_d\rho}.
\label{eq:weyl-factors-rho}
\end{equation}
In particular, a temperature-independent free-energy density $\fhat(T,\phi)=\hat f_0(\phi)$, such as a higher-dimensional cosmological constant, reduces to the exponential potential $\cVSS=\hat f_0\ee^{-c_d\rho}$. The familiar runaway of slope $c_d$ is produced by the dimensional reduction of a vacuum energy~\cite{Rudelius:2021oaz}. Note that in \eqref{eq:U-boxed} the dependence on $\rho$ enters both through the explicit Weyl factor and through the temperature-dependence of $\fhat$; the interplay of these two sources of $\rho$-dependence is what will produce the bounds.

Finally, we consider the axions. In the frame in which the $d$-dimensional metric is the induced metric of \eqref{eq:metric-ansatz}, the parent gauge kinetic term $-\frac{1}{4g_I^2}\int\dd^{d+1}x\sqrt{-g}\,F^I_{MN}F^{IMN}$ contains, for $A^I_y=a^I/\beta$,
\begin{equation}
-\frac{1}{4g_I^2}\int\dd^{d+1}x\,2F^I_{\mu y}F^{I\mu y}=-\frac{\beta}{2g_I^2}\int\dd^dx\,\frac{(\partial a^I)^2}{\beta^2}
=-\frac12\int\dd^dx\,\frac{1}{g_I^2\beta}\,(\partial a^I)^2 ,
\label{eq:axion-kinetic}
\end{equation}
so the axion kinetic matrix in this frame is $K_{IJ}=\delta_{IJ}/(g_I^2\beta)$, or more generally $K_{IJ}=\beta^{-1}(1/g^2)_{IJ}$ with $(1/g^2)_{IJ}$ the positive-definite inverse gauge-coupling matrix restricted to the Cartan subalgebra. The physical axion mass matrix at $a=0$ is the generalized Hessian
\begin{equation}
    (M^2_a)^I{}_J=(K^{-1})^{IK}\partial_K\partial_J\VSS|_{a=0}.
\end{equation}
Passing to the Einstein frame rescales the potential and the kinetic term by the same Weyl factors and leaves the signs of the eigenvalues, which are what we shall constrain, unchanged.

\section{The temperature/radion relation}
\label{sec:temperature}

Using the equations stated in Section~\ref{subsec:frames}, one can show that the circumference of the Scherk--Schwarz circle is related to the canonically normalized radion by 
\begin{equation}
    \beta\propto M_{d}^{-1}\ee^{\rho/\alpha_d},
    \label{eq:beta-rho-relation1}
\end{equation}
in the lower-dimensional Einstein frame which we derive in Appendix~\ref{app:reduction} through the dimensional reduction of the two-derivative Einstein--Hilbert action. The proportionality constant in~\eqref{eq:beta-rho-relation1} depends on the definition of $\rho$ and changes if we redefine $\rho$ via a constant shift. Note that a constant shift keeps $\rho$ canonically normalized. 

We can fix the proportionality constant by matching to the Kaluza--Klein spectrum in the low-temperature limit. At large radius, radiative corrections become negligible, and the mass gap $m_{\rm KK}(\rho)$ between successive levels of a given Kaluza--Klein tower on the Scherk--Schwarz circle approaches $2\pi/\beta$. We can therefore write
\begin{equation}
    \beta=C_0 M_d^{-1}\ee^{\rho/\alpha_d},
    \label{eq:beta-rho-relation}
\end{equation}
where
\begin{equation}
    C_0=\lim_{\rho\to\infty}
    \frac{2\pi M_d}{m_{\rm KK}(\rho)}\,\ee^{-\rho/\alpha_d}.
\end{equation}
Note that under a constant shift $\rho\to\rho+\rho_0$, the proportionality constant transforms as $C_0\to C_0\ee^{-\rho_0/\alpha_d}$, leaving the physical circumference $\beta$ unchanged.

In this section, we ask and answer the question of what happens if there are higher-derivative corrections to the kinetic term of the radion, or loop corrections to it, that might affect the relationship between the radion and the temperature. Further, we explain why the circumference $\beta$, and with it the temperature $T=\beta^{-1}$ that enters the correspondence \eqref{eq:Veqbetaf}, should be defined by the above relation, even away from the large-radius regime. This justification is subtle and complex, so readers who accept \eqref{eq:beta-rho-relation}, or are uninterested in the details, may proceed to Section \ref{sec:bounds}, where the derivation of the bounds on the potential does not assume knowledge of Section \ref{sec:temperature}.

Here the key point is that, from the point of view of the lower-dimensional Scherk--Schwarz theory, there is no a priori precise definition of what the radius means. We can try to measure it using scatterings in the noncompact dimensions, by probing the masses of the Kaluza--Klein states. At large radius, the bosons carry integer and the fermions half-integer momenta around the circle in units of $2\pi/\beta$, so the masses are
\begin{equation}
m_n=2\pi|n|\,T,\qquad m_{n+\frac12}=2\pi\bigl|n+\tfrac12\bigr|\,T,\qquad n\in\mathbb Z.
\label{eq:temp-KK}
\end{equation}
These masses are inversely proportional to the radius when it is large. However, they receive corrections from the gravitational interactions of the Kaluza--Klein states, whose strength at the Kaluza--Klein scale is $\that^{d-1}=(\beta M_{d+1})^{1-d}$, and the Kaluza--Klein states become unstable at small radii. The radius defined in this way is therefore sharp only in the large-radius regime $\that\ll1$. A wrong relation between the temperature and radion could lead to a violation of the thermodynamic bounds that we derive in this paper. 

\subsection{The proposal}
We have a sharp proposal for what the correct temperature is, which we will shortly advocate using two arguments. The effective radius is defined such that the action for the radion matches what one would obtain using the dimensional reduction of the Einstein action,~\eqref{eq:beta-rho-relation}. In other words, we take the radion modulus of the lower-dimensional theory, normalized canonically, so through two derivatives, its effective action is
\begin{equation}
\Gamma\supset\int\dd^dx\sqrt{-\tilde g}\left[\frac{M_d^{d-2}}{2}\Bigl(\tilde R-(\partial\rho)^2\Bigr)-\VSS(\rho)\right],
\label{eq:temp-action}
\end{equation}
with no other terms with two or fewer derivatives of the metric or radion. Quantum corrections to the kinetic term of the radion and to the coefficient of $\tilde R$ are moved into terms with four or more derivatives by field redefinitions that act trivially on constant backgrounds, as we explain below. In the large-radius regime, we require that the Kaluza--Klein masses approach \eqref{eq:temp-KK}, and the potential approaches the Casimir form \eqref{eq:lowT-expansion-V}, as $\rho\to\infty$. We then follow $\rho$ from there into the interior, and we define $\beta$ in the interior such that the relation \eqref{eq:beta-rho-relation} is always definitionally correct. The temperature that enters the correspondence $\VSS=\beta f$ is $T=\beta^{-1}$ with this $\beta$. 

We give two arguments for our proposed definition of temperature in quantum gravity: higher-dimensional local corrections do not change the relation, and the loop corrections pass a calibration on an exact background with a known thermodynamic interpretation. In between, we also clarify along which direction in the moduli space $\partial_\rho$ is taken when there are other moduli. 

\subsection{Invariance under local corrections}
The first argument is that local corrections in the higher dimensional theory do not change the relation. In the metric ansatz 
\begin{equation}
\dd s^2_{d+1}=\hat g_{\mu\nu}(x)\dd x^\mu\dd x^\nu+\ee^{2\sigma(x)}\dd y^2,\qquad y\sim y+L,
\end{equation}
none of the fields depends on $y$, so every component of the curvature of the $(d{+}1)$-dimensional metric carries two derivatives along $\RR^d$. Explicitly, the components of the Riemann tensor that do not vanish are, up to its symmetries,
\begin{equation}
R_{\mu\nu\kappa\lambda}=\hat R_{\mu\nu\kappa\lambda},\qquad R_{\mu y\nu y}=-\ee^{\sigma}\,\hat\nabla_\mu\hat\nabla_\nu\ee^{\sigma},
\label{eq:temp-riemann}
\end{equation}
and covariant derivatives involve, in addition to the Christoffel symbols of $\hat g_{\mu\nu}$, only $\Gamma^y_{\mu y}=\partial_\mu\sigma$ and $\Gamma^\mu_{yy}=-\ee^{2\sigma}\hat\partial^\mu\sigma$, each of which carries one derivative along $\RR^d$. A local term in the $(d{+}1)$-dimensional effective action with more than two derivatives, such as the $\alpha'$ corrections of string theory, therefore reduces to terms with at least four derivatives in $d$ dimensions. For example,
\begin{equation}
R_{MNPQ}R^{MNPQ}=\hat R_{\mu\nu\kappa\lambda}\hat R^{\mu\nu\kappa\lambda}+4\,\ee^{-2\sigma}\bigl(\hat\nabla_\mu\hat\nabla_\nu\ee^{\sigma}\bigr)^2,
\label{eq:temp-riem2}
\end{equation}
which, integrated over $y$ with $\sqrt{-g_{d+1}}=\ee^{\sigma}\sqrt{-\hat g}$, is a four-derivative term in $d$ dimensions, and the Weyl rescaling to $\tilde g_{\mu\nu}$ does not change the number of derivatives. 

Similarly, a local redefinition of the parent metric by terms built from its curvature, $g_{MN}\to g_{MN}+\delta g_{MN}$ with $\delta g_{MN}$ built from $R_{MNPQ}$ and its covariant derivatives, acts trivially on constant backgrounds, since the curvature of $\RR^{1,d-1}\times S^1_\beta$ vanishes, and it changes the Einstein--Hilbert action by
\begin{equation}
\delta\left[\frac{M_{d+1}^{d-1}}{2}\int\dd^{d+1}x\sqrt{-g_{d+1}}\,R_{d+1}\right]=-\frac{M_{d+1}^{d-1}}{2}\int\dd^{d+1}x\sqrt{-g_{d+1}}\,G^{MN}\delta g_{MN},
\label{eq:temp-redef}
\end{equation}
which is at least quadratic in the curvature and therefore has at least four derivatives. Neither affects the potential or the two-derivative action of the radion. For the dimensional reduction of any local parent action, our definition therefore coincides with the geometric circumference, and corrections to the action of the radion can come only from effects that are sensitive to the finite size of the circle, namely from states with momentum or winding around it running in loops. In the thermal channel, these are finite-temperature effects of the same kind as those that generate the temperature-dependent part of the potential.

We now turn to the loop corrections. When the circumference of the circle is the only scale in a loop of massless fields of the parent theory, dimensional analysis fixes the form of the finite-size corrections. Writing $T=\beta^{-1}$ in the lower-dimensional Einstein frame, we find from \eqref{eq:app-invariant-metric} and \eqref{eq:app-T} that
\begin{equation} \gamma_{\mu\nu}=\bhat^{-2/(d-2)}g_{\mu\nu} =(\bhat T)^2\tilde g_{\mu\nu},\qquad \frac{T}{M_d}=\that^{\frac{d-1}{d-2}}=\ee^{-\rho/\alpha_d}, \end{equation}
where we have chosen the origin of $\rho$ as in \eqref{eq:app-canonical}. A term with $2n$ derivatives therefore takes the form
\begin{equation} \int\dd^dx\sqrt{-\gamma}\,\bhat^{2n-d}\mathcal O_{2n} =\int\dd^dx\sqrt{-\tilde g}\,T^{d-2n}\tilde{\mathcal O}_{2n}, \label{eq:temp-finite-size} \end{equation}
where $\mathcal O_{2n}$ is built from $\gamma_{\mu\nu}$ and $\rho$, and $\tilde{\mathcal O}_{2n}=(\bhat T)^{2n}\mathcal O_{2n}$ is built from $\tilde g_{\mu\nu}$ and $\rho$, including terms in which derivatives act on the Weyl factor. For $n=0$, we recover the Casimir contribution $\cVSS\propto(T/M_d)^d\propto\ee^{-\lambda_{\rm C}\rho}$ of \eqref{eq:lowT-expansion-V}. For $n=1$, the relative corrections to the coefficients of $(\partial\rho)^2$ and $\tilde R$ in \eqref{eq:temp-action} are of order $(T/M_d)^{d-2}=\that^{d-1}$, the same order as the relative corrections to the Kaluza--Klein masses.

In the compactified theory, the coefficient of the kinetic term depends on the choice of field variables. For example, in $d$-dimensional Planck units, the redefinition $\rho\to\rho+b(\rho)(\partial\rho)^2$ leaves the potential on constant backgrounds unchanged, but on a varying background it gives
\begin{equation} -\cVSS\bigl(\rho+b(\rho)(\partial\rho)^2\bigr) =-\cVSS(\rho)-b(\rho)\,\partial_\rho\cVSS\,(\partial\rho)^2 +\mathcal O(\partial^4). \label{eq:derivative-redefinition} \end{equation}
Wherever $\partial_\rho\cVSS\neq0$, we can therefore choose $b$ to remove the correction to the radion kinetic term. Similarly, wherever $\cVSS\neq0$, a redefinition of the metric proportional to $\tilde R\,\tilde g_{\mu\nu}$ removes the correction to the coefficient of $\tilde R$ and acts trivially on flat backgrounds. Our prescription selects these variables, in which the corrections are shifted to terms with four or more derivatives while \eqref{eq:beta-rho-relation} continues to hold on constant backgrounds.

When there are other moduli $\phi^i$, we must also specify what we hold fixed when taking $\partial_\rho$. Indeed, a reparametrization $\phi^i\to\phi^i+h^i(\rho)$ leaves $\rho$ unchanged but changes the derivative at fixed values of the other coordinates to $\partial_\rho-(\partial_\rho h^i)\partial_{\phi^i}$.

At large radius, the Kaluza--Klein spectrum singles out the radion direction. Consider, for example, the tower of the graviton, which is neutral under the gauge symmetries of the parent theory. By \eqref{eq:temp-KK} and \eqref{eq:app-T}, to leading order as $T\to0$ we have
\begin{equation} \frac{m_n}{M_d}=2\pi|n|\frac{T}{M_d} =2\pi|n|\,\ee^{-\rho/\alpha_d},\qquad -\nabla\log\frac{m_n}{M_d}=\frac{1}{\alpha_d}\nabla\rho, \qquad n\neq0\,, \end{equation}
where the gradient is taken with respect to the scalar fields and uses the canonical metric on the scalar field space induced by the kinetic terms. We take $\rho$ to be the affine parameter along the geodesic whose unit tangent $\partial_\rho$ points along $-\nabla m_{\rm KK}$ as $T\to0$. Since this direction points towards decompactification, we follow the geodesic towards decreasing $\rho$ into the interior of moduli space.

To see why this keeps the couplings of the parent theory fixed, note that the circle volume cancels the Weyl factor in the kinetic term of its moduli,
\begin{equation} \bhat\sqrt{-\gamma}\,\gamma^{\mu\nu} =\sqrt{-g}\,g^{\mu\nu} =M_d^{d-2}\sqrt{-\tilde g}\,\tilde g^{\mu\nu}. \end{equation}
Together with \eqref{eq:radion-kinetic}, this gives the two-derivative action
\begin{equation} S\supset\frac{M_d^{d-2}}{2}\int\dd^dx\sqrt{-\tilde g}\, \Bigl[\tilde R-(\partial\rho)^2 -G_{ij}(\phi)\,\partial\phi^i\cdot\partial\phi^j\Bigr], \label{eq:temp-moduli-metric} \end{equation}
where $G_{ij}$ is the moduli-space metric of the parent theory. The kinetic term \eqref{eq:axion-kinetic} of the Wilson-line axions depends on $\rho$ but does not mix them with the radion. Thus, the full moduli-space metric satisfies $g_{\rho\rho}=1$ and $g_{\rho i}=0$, so $\nabla\rho=\partial_\rho$ is a unit vector. Moreover,
\begin{equation} \Gamma^\rho_{\rho\rho}=\tfrac12\partial_\rho g_{\rho\rho}=0,\qquad \Gamma^i_{\rho\rho} =\tfrac12 g^{ij}\bigl(2\partial_\rho g_{j\rho}-\partial_jg_{\rho\rho}\bigr)=0. \label{eq:temp-geodesic} \end{equation}
The curves along which only $\rho$ varies are therefore geodesics affinely parametrized by $\rho$. In the thermal channel, following such a geodesic amounts to varying the temperature at fixed couplings and holonomies, as required by the thermodynamic identities of Section~\ref{sec:bounds}.

By \eqref{eq:temp-riemann} and \eqref{eq:temp-riem2}, local higher-derivative terms in the parent theory cannot generate a two-derivative mixing term. The finite-size corrections \eqref{eq:temp-finite-size} with $n=1$, however, can generate terms proportional to $T^{d-2}\partial\rho\cdot\partial\phi^i$. As in \eqref{eq:derivative-redefinition}, the field redefinition $\rho\to\rho+b_i(\rho,\phi)\,\partial\rho\cdot\partial\phi^i$ changes the Lagrangian in Planck units by $-b_i\,\partial_\rho\cVSS\,\partial\rho\cdot\partial\phi^i$ at two derivatives. Thus, wherever $\partial_\rho\cVSS\neq0$, we can choose variables in which $g_{\rho\rho}=1$ and $g_{\rho i}=0$. The curves of fixed $\phi^i$ then remain geodesics even if $g_{ij}$ receives corrections.

At a critical point, these redefinitions of $\rho$ no longer change the kinetic matrix $K$. As long as $K$ is positive definite, however, the instability theorem of Section~\ref{subsec:tachyonic-radion} still holds. Indeed, if $H$ is the Hessian of the potential, the mass-squared matrix $K^{-1}H$ is similar to $K^{-1/2}HK^{-1/2}$. By Sylvester's law of inertia, it has as many negative eigenvalues as $H$, and hence at least one whenever $\partial_\rho^2\cVSS<0$.

\subsection{Calibration on an exact background}

Our second argument uses a background for which we know the exact profile of the circumference $\beta$ in the lower-dimensional theory. We obtain it by reducing Minkowski space on an angular direction. If \eqref{eq:beta-rho-relation} is correct, we can therefore predict an exact solution $\rho(x)$ of the loop-corrected equations. Interestingly, this is precisely the profile of a free scalar minimally coupled to gravity, for a particular value of its integration constant. We will see that the cancellation of the Scherk--Schwarz potential against the other loop corrections is equivalent to the vanishing of the stress tensor in the Minkowski vacuum.

Consider a supersymmetric theory with an exact Minkowski vacuum and write an $\RR^2$ in polar coordinates,
\begin{equation} \dd s_{d+1}^2=\eta_{ij}\dd x^i\dd x^j+\dd r^2+r^2\dd\theta^2,\qquad \theta\sim\theta+2\pi,\qquad i,j=0,\ldots,d-2. \label{eq:temp-minkowski} \end{equation}
We reduce on the circle parametrized by $\theta$, so the coordinate of period one in \eqref{eq:app-metric} is $\theta/(2\pi)$. The orthonormal frame $(\dd r,r\,\dd\theta)$ rotates by $\theta$ relative to the Cartesian frame. A constant spinor $\epsilon_0$ in the Cartesian frame therefore has components
\begin{equation} \psi(\theta)=\ee^{-\frac{\theta}{2}\gamma^{12}}\epsilon_0,\qquad \psi(\theta+2\pi)=\ee^{-\pi\gamma^{12}}\psi(\theta)=-\psi(\theta), \label{eq:temp-spinor} \end{equation}
where $(\gamma^{12})^2=-1$. Thus, smoothness at the origin gives precisely the antiperiodic boundary condition of the Scherk--Schwarz compactification~\cite{Witten:1981gj}.

In the thermal channel of Section~\ref{subsec:thermal-ss-correspondence}, we Wick rotate $x^0$ and regard $\theta$ as Euclidean time. Continuing $\theta=\ii\eta$ gives the Rindler wedge
\begin{equation} \dd s^2=-r^2\dd\eta^2+\dd r^2+\delta_{ij}\dd x^i\dd x^j,\qquad r>0. \label{eq:temp-rindler} \end{equation}
The Minkowski vacuum restricted to this wedge is thermal with respect to the boost generator, with inverse temperature $2\pi$ in units of $\eta$~\cite{Bisognano:1976za,Unruh:1976db}. Since the proper time of an observer at fixed $r$ is $r\eta$, the local Unruh temperature is $1/(2\pi r)$~\cite{Tolman:1930zza}. Its inverse is precisely the circumference of the Euclidean circle, and \eqref{eq:temp-spinor} is the boundary condition of the thermal trace in \eqref{eq:thermal-path-integral}.

Let us denote the circumference in the higher-dimensional metric by $\beta_{d+1}=2\pi r$ and reserve $\beta$ for the circumference in the lower-dimensional Einstein frame. With $\bhat=M_{d+1}\beta_{d+1}$ in parent Planck units, \eqref{eq:app-invariant-metric} gives
\begin{equation} \dd\tilde s^2=\Omega^2(r)\bigl(\dd r^2+\eta_{ij}\dd x^i\dd x^j\bigr),\qquad \Omega(r)=\frac{M_{d+1}}{M_d}\bhat^{1/(d-2)},\qquad \beta=\Omega(r)\beta_{d+1}. \label{eq:temp-reduction} \end{equation}
The lower-dimensional proper distance $l$ from the origin is therefore
\begin{equation} l=\int_0^r\dd r'\,\Omega(r')=\frac{d-2}{d-1}\,r\Omega(r)=\alpha_d^2 r\Omega(r). \label{eq:temp-l} \end{equation}
Combining the last two equations gives
\begin{equation} \boxed{\beta(l)=\frac{2\pi}{\alpha_d^2}\,l,\qquad T(l)=\frac{\alpha_d^2}{2\pi l}}\, . \label{eq:temp-T-l} \end{equation}
Note that so far we have not used the proposed relation between $\beta$ and $\rho$.

If \eqref{eq:beta-rho-relation} holds, then $\rho(l)=\alpha_d\log\bigl(M_d\beta(l)/C_0\bigr)$. Thus, writing $\dd\tilde s^2=\dd l^2+a(l)^2\eta_{ij}\dd x^i\dd x^j$, we find that the loop-corrected theory must admit the solution
\begin{equation} \boxed{a(l)\propto(lM_d)^{1/(d-1)},\qquad \rho_*(l)=\alpha_d\log\Bigl(\frac{2\pi lM_d}{\alpha_d^2 C_0}\Bigr)}\, . \label{eq:temp-profile} \end{equation}
Here $C_0$ fixes the origin of $\rho$. We keep it explicit, although $C_0=1$ in the convention of Appendix~\ref{app:reduction}.

Let us first ignore the potential and all other loop corrections. The equations of Einstein gravity minimally coupled to a free scalar, $\tilde R_{\mu\nu}=\partial_\mu\rho\,\partial_\nu\rho$ and $\tilde\Box\rho=0$, become
\begin{equation} -(d-1)\frac{a''}{a}=\rho'^2,\qquad aa''+(d-2)a'^2=0,\qquad \bigl(a^{d-1}\rho'\bigr)'=0, \label{eq:temp-free-eqs} \end{equation}
where primes denote derivatives with respect to $l$. The second equation gives $(a^{d-1})''=0$. Placing the zero of $a$ at $l=0$ and choosing the branch on which the circle grows with $l$, we find
\begin{equation} \boxed{a(l)\propto(lM_d)^{1/(d-1)},\qquad \rho(l)=\alpha_d\log(lM_d)+c}\,. \label{eq:temp-free-sol} \end{equation}
This is the dynamical cobordism solution of~\cite{Buratti:2021fiv,Angius:2022aeq}. The radion runs to infinite distance in field space at a finite proper distance in spacetime. The free equations allow any $c$, whereas \eqref{eq:temp-profile} singles out
\begin{equation} \boxed{c_*=\alpha_d\log\frac{2\pi}{\alpha_d^2 C_0}}\, . \label{eq:temp-c-star} \end{equation}

\topic{Why the loop corrections must cancel}
Consider the $ll$ component of the Einstein equations,
\begin{equation} \frac{(d-1)(d-2)}{2}\frac{a'^2}{a^2}=\frac12\rho'^2-\frac{\VSS}{M_d^{d-2}}+\cdots, \label{eq:temp-constraint} \end{equation}
where the dots denote the remaining corrections. On \eqref{eq:temp-free-sol}, the left-hand side and the gradient energy of the radion are both $\alpha_d^2/(2l^2)$ for every $c$. Thus, the potential by itself would spoil the solution. For \eqref{eq:temp-profile} to be exact, the terms denoted by the dots must cancel the potential contribution at every $l$. The same cancellation must occur in the other components of the Einstein equations and in the radion equation.

One might wonder how terms with arbitrarily many derivatives can compete with the potential, even far from the origin. On the predicted profile,
\begin{equation} |\partial\rho_*|=\frac{\alpha_d}{l}=\frac{2\pi T}{\alpha_d}\simeq\frac{m_{\rm KK}}{\alpha_d}, \label{eq:temp-gradient} \end{equation}
where the last relation holds at large radius. The Kaluza--Klein scale goes to zero at precisely the same rate as the gradient of the radion. Thus, going to large $l$ does not improve the derivative expansion.

More explicitly, on \eqref{eq:temp-free-sol} we have $T=(C_0\ee^{c/\alpha_d}l)^{-1}$. Each derivative of $\rho$ or of $\log a$ brings a power of $l^{-1}$, so the one-loop terms of \eqref{eq:temp-finite-size} generated by massless fields scale as
\begin{equation} T^{d-2n}\tilde{\mathcal O}_{2n}\propto\bigl(C_0\ee^{c/\alpha_d}\bigr)^{2n-d}l^{-d}. \label{eq:temp-scaling} \end{equation}
Thus, even when higher loops are suppressed, all derivative orders at one loop scale as $l^{-d}$, with coefficients that depend differently on $c$. Why should they cancel in every equation of motion for the same value of $c$, and precisely the one in \eqref{eq:temp-c-star}?

To see what distinguishes $c_*$, let us lift the entire family \eqref{eq:temp-free-sol} to $d+1$ dimensions. Since $\Omega\propto l^{1/(d-1)}$, the ratio $a/\Omega$ is constant and $r=\int_0^l\dd l'/\Omega(l')=l/(\alpha_d^2\Omega)$. After a constant rescaling of the $x^i$, the higher-dimensional metric is
\begin{equation} \dd s_{d+1}^2=\eta_{ij}\dd x^i\dd x^j+\dd r^2+q^2r^2\dd\theta^2,\qquad q\equiv\frac{\beta_{d+1}}{2\pi r}. \label{eq:temp-cone} \end{equation}
We can express the opening angle $2\pi q$ entirely in terms of lower-dimensional quantities,
\begin{equation} q=\frac{\alpha_d^2\beta}{2\pi l}=\frac{\alpha_d\rho'}{2\pi T}=\frac{\alpha_d C_0}{2\pi M_d}\,\ee^{\rho/\alpha_d}\rho'. \label{eq:temp-angle-rho} \end{equation}
Substituting \eqref{eq:temp-free-sol}, we obtain
\begin{equation} \boxed{q=\frac{\alpha_d^2 C_0}{2\pi}\,\ee^{c/\alpha_d}=\ee^{(c-c_*)/\alpha_d}}\, . \label{eq:temp-angle-c} \end{equation}
Thus, changing the integration constant changes the opening angle of the cone. Only $c=c_*$ gives a smooth plane. Note that shifting the origin of $\rho$ shifts $c$ and $c_*$ by the same amount and leaves the opening angle unchanged.

In the variables of the dimensional reduction, the effective action $\Gamma$ of the zero modes is $\Gamma_{d+1}$ evaluated on $\theta$-independent fields. Indeed, conservation of angular momentum prevents the zero modes from sourcing any nonzero mode, and $\Gamma_{d+1}$ already includes loops of all the modes. By the chain rule,
\begin{equation} \frac{\delta\Gamma}{\delta\Phi(x)}=\int_0^{2\pi}\dd\theta\,\frac{\delta\Gamma_{d+1}}{\delta g^{(d+1)}_{MN}(x,\theta)}\,\frac{\partial g^{(d+1)}_{MN}}{\partial\Phi(x)},\qquad \Phi\in\{\tilde g_{\mu\nu},\rho\}. \label{eq:temp-exact} \end{equation}
At $c=c_*$ the right-hand side vanishes to all orders, since Minkowski space is an exact solution. The free equations are already satisfied, so the quantum corrections to each lower-dimensional equation must sum to zero.

To see this explicitly, denote the higher-dimensional quantum stress tensor by $\langle T^M{}_N\rangle$ and define
\begin{equation} \mathcal S^M{}_N\equiv\Omega^{-d}\beta_{d+1}\langle T^M{}_N\rangle. \label{eq:temp-reduced-stress} \end{equation}
Here $\beta_{d+1}$ comes from integrating over the circle and $\Omega^{-d}$ converts the volume element as in \eqref{eq:app-potential-reduction}. Since $\partial_\rho\log\beta_{d+1}=\alpha_d$ and $\partial_\rho\log\Omega=\alpha_d/(d-2)$, \eqref{eq:temp-exact} gives
\begin{equation} \begin{aligned} M_d^{d-2}\Bigl(\tilde G^\mu{}_\nu-\partial^\mu\rho\,\partial_\nu\rho+\tfrac12\delta^\mu_\nu(\partial\rho)^2\Bigr)&=\mathcal S^\mu{}_\nu,\\ M_d^{d-2}\tilde\Box\rho&=-\alpha_d\Bigl(\mathcal S^\theta{}_\theta-\frac{\mathcal S^\mu{}_\mu}{d-2}\Bigr). \end{aligned} \label{eq:temp-dictionary} \end{equation}
On the free profile, the first equation requires all noncompact components of the stress tensor to vanish. The second then requires its circle component to vanish. The mixed components vanish by symmetry. Thus, the cancellation of the loop corrections in the lower-dimensional equations is equivalent to the vanishing of the higher-dimensional stress tensor.

Let us verify this cancellation for eleven-dimensional supergravity. We compute the stress tensor on \eqref{eq:temp-cone} for $r>0$, keeping the full dependence on the opening angle. It is convenient to write $\nu=1/q$ and normalize the two independent components by the magnitude of the one-loop Casimir potential at the local circumference,
\begin{equation} \mathcal S^r{}_r=|\VSS^{(1)}|\,\mathcal T_r(\nu),\qquad \mathcal S^i{}_j=|\VSS^{(1)}|\,\mathcal T_\perp(\nu)\,\delta^i_j. \label{eq:temp-stress-normalization} \end{equation}
For the 128 bosonic and 128 fermionic degrees of freedom of eleven-dimensional supergravity, \eqref{eq:lowT-expansion-V} gives~\cite{Rohm:1983aq,Appelquist:1982zs}
\begin{equation} \cVSS^{(1)}\equiv\frac{\VSS^{(1)}}{M_{10}^{10}}=-\frac{2047}{8}\frac{\Gamma(11/2)\zeta(11)}{\pi^{11/2}}\Bigl(\frac{T}{M_{10}}\Bigr)^{10},\qquad \lambda_{\rm C}=\frac{10}{\alpha_{10}}=\frac{15}{\sqrt{2}}. \label{eq:temp-11d-casimir} \end{equation}
On the cone, the one-loop stress tensor scales as $r^{-(d+1)}$. Conservation then gives $\langle T^\theta{}_\theta\rangle=\partial_r(r\langle T^r{}_r\rangle)=-d\langle T^r{}_r\rangle$. Substituting in \eqref{eq:temp-dictionary} and keeping the dependence on $d$ explicit, we find
\begin{equation} \begin{aligned} \frac{(d-1)(d-2)}{2}\frac{a'^2}{a^2}-\frac12\rho'^2&=-M_d^2\cVSS^{(1)}\mathcal T_r,\\ (d-2)\frac{a''}{a}+\frac{(d-2)(d-3)}{2}\frac{a'^2}{a^2}+\frac12\rho'^2&=-M_d^2\cVSS^{(1)}\mathcal T_\perp,\\ \frac{(a^{d-1}\rho')'}{a^{d-1}}&=-\frac{M_d^2}{\alpha_d}\cVSS^{(1)}\bigl[(d-1)\mathcal T_r+\mathcal T_\perp\bigr]. \end{aligned} \label{eq:temp-loop-eqs} \end{equation}
Here $d=10$, and we evaluate the one-loop sources on the free family \eqref{eq:temp-free-sol}. All three left-hand sides vanish for every $c$. We therefore have two conditions on a single integration constant, $\mathcal T_r(\nu)=\mathcal T_\perp(\nu)=0$, with $\nu$ fixed by \eqref{eq:temp-angle-c}.

For odd $\nu=N$, the cone is the quotient of the plane by a rotation through $2\pi/N$. The lift of this rotation to spinors includes an extra minus sign to implement \eqref{eq:temp-spinor}. This is consistent since $(-\ee^{-\pi\gamma^{12}/N})^N=1$ for odd $N$. We can therefore compute the two-point functions by summing over images. The $j$th image is at a distance $2r\sin(\pi|j|/N)$ from the original point, and the fermions acquire an additional factor of $(-1)^j$. The identity image is the Minkowski contribution and is subtracted. For general $\nu$, we use the Sommerfeld representation of the Green's function on the cone~\cite{Dowker:1977zj,Dowker:1987mn,Frolov:1987dz}.

The contributions of the graviton, the three-form, the gravitino and their ghosts in Feynman--de Donder gauge can be written in terms of four polynomials,
\begin{equation} \begin{aligned} P_r(s)&=2s^4-23s^2+16,& Q_r(s)&=-8(s^2+2),\\ P_\perp(s)&=18s^6-115s^4+191s^2+16,& Q_\perp(s)&=8(s^2-2). \end{aligned} \label{eq:temp-image-polynomials} \end{equation}
Let $s_j=\sin(\pi|j|/\nu)$, $c_j=\cos(\pi j/\nu)$ and $s=\cosh(u/2)$. For $A=r,\perp$, the Sommerfeld integral is
\begin{equation} \mathcal I_A(\nu)=\frac{\nu}{\pi}\int_0^\infty\!\dd u\,\frac{\sin(\pi\nu)P_A(s)-2\cos(\pi\nu/2)\sinh(\nu u/2)\sinh(u/2)Q_A(s)}{s^{11}\bigl(\cosh(\nu u)-\cos(\pi\nu)\bigr)}. \label{eq:temp-sommerfeld} \end{equation}
The two components of the stress tensor are then given by
\begin{equation} \mathcal T_A(\nu)=\frac{32\pi^{11}}{2047\,\zeta(11)\,\nu^{11}}\Biggl[\sum_{0<|j|\leq\nu/2}{}'\frac{P_A(s_j)+(-1)^jc_jQ_A(s_j)}{s_j^{11}}-\mathcal I_A(\nu)\Biggr], \label{eq:temp-11d-exact} \end{equation}
where the prime gives half weight to the endpoints $|j|=\nu/2$ when $\nu$ is even. The terms containing $P_A$ and $Q_A$ are the bosonic and fermionic contributions, respectively.

We can now see the cancellation directly. For odd $\nu$, both trigonometric prefactors in \eqref{eq:temp-sommerfeld} vanish and only the image sum remains. At $\nu=1$ there are no nontrivial images either. Thus,
\begin{equation} \boxed{\mathcal T_r(1)=\mathcal T_\perp(1)=0}\, . \label{eq:temp-stress-zero} \end{equation}
By \eqref{eq:temp-angle-c}, this occurs at $c=c_*$. Thus, the very same shift that gives $\beta(l)=2\pi l/\alpha_d^2$ through \eqref{eq:beta-rho-relation} makes all three one-loop sources in \eqref{eq:temp-loop-eqs} vanish at every $l>0$. The free profile \eqref{eq:temp-profile} survives the full one-loop correction.

It is instructive to see how much of this cancellation is visible at any finite order in derivatives. For $q\ll1$, the leading term of each summand in \eqref{eq:temp-11d-exact} is $16[1-(-1)^j](\nu/\pi|j|)^{11}$. Summing over $j\neq0$ gives $\mathcal T_r=\mathcal T_\perp=1$ at leading order, which reproduces the Casimir potential and its derivative in \eqref{eq:temp-loop-eqs}. Expanding through eight derivatives, we find
\begin{equation} \begin{aligned} \mathcal T_r&=1+10.99q^2+51.85q^4+71.70q^6-824.3q^8+\cdots,\\ \mathcal T_\perp&=1+72.20q^2+629.7q^4+3995q^6+22899q^8+\cdots. \end{aligned} \label{eq:temp-11d-T} \end{equation}
Indeed, on the free profile, $\tilde R=(\partial\rho)^2$ and $(\partial\rho)^2/T^2=4\pi^2q^2/\alpha_d^2$, so a term with $2n$ derivatives contributes at order $q^{2n}$ relative to the potential. For example, in the variables of the dimensional reduction, the action through two derivatives at one loop is
\begin{equation} \Gamma\supset\int\dd^{10}x\sqrt{-\tilde g}\,\biggl[\frac{M_{10}^8}{2}\Bigl(\tilde R-(\partial\rho)^2\Bigr)-\VSS^{(1)}\Bigl(1-0.0146325\,\frac{\tilde R}{T^2}-0.496136\,\frac{(\partial\rho)^2}{T^2}\Bigr)\biggr], \label{eq:temp-11d-action} \end{equation}
where we have rounded the coefficients. Varying this action and evaluating the result on the free profile reproduces the $q^2$ terms in \eqref{eq:temp-11d-T}.

For $C_0=1$ and $d=10$, the value predicted by \eqref{eq:temp-c-star} is $c_*=\sqrt{8/9}\log(9\pi/4)\simeq1.84$. At this value, $q=1$ and $(\partial\rho)^2/T^2=9\pi^2/2\simeq44$. Truncating \eqref{eq:temp-11d-T} at eight derivatives gives $-689$ and $2.76\times10^4$, respectively, whereas both exact expressions vanish. This illustrates why keeping the potential, even together with the corrections to the kinetic terms, would miss the solution.

Away from the smooth geometry, the two functions depend on the gauge and field variables. In the gauge used above, we find numerically only one common zero in the range $0<q\leq2$, at $q=1$. The slopes of $\mathcal T_r$ and $\mathcal T_\perp$ there with respect to $q$ are approximately $6.9\times10^3$ and $-1.8\times10^5$, respectively. The radial component has another zero at $q\simeq0.527$, where $\mathcal T_\perp\simeq353$. Thus, checking the radial constraint alone would give a spurious solution.

How does \eqref{eq:temp-profile} change under the field redefinitions of \eqref{eq:derivative-redefinition}? The one-loop correction to the radion kinetic term is of order $T^{d-2}$, while $\partial_\rho\VSS^{(1)}$ is of order $T^d$. Thus, the redefinition of $\rho$ is proportional to $(\partial\rho)^2/T^2$, and the metric rescaling involves $\tilde R/T^2$. Both ratios are constant along \eqref{eq:temp-free-sol}. A constant shift of $\rho$ and a constant rescaling of the metric map the free profile to another member of the same family.

Since the derivative expansion is uncontrolled at $q=1$, the two-derivative action alone cannot fix this shift. Requiring \eqref{eq:beta-rho-relation} to reproduce the Unruh temperature \eqref{eq:temp-T-l} fixes it on this background. In the variables of the dimensional reduction, we found precisely the predicted value $c=c_*$. This checks \eqref{eq:beta-rho-relation} on an inhomogeneous background while leaving the freedom to redefine the fields away from it.

\section{Bounds on real potentials}
\label{sec:bounds}
In this section, we derive three inequalities satisfied by every real Scherk--Schwarz potential at trivial holonomy: a bound on its slope and curvature along the radion direction, and a bound on its Hessian in the Wilson-line directions. We first obtain them from thermodynamics, using the positivity of the entropy, specific heat, and charge susceptibility of the corresponding thermal ensemble. We then derive the same three inequalities from unitarity alone, without any reference to thermodynamics. We first use only the positivity of the inner products of states prepared by the Euclidean path integral, which applies also to type II and III algebras, and then rephrase this argument within the Euclidean path integral, using reflection positivity and locality under cutting and gluing, and in the Hilbert space of a unitary Lorentzian theory. Next, we show that the perturbative potential is the potential of the thermal ensemble over a perturbative Hilbert space, so the bounds apply strictly to it. Finally, we show that positivity gives no inequalities on higher derivatives of the potential in infinite volume, and that the bounds do not apply outside the Scherk--Schwarz corner. 

Throughout this section, the potential is assumed to be real in the region of field space under consideration, which is always the case when none of the fields that enter its computation are tachyonic. In the companion paper~\cite{PartII}, we generalize these results to the real part of the complex potentials that result from regulating tachyonic infrared divergences, when the only tachyons are the radion and the massless scalars of the parent, under the assumption that on scales much shorter than the Hubble scale the thermal state of the parent theory is described by a microscopic thermal ensemble. 

For the bounds derived in this section, the scalar potential and thermodynamic densities are measured in lower-dimensional Einstein-frame Planck units.  Thus, for notational economy, we define dimensionless lower-dimensional variables,
\begin{equation}
\check{V}_{\rm SS}\equiv \frac{V_{\rm SS}}{M_d^d}, \qquad \check{s} \equiv \frac{s}{M_d^d}, \qquad {\check{c}_V} \equiv \frac{c_V}{M_d^d} .
\label{eq:planck-normalized-thermo}
\end{equation}
As before, we use checked variables, $\check X$, and hatted variables, $\hat X$, to denote quantities normalized using the lower-dimensional Planck scale $M_d$ and higher-dimensional Planck scale $M_{d+1}$, respectively. The quantities are related by
\begin{equation}
\check{V}_{\rm SS}=\hat{V}_{\rm SS}\,\that^{d/(d-2)}=\fhat\,\that^{2/(d-2)}, \qquad \check{s}=\shat\,\that^{d/(d-2)}, \qquad {\check{c}_V}={\hat{c}_V}\,\that^{d/(d-2)} .
\label{eq:planck-normalized-dictionary}
\end{equation}
Finally, all derivatives throughout this section are taken at fixed moduli $\phi^i$.

\subsection{Thermodynamic bounds}
\label{subsec:thermo-bounds}

We now extract the consequences of the Scherk--Schwarz/thermodynamic correspondence for the Scherk--Schwarz potential. The point of this section is simple: when Wilson-line axions are set to zero, any real region of the potential admits an ordinary thermodynamic interpretation, where entropy, specific heat, and charge susceptibility must be positive. Thus, when the potential is real, positivity of entropy constrains the radion slope, positivity of specific heat constrains the allowed radion curvature, and positivity of charge susceptibility bounds the masses of Wilson-line axions at trivial holonomy.

\topic{The entropy identity and the slope bound}
The entropy density of the parent thermal theory in higher-dimensional Planck units is 
\begin{equation}
    \shat=-\partial_{\that} \fhat.
\end{equation}
Differentiating $\cVSS=\fhat\that^{2/(d-2)}$ with respect to the radion and using \eqref{eq:phi-def}, we obtain
\begin{align}
\partial_{\rho}\cVSS &=-\alpha_d\,\that\,\partial_{\that} \left(\fhat\,\that^{2/(d-2)}\right)
=-\alpha_d\left[\that^{2/(d-2)}\,\that\partial_{\that}\fhat+\frac{2}{d-2}\,\fhat\,\that^{2/(d-2)}\right]\nonumber\\
&=-\alpha_d\left[-\shat\,\that^{d/(d-2)} +\frac{2}{d-2}\,\cVSS\right]
=\alpha_d\,\cs-c_d\,\cVSS .
\label{eq:first-deriv-expanded}
\end{align}
This equality is the entropy identity,
\begin{equation}
 \partial_{\rho}\cVSS+c_d\,\cVSS=\alpha_d \,\cs .
\label{eq:first-derivative-identity}
\end{equation}
For a canonical ensemble containing more than one state, the entropy density is positive, $\cs>0$. Therefore, wherever the potential is real and Wilson-line axions are set to zero, we find the slope bound
\begin{equation}
   \boxed{\partial_{\rho}\cVSS>-c_d\,\cVSS}\,.
   \label{eq:slope_bound}
\end{equation}

\topic{The specific-heat identity and the curvature bound}
The specific heat density of the parent thermal theory in higher-dimensional Planck units is 
\begin{equation}
    \cVhat=\that\partial_{\that}\shat =- \that \,\partial_{\that}^2\fhat.
\end{equation}
Differentiating $\cs=\shat\that^{d/(d-2)}$ with respect to $\rho$ gives
\begin{align}
\partial_{\rho}\cs &=-\alpha_d\,\that\,\partial_{\that} \left(\shat\,\that^{d/(d-2)}\right)
=-\alpha_d \left({\ccV}+\frac{d}{d-2}\,\cs\right) ,
\label{eq:entropy-phi-derivative}
\end{align}
where the second term arises from the radion-dependent Weyl factor. Differentiating the entropy identity and using \eqref{eq:entropy-phi-derivative}, we obtain
\begin{align}
\partial_{\rho}^2\cVSS &=-c_d\,\partial_{\rho}\cVSS +\alpha_d\,\partial_{\rho}\cs
=-c_d\,\partial_{\rho}\cVSS -\frac{d-2}{d-1}\,{\ccV} -\frac{d}{d-1}\,\cs ,
\label{eq:second-deriv-identity}
\end{align}

Plugging in the entropy identity and using $\frac{d}{(d-1)\alpha_d}=\frac{d}{\sqrt{(d-1)(d-2)}}=\frac d2c_d$ then gives the specific-heat identity
\begin{equation}
 \partial_{\rho}^2\cVSS +\frac{d+2}{2}c_d\,\partial_{\rho}\cVSS+\frac{d}{2} c_d^2\, \cVSS=-\alpha_d^2\,{\ccV} .
\label{eq:second-deriv-identity-boxed}
\end{equation}
For a canonical ensemble containing states with different energies, the specific heat is positive, $\ccV >0$. Thus, wherever the potential is real and Wilson-line axions are set to zero, we find the curvature bound,
\begin{equation}
\label{eq:curvature-bound}
    \boxed{\partial_{\rho}^2\cVSS +\frac{d+2}{2}c_d\,\partial_{\rho}\cVSS+\frac{d}{2} c_d^2\, \cVSS <0}\,.
\end{equation}

The differential operator in the curvature bound factorizes into
\begin{equation}
    \left(\partial_{\rho}+c_d\right)\left(\partial_{\rho}+\frac{d}{2} c_d \right)\cVSS <0.
\end{equation}
The two members of the kernel of this operator now have a thermodynamic meaning: $\ee^{-c_d\rho}$ is the reduction of a temperature-independent vacuum energy, which carries neither entropy nor specific heat, and $\ee^{-\frac d2c_d\rho}$ is the reduction of a free energy linear in $T$, which carries a constant entropy but no specific heat.

One might be concerned that gravitational systems, such as asymptotically flat black holes or virialized systems, famously can have negative specific heat \cite{Gross:1982cv}. This does not contradict the statement above. Such configurations may be meaningful in the microcanonical ensemble, where the total energy is held fixed, but a negative-specific-heat system is not a stable phase of the canonical ensemble: in contact with a heat bath, an upward energy fluctuation lowers its temperature and causes it to absorb still more energy, and the fluctuation drives the system away from equilibrium. When boundary conditions stabilize a black-hole phase, as for sufficiently large black holes in a finite cavity or in asymptotically AdS spacetime, the stable system instead has positive specific heat \cite{Hawking:1982dh}. 

In our setting, the Euclidean path integral on $S^1_\beta\times\RR^d$ around the flat saddle is the canonical ensemble of the perturbative spectrum; the Gross--Perry--Yaffe black-hole saddle is a separate, non-perturbative instability of hot flat space, whose nucleation rate is exponentially small in $M_{d+1}^{d-1}\beta^{d-1}$ and which is not part of the perturbative potential. We return to the gravitational instabilities of the thermal state in the companion paper~\cite{PartII}.

\topic{The charge susceptibility identity and the axion bound}
For the third inequality, consider the real grand-canonical ensemble 
\begin{equation}
    Z_\text{gc}(\beta,\phi,\mu)=\Tr\Bigl[\ee^{-\beta (H(\phi)-\mu^I Q_I)}\Bigr]=\exp\!\bigl[-\beta\,\Vol\,f(T,\phi,\mu)\bigr],
\end{equation}
with free-energy density $f(T,\phi, \mu)$. The charge densities are
\begin{equation}
n_I = -\frac{\partial f}{\partial\mu^I} =\frac{1}{\Vol}\langle Q_I\rangle,
\end{equation}
and differentiating once more gives the susceptibility matrix
\begin{equation}
    \chi_{IJ} \equiv \frac{\partial n_I}{\partial\mu^J} = -\frac{\partial^2 f}{\partial\mu^I\partial\mu^J} = \frac{\beta}{\Vol} \left( \langle Q_IQ_J\rangle - \langle Q_I\rangle\langle Q_J\rangle \right),
\label{eq:chi-def}
\end{equation}
where we used $\partial_{\mu^J}\langle Q_I\rangle=\beta(\langle Q_IQ_J\rangle-\langle Q_I\rangle\langle Q_J\rangle)$. For real $\mu^I$, $\chi$ is a covariance matrix, so 
\begin{equation}
    \chi_{IJ}\succeq0  
\end{equation}
or equivalently
\begin{equation}
    u^I\chi_{IJ}u^J=\frac{\beta}{\Vol}\langle(u\cdot Q-\langle u\cdot Q\rangle)^2\rangle\geq0
\end{equation}
for any vector $u$. This positivity is the condition for the grand-canonical ensemble to be stable against charge fluctuations. A negative eigenvalue would mean that transferring charge between two halves of the system lowers the free energy, i.e. phase separation. 

The inequality is strict when the covariance matrix has no zero eigenvalues, which requires every nontrivial linear combination of charge operators $Q_I$ to have nonzero variance. The charge completeness conjecture states that all charges allowed by the gauge group must be represented in the spectrum \cite{Polchinski:2003bq,Banks:2010zn,Harlow:2018tng}, so there must be states with all allowed charges. Since the trace sums over all possible states, every nontrivial linear combination has nonzero variance. Thus, the susceptibility matrix is positive definite,
\begin{equation}
    \chi_{IJ}\succ0.
\end{equation}

Assume that $f$ is analytic near $\mu=0$ and that the charge density vanishes there, as is the case when the thermal state has CRT symmetry. Then
\begin{equation}
f(T,\mu) = f_0(T) - \frac12\,\chi_{IJ}(T)\,\mu^I\mu^J + \mathcal O(\mu^3) ,
\label{eq:f-mu-expansion}
\end{equation}
and the holonomy dictionary $\mu^I=\ii a^I/\beta$ of Section~\ref{subsec:thermal-ss-correspondence} gives $\mu^I\mu^J=-a^Ia^J/\beta^2$, so
\begin{equation}
\VSS(\rho,a) = \beta f_0(T) + \frac{1}{2\beta}\, \chi_{IJ}(T)\,a^Ia^J + \mathcal O(a^3).
\end{equation}
Therefore,
\begin{equation}
    \boxed{ \left. \frac{\partial^2 \VSS} {\partial a^I\partial a^J} \right|_{a=0} = \frac{1}{\beta}\,\chi_{IJ}(T) \succ 0 } \, .
\label{eq:hessian-a}
\end{equation}
The Wilson-line axions usually obtain a potential through quantum loops of charged states whose worldlines wind around the compact circle \cite{Hosotani:1988bm}; even in the absence of electrically charged states, their potential can still be generated by loops of magnetic monopoles through the Witten effect \cite{Fan:2021ntg}. With the kinetic matrix $K_{IJ}=\beta^{-1}(1/g^2)_{IJ}$ of \eqref{eq:axion-kinetic}, the physical mass matrix is
\begin{equation}
(M_a^2)^I{}_{J} = (K^{-1})^{IK} \left. \frac{\partial^2 \VSS} {\partial a^K\partial a^J} \right|_{a=0} =\bigl(g^2\chi\bigr)^I{}_J ,
\qquad
m_{\rm min}^2 = \lambda_{\rm min} \!\left(g\,\chi\, g\right) > 0 ,
\label{eq:axion-mass-matrix}
\end{equation}
where the factors of $\beta$ have cancelled between the kinetic term and the Hessian. The positivity of the spectrum is independent of the basis chosen for the axions, even when the basis that diagonalizes the kinetic mixing does not respect their periodicities. 

For a single axion,
\begin{equation}
    m_a^2=g^2\chi.
\end{equation} 
The mass of the Wilson-line axion for trivial holonomy is thus the Debye screening mass of the parent thermal plasma,
\begin{equation}
    m_D^2=g^2\frac{\partial n}{\partial\mu},
\end{equation} 
continued to the Scherk--Schwarz interpretation: the Hosotani mass generated for $A_y$ by the compactification \cite{Hosotani:1983xw} is the same quantity that screens electric fields in the thermal plasma. For a gas of free charged particles, the susceptibility is a sum over species of manifestly positive terms,
\begin{equation}
    \chi=\beta\sum_sq_s^2\int\frac{\dd^dp}{(2\pi)^d}\frac{\ee^{\beta E_s}}{(\ee^{\beta E_s}\mp1)^2},
\end{equation}
which reduces to the familiar $g^2T^{d-1}$ scaling of the Debye mass for massless charged particles~\cite{LaineVuorinen}.

Summarizing, wherever a Scherk--Schwarz potential is real and Wilson-line axions are set to zero, the potential corresponds to the free-energy density of a canonical ensemble. Consequently, positivity of entropy and specific heat constrain the potential through a slope bound \eqref{eq:slope_bound} and curvature bound \eqref{eq:curvature-bound}, respectively, and positivity of charge susceptibility implies positivity of masses for Wilson-line axions at trivial holonomy \eqref{eq:hessian-a}. Therefore,
\begin{equation}
s>0\ \Leftrightarrow\ \text{slope bound},\quad
c_V>0\ \Leftrightarrow\ \text{curvature bound},\quad
\chi\succ0\ \Leftrightarrow\ \text{axion bound} .
\end{equation}
\subsection{Unitarity bounds}
\label{subsec:unitarity-bounds}

We now derive the same three inequalities from unitarity alone, without any reference to thermodynamics. We begin with the argument that requires the least structure. It uses only the inner products of states prepared by the Euclidean path integral, requires neither a trace nor a factorized Hilbert space, and therefore applies to type II and III algebras. We then rephrase this argument in two ways that are easier to understand and more intuitive: first entirely within the Euclidean path integral, using only reflection positivity and locality under cutting and gluing, and then using the Hilbert-space structure of a unitary Lorentzian theory. In both rephrasings, the circle is closed with a trace that counts states, which exists at finite volume and gives the slope bound in a single step. In all three cases, we obtain three inequalities for $W=\log Z=-\Vol\VSS$ as a function of the circumference and holonomies, where $Z$ is the Scherk--Schwarz path integral \eqref{eq:ss-potential-definition}. Finally, we translate these inequalities into bounds on the potential in lower-dimensional Planck units. 

The more familiar derivations of these inequalities, which we give below as rephrasings of the argument that follows, close the circle with a trace. The first expands the boundary data on a single slice in a basis and contracts the cylinder kernel diagonally, and the second takes the trace of the positive operator $\ee^{-\beta H}$ on the Hilbert space of the theory on that slice. Such a trace, and the density matrix that it normalizes, exist when the algebra of observables of the theory on the slice is of type I. This is not always the case. The thermal state of quantum fields in infinite volume is described by a von Neumann algebra of type III, on which no trace exists~\cite{Haag:1967sg,Hugenholtz1967,Witten:2018zxz}, and when gravity is included, the gravitational constraints turn such algebras into algebras of type II, which have a trace that is unique only up to normalization, so the entropy is defined only up to an additive constant~\cite{Witten:2021unn,Chandrasekaran:2022cip,Chandrasekaran:2022eqq}. There is, however, a clean argument that uses the path integral and applies to type II and III algebras as well. Its only input is unitarity in the form in which it reconstructs the Hilbert space from the Euclidean path integral: the states prepared by the Euclidean path integral have a positive-semidefinite inner product.

\subsubsection{Reflection positivity argument}
Consider the Euclidean theory on $\RR^d\times S^1_\beta$, regulated by a finite volume, with the Euclidean coordinate $y$ along the Scherk--Schwarz circle and $\Sigma=\RR^d$ the slice at fixed $y$. We assume that the Euclidean functional integral is well defined with a reflection-preserving regulator and satisfies Osterwalder--Schrader reflection positivity~\cite{OS1972,OS1973,OS1975}. Let $\bar\Sigma$ denote the slice $\Sigma$ with the opposite orientation. The Euclidean path integral on the cylinder $\Sigma\times[0,s]$, with both of its boundaries left open, prepares a state $|\Psi_s\rangle$ of the theory on $\Sigma\sqcup\bar\Sigma$. When the algebra is of type I, this is the unnormalized thermofield-double state at inverse temperature $2s$, but its definition requires neither a trace nor a factorization of the Hilbert space of $\Sigma\sqcup\bar\Sigma$ into Hilbert spaces of the two components. 

Reflection positivity, in the form in which it reconstructs the Hilbert space of a slice from the Euclidean path integral~\cite{OS1972,OS1973}, states that gluing a Euclidean manifold with boundary to the reflection of another along their common boundary defines a positive-semidefinite inner product on the states that they prepare. Gluing the reflection of the cylinder of length $s$ to the cylinder of length $t$ along both components of $\Sigma\sqcup\bar\Sigma$ produces $S^1_{s+t}\times\Sigma$, with the antiperiodic spin structure, since the reflection-positive gluing of fermions is the ungraded one, as we show explicitly in \eqref{APclosure}. Therefore,
\begin{equation}
Z(s+t)=\langle\Psi_s|\Psi_t\rangle ,
\label{eq:overlap}
\end{equation}
and unitarity (reflection positivity) implies that for any $c_j\in\mathbb C$ and $s_j\in\RR^+$,
\begin{equation}
\sum_{i,j}\overline{c_i}\,c_j\,Z(s_i+s_j)=\Bigl\|\sum_jc_j|\Psi_{s_j}\rangle\Bigr\|^2\geq 0 .
\label{eq:gram-positivity}
\end{equation}
In other words, the Gram matrix of the states $|\Psi_{s_j}\rangle$, whose entries are the Scherk--Schwarz partition functions $Z(s_i+s_j)$, is positive semidefinite. The periodic spin structure would instead compute $\langle\Psi_s|(-1)^F|\Psi_t\rangle$, with the fermion parity $(-1)^F$ of one of the two components inserted, which is not an inner product and is not constrained by \eqref{eq:gram-positivity}.

For two cylinders of lengths $s$ and $t$, \eqref{eq:gram-positivity} is the statement that
\begin{equation}
\begin{pmatrix}Z(2s)&Z(s+t)\\Z(s+t)&Z(2t)\end{pmatrix}\succeq0 ,
\end{equation}
whose determinant gives
\begin{equation}
Z(s+t)^2\leq Z(2s)\,Z(2t) ,
\end{equation}
with equality only if $|\Psi_s\rangle$ and $|\Psi_t\rangle$ are proportional. For $s\neq t$, this cannot occur in a theory with a nontrivial energy spectrum since $e^{-(s-t)E_n}$ must be a constant independent of state-label $n$. Thus, writing $\beta_1=2s$ and $\beta_2=2t\neq\beta_1$, this becomes the strict midpoint inequality
\begin{equation}
Z\left(\frac{\beta_1+\beta_2}{2}\right)^2< Z(\beta_1)Z(\beta_2).
\label{midpoint}
\end{equation}
Since $Z(\beta)=\bigl\||\Psi_{\beta/2}\rangle\bigr\|^2>0$, the function $W(\beta)\equiv\log Z(\beta)$ is midpoint convex, and continuity of the regulated Euclidean path integral in the cylinder length promotes this to ordinary convexity whenever two derivatives exist:
\begin{equation}
\boxed{\partial_\beta^2W>0}\,,
\label{convex}
\end{equation}
where analyticity of $Z$ gives strict positivity except at isolated points, and we rely on the thermodynamic argument, $c_V>0$, for positivity at all points. No independent convexity assumption has entered: \eqref{convex} is a consequence of reflection positivity and locality under gluing alone. Through the translation at the end of this section, it is the curvature bound.

The positivity \eqref{eq:gram-positivity} for all choices of $c_j$ and $s_j$ is stronger than convexity. A continuous function with this property is called exponentially convex~\cite{Bernstein1929}, and by a theorem of Widder, it is the Laplace transform of a positive measure on the real line~\cite{Widder1941},
\begin{equation}
Z(\beta)=\int\dd\mu(E)\,\ee^{-\beta E},\qquad \dd\mu\geq0 .
\label{eq:widder}
\end{equation}
The path integral alone therefore reconstructs a positive spectral density of energies, which takes the place of the density of states when no trace exists. In terms of it, $\partial_\beta^2W=\langle E^2\rangle-\langle E\rangle^2$ is the variance of $E$ in the normalized measure $\ee^{-\beta E}\dd\mu(E)/Z(\beta)$, which gives \eqref{convex} again. Every inequality that follows from the positivity of the spectral measure, such as the hierarchy of Section~\ref{subsec:large-volume}, follows from \eqref{eq:gram-positivity}.

The same argument applies in the presence of holonomies. Suppose that the theory has a symmetry generated by commuting Hermitian charges $Q_I$, which may be the Cartan generators of a gauge symmetry. Turning on holonomies in the Scherk--Schwarz theory amounts to inserting a factor of $\ee^{\ii a^I Q_I}$ in the Euclidean path integral, where the $a^I$ are real parameters that, in the case of a gauge symmetry, correspond to Wilson-line axions. In the thermal interpretation, the same insertion corresponds to chemical potentials $\mu^I=\ii a^I/\beta$. Thus, real $a^I$ correspond to purely imaginary chemical potentials, whereas purely imaginary $a^I$ correspond to real chemical potentials, for which the thermal partition function is real and positive whenever the trace converges.

Inserting the symmetry operator $\ee^{\ii a^I Q_I}$ at one end of the cylinder prepares a state $|\Psi_{s,a}\rangle$, and the gluing argument above gives
\begin{equation}
\langle\Psi_{s,a}|\Psi_{t,a'}\rangle=Z(s+t,a'-\bar a).
\end{equation}
For $s=t$ and real $a^I$, positivity of the Gram matrix of the states $|\Psi_{s,a_j}\rangle$ implies that
\begin{equation}
\sum_{i,j}\overline{c_i}\,c_j\,Z(2s,a_j-a_i)\geq0 ,
\end{equation}
so $Z(2s,a)$ is a positive-definite function on the torus parametrized by the holonomies, whose periodicities are fixed by the charges. Note that this inequality holds directly for real $a^I$, as required for a physical Scherk--Schwarz compactification, even though the corresponding thermal chemical potentials are purely imaginary. 

Since $Z(\beta,a)$ is periodic, it is a Fourier series in the holonomies, $Z(\beta,a)=\sum_q\ee^{\ii a\cdot q}Z_q(\beta)$, where $q$ runs over the charges and the Fourier coefficients $Z_q(\beta)$ are, when a trace exists, the partition functions of the sectors of charge $q$. Choosing $c_j=\ee^{-\ii a_j\cdot q}$ and letting the holonomies $a_j$ cover the torus uniformly, the positivity above becomes
\begin{equation}
\int\dd a\int\dd a'\,\ee^{\ii a\cdot q}\,\ee^{-\ii a'\cdot q}\,Z(2s,a'-a)=\int\dd a\,\ee^{-\ii a\cdot q}\,Z(2s,a)=Z_q(2s)>0 ,
\end{equation}
where $\int\dd a$ denotes the integral over the torus of holonomies normalized to unit volume. This is Bochner's theorem on the torus: the Fourier coefficients of a positive-definite function are non-negative. Therefore,
\begin{equation}
Z(\beta,a)=\sum_q\ee^{\ii a\cdot q}\,Z_q(\beta),\qquad Z_q(\beta)>0 ,
\label{eq:charge-decomposition}
\end{equation}
so the twisted partition function is a Fourier series in the holonomies with positive coefficients, the partition functions of the charge sectors.

Two consequences follow immediately. First,
\begin{equation}
\bigl|Z(\beta,a)\bigr|\leq\sum_qZ_q(\beta)=Z(\beta,0),
\label{eq:Z-a-bound}
\end{equation}
with equality only when all phases $\ee^{\ii a\cdot q}$ of the sectors with nonzero weight coincide, i.e., for trivial holonomy modulo large gauge transformations. Second, differentiating twice at $a=0$,
\begin{equation}
\left.\partial_{a^I}\partial_{a^J}W\right|_{a=0}=\frac{\partial_{a^I}\partial_{a^J}Z}{Z}-\frac{\partial_{a^I}Z\,\partial_{a^J}Z}{Z^2}=-\Bigl[\langle q_Iq_J\rangle-\langle q_I\rangle\langle q_J\rangle\Bigr],
\end{equation}
where
\begin{equation}
\langle g(q)\rangle\equiv\frac{\sum_qg(q)Z_q}{\sum_qZ_q}.
\end{equation}
This is minus a covariance matrix of the positive weights $Z_q$, so assuming the charged spectrum spans every nontrivial charge
direction, 
\begin{equation}
\boxed{\left.\partial_{a^I}\partial_{a^J}W\right|_{a=0}\prec0}\, .
\label{eq:W-aa-negative}
\end{equation}
The first derivative $\partial_aW|_0=\ii\langle q\rangle$ vanishes when CRT is a symmetry of the ensemble; more generally it is imaginary, so a real potential near $a=0$ requires $\langle q\rangle=0$.

Two features distinguish this argument from the more familiar ones below. First, \eqref{eq:gram-positivity} is invariant under a rescaling $Z\to\lambda Z$ by a positive constant $\lambda$, and so are the convexity of $W$ and the axion inequality, which are therefore insensitive to the normalization of the trace and apply directly to type II and III algebras. The slope bound, whose Euclidean form is
\begin{equation}
\boxed{\left(1-\beta\partial_\beta\right)W(\beta)>0}\,,
\label{eq:log-slope-bound-W}
\end{equation}
is not. Instead, we see that $(1-\beta\partial_\beta)W$, which is the entropy, shifts by $\log\lambda$, and the bound requires a trace that counts every state with weight one, which is what the replica inequality \eqref{replicaineq} uses. At finite volume, the spectrum is discrete; the measure \eqref{eq:widder} is $\dd\mu(E)=\sum_rn_r\,\delta(E-E_r)\,\dd E$, and a trace that counts states is the normalization in which the weight $n_r$ of each energy $E_r$ is its degeneracy, a positive integer. Since
\begin{equation}
\partial_\beta\bigl[(1-\beta\partial_\beta)W\bigr]=-\beta\,\partial_\beta^2W<0 ,
\end{equation}
the entropy is decreasing in $\beta$, and $(1-\beta\partial_\beta)W(\beta)$ is bounded below by its limit as $\beta\to\infty$. Convexity thus reduces the bound to a statement at zero temperature. In this limit, $W(\beta)=\log n_0-\beta E_0+\ldots$, where $E_0$ is the ground-state energy and the dots vanish exponentially in $\beta$, so the limit is the zero-temperature entropy $\log n_0$, the logarithm of the ground-state degeneracy, which is non-negative. This is the path-integral counterpart of the statement of Section~\ref{subsec:cv-stronger} that positivity of the specific heat implies positivity of the entropy. The three boxed statements \eqref{eq:log-slope-bound-W}, \eqref{convex}, and \eqref{eq:W-aa-negative} are the three inequalities of this paper in their Euclidean form.

Second, the argument is suited to circumventing the problems of type II and III algebras, such as the undetermined normalization of the trace, by first considering a finite-volume calculation and then taking the limit of volume to infinity. In the Scherk--Schwarz setting, the algebras of type III and II arise only in this limit: the thermal state of the parent theory on $\RR^d$ is described by an algebra of type III, and of type II once gravity is included. At finite volume, with a regulator that preserves reflection positivity, $Z(s+t)$ is a finite number, \eqref{eq:gram-positivity} holds; the trace can be normalized to count states, as in the two rephrasings below, and all three inequalities hold. They are inequalities between extensive quantities: using $W=-\Vol\,\beta f$, $s=\beta^2\partial_\beta f$, $c_V=-\beta\partial_\beta s$, and \eqref{eq:chi-def} with $\mu^I=\ii a^I/\beta$,
\begin{equation}
(1-\beta\partial_\beta)W=\Vol\,s,\qquad \partial_\beta^2W=\Vol\,T^2c_V,\qquad \left.\partial_{a^I}\partial_{a^J}W\right|_{a=0}=-\Vol\,T\chi_{IJ},
\label{eq:W-densities}
\end{equation}
so they survive the limit $\Vol\to\infty$ as the inequalities $s>0$, $c_V>0$, and $\chi\succ0$ between densities, which do not refer to a trace. In particular, the additive constant by which the entropy of a type II algebra is ambiguous drops out of the density $s$. The states themselves do not survive the limit in the same way. 

The normalized overlap of states prepared by cylinders of different lengths is
\begin{equation}
\frac{Z(s+t)}{\sqrt{Z(2s)Z(2t)}}=\exp\Bigl\{-\Vol\Bigl[\VSS(s+t)-\tfrac12\VSS(2s)-\tfrac12\VSS(2t)\Bigr]\Bigr\},
\end{equation}
where $\VSS$ is regarded as a function of the circumference. By the convexity of $W$, the bracket is non-negative, and for $s\neq t$ and nonzero specific heat, it is positive, so the overlap is exponentially small in the volume and vanishes as $\Vol\to\infty$. This reflects the fact that thermal states at different temperatures become disjoint in infinite volume~\cite{Haag:1967sg}: the normalized states $|\Psi_s\rangle/\bigl\||\Psi_s\rangle\bigr\|$ become the thermofield-double vectors of the thermal states at inverse temperature $2s$, which exist even when $\ee^{-2sH}$ has no trace, but they belong to inequivalent representations of the algebra of observables for different values of $s$, so their Gram matrix becomes the identity. This is why the inequalities are derived at finite volume and only then stated for densities. This argument is the one best suited to this procedure: at every finite volume, it uses only the inner products of the states that the path integral prepares, and, apart from the zero-temperature normalization used for the slope bound, its conclusions do not depend on the normalization of $Z$, which grows or decays exponentially with the volume and is precisely the quantity that has no counterpart on an algebra of type III, and only an undetermined one on an algebra of type II.

\subsubsection{Path integral phrasing}
We now rephrase this argument entirely within the Euclidean path integral, using only reflection positivity and locality under cutting and gluing. No Lorentzian continuation, operator formalism, or spectral decomposition will be needed. Compared with the argument above, the only additional ingredient is a basis of boundary data on a single slice $\Sigma$, which exists at finite volume. It allows us to write the states $|\Psi_s\rangle$ in components, such that the positivity of their Gram matrix becomes the Cauchy--Schwarz inequality for path-integral kernels, and to close the circle with a diagonal contraction, which counts every boundary datum with weight one and gives the slope bound directly. We work with the same regulated Euclidean theory, and it is useful first to cut the circle and regard the theory as defined on an open cylinder $C_\ell=\Sigma\times [0,\ell]$.

Let $\Phi_1$ denote a boundary field configuration on $\Sigma$. We can also think of $\Phi_1$ as a label for the eigenstates $\{|\Phi_1\rangle\}$ of the field operators, which form a complete orthonormal set of states of the theory on $\Sigma$, and let $\{e_{\Phi_1}\}$ be the corresponding complete basis for boundary functionals on $\Sigma$, such that $e_{\Phi_1}[\Phi_2]=\delta[\Phi_2-\Phi_1]$. With a regulator, the basis can always be taken to be an ordinary finite or countable basis. When bosonic boundary configurations are continuous, sums over boundary data below include the corresponding functional integrations, and for fermions, one first expands the boundary dependence in a basis of Grassmann monomials, which we label in the same way, so the coefficients appearing below are ordinary complex numbers. The regulator can be removed after the inequalities have been established. Then, the path integral on $C_\ell$ defines a kernel
\begin{equation}
K_\ell(\Phi_1,\Phi_2)=\int_{\substack{\Phi|_{y=0}=\Phi_2\\ \Phi|_{y=\ell}=\Phi_1}}\mathcal D\Phi\,\ee^{-S_E[\Phi]},
\end{equation}
where the notation is schematic enough to include gauge fixing, ghosts, and fermionic boundary data when present. The normalization of the path integral is chosen once and for all so that gluing is exact; a local vacuum-energy counterterm multiplies $K_\ell$ by an exponential of $\ell$, which shifts $W$ by a term linear in $\beta$, and does not affect any of the conclusions below.

Let $\vartheta$ denote reflection through the midpoint of the cylinder, $y\mapsto\ell-y$, and let $\Theta$ be the corresponding antilinear reflection acting on boundary functionals. For scalar fields, this is reflection followed by complex conjugation; for spinor fields, this is also the standard action on spinor indices and reversal of Grassmann order, which is how reflection positivity is formulated for Dirac fields~\cite{OS1972,JaffeRitter2008}. For an arbitrary boundary functional $F=\sum_{\Phi_1}c_{\Phi_1}e_{\Phi_1}$, reflection positivity states
\begin{equation}
\int\mathcal D\Phi\,\ee^{-S_E[\Phi]}\,(\Theta F)F\geq0,
\end{equation}
or equivalently
\begin{equation}
\sum_{\Phi_1,\Phi_2}\overline{c_{\Phi_1}}\,K_\ell(\Phi_1,\Phi_2)\,c_{\Phi_2}\geq0 .
\end{equation}
Thus the Euclidean cylinder kernel is a positive-semidefinite kernel,
\begin{equation}
\boxed{K_\ell\succeq0}\,,
\end{equation}
so $K_\ell(\Phi_1,\Phi_2)=\overline{K_\ell(\Phi_2,\Phi_1)}$ and $K_\ell(\Phi_1,\Phi_1)\geq0$. Further, positivity of every $2\times2$ principal minor gives the path-integral Cauchy--Schwarz inequality
\begin{equation}
|K_\ell(\Phi_1,\Phi_2)|^2\leq K_\ell(\Phi_1,\Phi_1)K_\ell(\Phi_2,\Phi_2).
\label{kernelCS}
\end{equation}
This is the fundamental positivity input. It is the statement that the state of the theory on $\Sigma$ prepared by the half-cylinder $\Sigma\times[0,\ell/2]$ with the boundary functional $F$ has a non-negative norm, i.e., the analogue of \eqref{eq:gram-positivity} for a single slice.

Locality of the Euclidean functional integral gives a second essential property. Gluing an open cylinder of length $\ell_1$ to one of length $\ell_2$ and integrating over the common boundary gives the cylinder of length $\ell_1+\ell_2$:
\begin{equation}
K_{\ell_1+\ell_2}(\Phi_1,\Phi_3)=\sum_{\Phi_2}K_{\ell_1}(\Phi_1,\Phi_2)K_{\ell_2}(\Phi_2,\Phi_3).
\label{gluing}
\end{equation}
This is simply the composition law of Euclidean path integrals under cutting and gluing. The argument below rests on this composition law and the simple fact that cutting circles open and gluing them together produces circles.

We close the cylinder with the ungraded diagonal contraction
\begin{equation}
Z(\beta)=\sum_{\Phi_1}K_\beta(\Phi_1,\Phi_1).
\label{Zdiag}
\end{equation}
For bosonic fields, this is the usual periodic gluing. For fermionic fields, after expanding the boundary Grassmann dependence in a basis $\{e_{\Phi_1}\}$ of monomials with fermion parity $|\Phi_1|\in\{0,1\}$, fermionic reflection positivity produces an ordinary positive-semidefinite coefficient kernel $K_\ell(\Phi_1,\Phi_2)$. A direct Berezin gluing calculation shows that the ungraded diagonal contraction closes the cylinder with antiperiodic fermion boundary conditions,
\begin{equation}
Z_{\rm AP}(\beta)=\sum_{\Phi_1}K_\beta(\Phi_1,\Phi_1)=\int_{\psi(\beta)=-\psi(0)}\mathcal D\psi\,\ee^{-S_E[\psi]},
\label{APclosure}
\end{equation}
whereas inserting the parity factor $(-1)^{|\Phi_1|}$ in the diagonal contraction produces periodic fermion boundary conditions,
\begin{equation}
Z_{\rm P}(\beta)=\sum_{\Phi_1}(-1)^{|\Phi_1|}K_\beta(\Phi_1,\Phi_1)=\int_{\psi(\beta)=\psi(0)}\mathcal D\psi\,\ee^{-S_E[\psi]}.
\label{Pclosure}
\end{equation}
Thus, the ungraded diagonal contraction gives the familiar Scherk--Schwarz path integral, $Z(\beta)=Z_{\rm AP}(\beta)$, and it counts every boundary datum, and hence every state of the theory on $\Sigma$, with weight one.

This is the path-integral origin of the familiar distinction between the two spin structures on the Euclidean thermal circle~\cite{LaineVuorinen}. It can already be checked with one Grassmann boundary mode: if the positive coefficient kernel in the even and odd sectors is $K={\rm diag}(A,B)$ with $A,B\geq0$, antiperiodic closure gives $Z_{\rm AP}=A+B\geq0$, whereas periodic closure gives $Z_{\rm P}=A-B$. Reflection positivity controls $A$ and $B$ separately, but it does not turn the alternating combination $A-B$ into a positive diagonal sum. All statements below therefore use the ungraded diagonal contraction, corresponding to the Scherk--Schwarz spin structure.

In this language, the convexity derived above is the Cauchy--Schwarz inequality for path-integral kernels. In the basis of boundary data, the state $|\Psi_s\rangle$ has the components $K_s(\Phi_1,\Phi_2)$, where $\Phi_1$ are the boundary data on $\Sigma$ and $\Phi_2$ those on $\bar\Sigma$. Cut a circle of circumference $s+t$ into two cylinders of lengths $s$ and $t$. Using \eqref{gluing} and the Hermiticity of the kernel,
\begin{equation}
Z(s+t)=\sum_{\Phi_1,\Phi_2}K_s(\Phi_1,\Phi_2)K_t(\Phi_2,\Phi_1)=\sum_{\Phi_1,\Phi_2}K_s(\Phi_1,\Phi_2)\overline{K_t(\Phi_1,\Phi_2)},
\end{equation}
which is the overlap \eqref{eq:overlap} written in components. The ordinary Cauchy--Schwarz inequality for the complex coefficients of the two path-integral kernels gives
\begin{equation}
Z(s+t)^2\leq\left(\sum_{\Phi_1,\Phi_2}|K_s(\Phi_1,\Phi_2)|^2\right)\left(\sum_{\Phi_1,\Phi_2}|K_t(\Phi_1,\Phi_2)|^2\right)=Z(2s)\,Z(2t),
\end{equation}
where we used
\begin{equation}
\sum_{\Phi_1,\Phi_2}|K_s(\Phi_1,\Phi_2)|^2=\sum_{\Phi_1,\Phi_2}K_s(\Phi_1,\Phi_2)K_s(\Phi_2,\Phi_1)=Z(2s).
\end{equation}
This is the midpoint inequality \eqref{midpoint}, and therefore \eqref{convex}; the Cauchy--Schwarz inequality used here is the positivity of the $2\times2$ Gram matrix above, written in components.

The diagonal contraction also gives the first inequality directly. Using the gluing law $n$ times and then closing the resulting cylinder gives
\begin{equation}
Z(n\beta)=\sum_{\Phi_1,\ldots,\Phi_n}K_\beta(\Phi_1,\Phi_2)K_\beta(\Phi_2,\Phi_3)\cdots K_\beta(\Phi_n,\Phi_1).
\label{replicaz}
\end{equation}
Here one starts with $n$ open cylinders of length $\beta$, glues their adjacent boundaries with the ordinary local gluing rule, and imposes the antiperiodic identification only when the two remaining ends are finally closed, so there is exactly one antiperiodic fermionic identification around the resulting circle. This is a different operation from taking the $n$-fold cover of an already closed antiperiodic circle, which would have holonomy $(-1)^n$. Because $K_{n\beta}$ is itself positive semidefinite, $Z(n\beta)$ is real and nonnegative, so by the triangle inequality,
\begin{align}
Z(n\beta)=\left|Z(n\beta)\right|&=\left|\sum_{\Phi_1,\ldots,\Phi_n}K_\beta(\Phi_1,\Phi_2)K_\beta(\Phi_2,\Phi_3)\cdots K_\beta(\Phi_n,\Phi_1)\right|\nonumber\\
&<\sum_{\Phi_1,\ldots,\Phi_n}\left|K_\beta(\Phi_1,\Phi_2)K_\beta(\Phi_2,\Phi_3)\cdots K_\beta(\Phi_n,\Phi_1)\right|.
\end{align}
Applying \eqref{kernelCS} to every factor in each cyclic product gives
\begin{align}
\left|K_\beta(\Phi_1,\Phi_2)\cdots K_\beta(\Phi_n,\Phi_1)\right|&<\prod_{j=1}^n\sqrt{K_\beta(\Phi_j,\Phi_j)K_\beta(\Phi_{j+1},\Phi_{j+1})}\nonumber\\
&=K_\beta(\Phi_1,\Phi_1)\cdots K_\beta(\Phi_n,\Phi_n),
\end{align}
where $\Phi_{n+1}=\Phi_1$ and each diagonal element appears exactly twice under the square roots. Therefore
\begin{equation}
Z(n\beta)<\sum_{\Phi_1,\ldots,\Phi_n}K_\beta(\Phi_1,\Phi_1)\cdots K_\beta(\Phi_n,\Phi_n)=\left(\sum_{\Phi_1}K_\beta(\Phi_1,\Phi_1)\right)^n ,
\end{equation}
so
\begin{equation}
\boxed{Z(n\beta)< Z(\beta)^n,\qquad n=2,3,\ldots}\,.
\label{replicaineq}
\end{equation}
Unlike \eqref{midpoint}, this inequality is not invariant under $Z\to\lambda Z$: it uses the fact that the diagonal contraction counts every boundary datum with weight one.

Equality requires $|K_\beta(\Phi_1,\Phi_2)|^2=K_\beta(\Phi_1,\Phi_1)K_\beta(\Phi_2,\Phi_2)$ for all pairs of boundary data with nonzero diagonal weight, i.e., a kernel of rank one on its support. Any theory with a nonzero reflection-positive connected fluctuation has rank at least two. For two boundary functionals $F_1=1$ and $F_2=\mathcal O-\langle\Theta F_1\mathcal O\rangle F_1/\langle\Theta F_1F_1\rangle$, the Gram determinant $\langle\Theta F_1F_1\rangle\langle\Theta F_2F_2\rangle-|\langle\Theta F_1F_2\rangle|^2$ is strictly positive whenever the reflected connected two-point function of $\mathcal O$ is nonzero. Hence for any nontrivial theory, the inequality \eqref{replicaineq} is strict at finite volume.

Combining the two inequalities gives the slope bound without reference to zero temperature. A convex function lies above each of its tangent lines, so for every integer $n>1$,
\begin{equation}
W(n\beta)> W(\beta)+(n-1)\beta\,\partial_\beta W(\beta),
\label{convexbound}
\end{equation}
while \eqref{replicaineq} gives $W(n\beta)< nW(\beta)$. Combining the two yields $(n-1)\bigl[W(\beta)-\beta\partial_\beta W(\beta)\bigr]>0$, which is \eqref{eq:log-slope-bound-W}. If $W$ is convex but not differentiable at some $\beta$, every subgradient $p\in\partial W(\beta)$ obeys
\begin{equation}
W(y)> W(\beta)+p(y-\beta).
\end{equation}
Taking $y=n\beta$ and combining with $W(n\beta)< nW(\beta)$ gives
\begin{equation}
W(\beta)-\beta p>0,
\end{equation}
so the one-sided versions of \eqref{eq:log-slope-bound-W} hold even at a nonanalytic point.

The charge decomposition also takes an explicit form. The symmetry generated by the charges $Q_I$ acts on boundary data, and we can choose the basis $\{e_{\Phi_1}\}$ to consist of eigenfunctionals of definite charge $q_{\Phi_1}$. Since the Euclidean action is invariant, the cylinder kernel commutes with the symmetry, so $K_\ell(\Phi_1,\Phi_2)$ vanishes unless $\Phi_1$ and $\Phi_2$ carry the same charge. The kernel is block-diagonal in charge, and each block is positive semidefinite by \eqref{kernelCS}. Closing the cylinder with a holonomy $\Omega=\ee^{\ii a^IQ_I}$ around the circle means gluing the final boundary data to the symmetry-rotated initial data, which in the charge basis simply inserts the phase $\ee^{\ii a\cdot q_{\Phi_1}}$:
\begin{align}
&Z(\beta,a)=\sum_{\Phi_1}\ee^{\ii a\cdot q_{\Phi_1}}K_\beta(\Phi_1,\Phi_1)=\sum_q\ee^{\ii a\cdot q}\,Z_q(\beta),\\ &Z_q(\beta)=\sum_{\Phi_1:\,q_{\Phi_1}=q}K_\beta(\Phi_1,\Phi_1)>0 .
\end{align}
This is \eqref{eq:charge-decomposition}, with the partition functions of the charge sectors given explicitly as diagonal sums of a positive kernel, and \eqref{eq:Z-a-bound} and \eqref{eq:W-aa-negative} follow as before.

This form of the argument also shows why it needs the antiperiodic spin structure. For periodic fermion boundary conditions, the parity factors in \eqref{Pclosure} obstruct the argument at its first essential step. Positivity of $K_\beta$ gives control over $\sum_{\Phi_1}K_\beta(\Phi_1,\Phi_1)$, not over the alternating combination $\sum_{\Phi_1}(-1)^{|\Phi_1|}K_\beta(\Phi_1,\Phi_1)$. Consequently neither $Z_{\rm P}(n\beta)\leq Z_{\rm P}(\beta)^n$, the log-convexity of $Z_{\rm P}$, nor the positivity of the charge-sector weights follows from reflection positivity. The antiperiodic spin structure is therefore not an auxiliary convention in this argument. It is precisely the spin structure for which closing the reflection-positive Euclidean cylinder produces the positive, ungraded contraction required by Cauchy--Schwarz. This is why the bounds apply to Scherk--Schwarz compactifications and not to supersymmetric circle compactifications, for which $Z_{\rm P}$ is the Witten index~\cite{Witten:1982df} and the potential vanishes identically. We return to this point, and to the more general twisted boundary conditions, in the companion paper~\cite{PartII}.

\subsubsection{Hilbert-space phrasing}
We now give the second rephrasing. The derivations above used the Euclidean functional integral, reflection positivity, and locality under cutting and gluing. The same consequences follow from the Hilbert-space structure of a unitary Lorentzian theory and nothing else, which shows that they do not depend on the existence of a path-integral representation and that they apply to any real perturbative 1PI effective action that describes unitary time evolution, in the sense made precise in Section~\ref{subsec:pfromnp}. This is also the most intuitive form of the argument: the positivity of the Gram matrix \eqref{eq:gram-positivity} becomes the positivity of the density of states.

We emphasize that nothing in the argument assumes the validity of a local effective field theory. The ``fields'' whose transition amplitudes we consider may equally well be string fields, and the Hilbert space may be that of a string theory, as long as time evolution on it is unitary. We therefore expect the inequalities to hold even at temperatures at which the effective field theory of the light modes is no longer valid and stringy effects have turned on, provided the potential is still real; in string theory, this is the regime between the scale at which the light-field description fails and the Hagedorn temperature, which is where the potential becomes complex, as discussed in the companion paper~\cite{PartII}.

Let $\{|\Phi_1\rangle\}$ be a complete orthonormal set of states of the theory on a constant-time slice, and consider the Lorentzian transition amplitudes $A_t(\Phi_1,\Phi_2)=\langle\Phi_1|U(t)|\Phi_2\rangle$ generated by the time-evolution operator $U(t)$. Unitarity and time-translation symmetry together require $U(t)^\dagger U(t)=1$ and $U(t_1+t_2)=U(t_1)U(t_2)$, so a strongly continuous unitary time evolution is generated by a self-adjoint operator $H$, $U(t)=\ee^{-\ii Ht}$, which we assume to be bounded below. Analytically continuing to $t=-\ii\beta$ with $\beta>0$ defines the Euclidean kernel
\begin{equation}
K_\beta(\Phi_1,\Phi_2)\equiv A_{-\ii\beta}(\Phi_1,\Phi_2)=\langle\Phi_1|\ee^{-\beta H}|\Phi_2\rangle .
\label{effKdef}
\end{equation}
Positivity of the kernel now follows directly from positivity of Lorentzian norms: for arbitrary complex coefficients $c_{\Phi_1}$ and $|\chi\rangle=\sum_{\Phi_1}c_{\Phi_1}|\Phi_1\rangle$,
\begin{equation}
\sum_{\Phi_1,\Phi_2}\overline{c_{\Phi_1}}\,K_\beta(\Phi_1,\Phi_2)\,c_{\Phi_2}=\langle\chi|\ee^{-\beta H}|\chi\rangle=\left\|\ee^{-\beta H/2}|\chi\rangle\right\|^2\geq0 ,
\end{equation}
so
\begin{equation}
K_\beta=\ee^{-\beta H}\succeq0 .
\label{effKpositive}
\end{equation}
The composition law survives the continuation, $K_{\beta_1+\beta_2}=K_{\beta_1}K_{\beta_2}$ and $K_{n\beta}=K_\beta^n$, and the partition function is the trace of $K_\beta$.

For bosonic degrees of freedom, the trace over coherent states $|z\rangle$ glues the final configuration to the initial one periodically; for fermionic degrees of freedom, the completeness relation of Grassmann coherent states, $1=\int\dd\bar\eta\,\dd\eta\,\ee^{-\bar\eta\eta}|\eta\rangle\langle\bar\eta|$, gives for an operator $\mathcal O$ that is even in the fermions
\begin{equation}
\operatorname{Tr}\,\mathcal O=\int\dd\bar\eta\,\dd\eta\,\ee^{-\bar\eta\eta}\,\langle-\bar\eta|\,\mathcal O\,|\eta\rangle ,
\label{eq:grassmann-trace}
\end{equation}
where the minus sign in $\langle-\bar\eta|$ arises from moving the Grassmann-odd coherent-state variable through the Grassmann-odd states in the sum over the Fock basis. The trace therefore identifies the final Grassmann variable with minus the initial one: the fermions are antiperiodic around the Euclidean circle, and $Z(\beta)=\Tr K_\beta$ is exactly the Scherk--Schwarz path integral \eqref{eq:ss-potential-definition}, while the graded trace $\Tr(-1)^F\mathcal O$ would produce periodic fermions.

In this language, the state prepared by the cylinder of length $s$ is the unnormalized thermofield-double state. Let $|r\rangle$ be an orthonormal basis of eigenstates of $H$, with energies $E_r$. Then
\begin{equation}
|\Psi_s\rangle=\sum_r\ee^{-sE_r}\,|r\rangle\otimes\Theta|r\rangle ,
\end{equation}
where $\Theta$ maps the states of the theory on $\Sigma$ to those on $\bar\Sigma$, and since $\Theta$ is antiunitary, $\langle\Psi_s|\Psi_t\rangle=\sum_r\ee^{-(s+t)E_r}=\Tr\,\ee^{-(s+t)H}=Z(s+t)$, which is \eqref{eq:overlap}. The Gram positivity \eqref{eq:gram-positivity} becomes
\begin{equation}
\sum_{i,j}\overline{c_i}\,c_j\,Z(s_i+s_j)=\sum_r\Bigl|\sum_jc_j\,\ee^{-s_jE_r}\Bigr|^2\geq0 ,
\end{equation}
and the measure \eqref{eq:widder} is the density of states, $\dd\mu(E)=\sum_r\delta(E-E_r)\,\dd E$, in which every state appears with weight one, so that the weight of each energy is its degeneracy. This is the normalization that the slope bound requires, and it is what the following arguments use.

Since $K_\beta$ is positive semidefinite, its eigenvalues $\ee^{-\beta E_r}$ are nonnegative, and for nonnegative numbers,
\begin{equation}
\sum_r\ee^{-n\beta E_r}<\left(\sum_r\ee^{-\beta E_r}\right)^n
\end{equation}
because the right-hand side contains all the terms of the left-hand side plus nonnegative cross terms. Hence
\begin{equation}
Z(n\beta)=\Tr\,K_\beta^n< Z(\beta)^n,
\end{equation}
which is \eqref{replicaineq}, with equality only for a one-dimensional Hilbert space.

The same holds for any real $q>1$. The thermal density matrix
\begin{equation}
\varrho_\beta=\frac{\ee^{-\beta H}}{Z(\beta)}
\end{equation}
has eigenvalues $p_r=\ee^{-\beta E_r}/Z(\beta)\in[0,1]$ with $\sum_rp_r=1$, so
\begin{equation}
\Tr\,\varrho_\beta^q=\sum_rp_r^q=\frac{Z(q\beta)}{Z(\beta)^q}<1
\end{equation}
for $q>1$ and $\geq1$ for $0<q<1$, which is the positivity of the R\'enyi entropies~\cite{Renyi1961}
\begin{equation}
S_q=\frac{1}{1-q}\log\Tr\,\varrho_\beta^q.
\end{equation}
In terms of $W$,
\begin{equation}
W(q\beta)< qW(\beta),\qquad q>1,
\end{equation}
and
\begin{equation}
W(q\beta)> qW(\beta),\qquad 0<q<1,
\end{equation}
i.e., $W(\beta)/\beta$ is non-increasing, which is the finite form of \eqref{eq:slope_bound} and \eqref{eq:log-slope-bound-W}, recovered as $q\to1$.

Convexity follows by differentiating $Z=\Tr\,\ee^{-\beta H}$,
\begin{equation}
\partial_\beta^2W=\frac{Z\operatorname{Tr}\left(H^2\ee^{-\beta H}\right)-\left[\operatorname{Tr}\left(H\ee^{-\beta H}\right)\right]^2}{Z^2}>0 ,
\label{effsecond}
\end{equation}
by the Hilbert--Schmidt Cauchy--Schwarz inequality $|\Tr(A^\dagger B)|^2\leq\Tr(A^\dagger A)\Tr(B^\dagger B)$ applied to $A=\ee^{-\beta H/2}$ and $B=H\ee^{-\beta H/2}$, with equality only if $H$ is a multiple of the identity on the states contributing to the trace. \eqref{effsecond} is of course the variance of the energy. Finally, if $Q_I$ are commuting Hermitian charges that commute with $H$, then
\begin{equation}
Z(\beta,a)=\Tr\bigl[\ee^{\ii a\cdot Q}\ee^{-\beta H}\bigr]=\sum_q\ee^{\ii a\cdot q}\Tr_{\HH_q}\ee^{-\beta H}
\end{equation}
with $\Tr_{\HH_q}\ee^{-\beta H}>0$ the trace over the subspace $\HH_q$ of charge $q$, which is \eqref{eq:charge-decomposition}, and
\begin{equation}
\left.\partial_{a^I}\partial_{a^J}W\right|_{a=0}=-\bigl(\langle Q_IQ_J\rangle-\langle Q_I\rangle\langle Q_J\rangle\bigr)\prec0,
\end{equation}
which is \eqref{eq:W-aa-negative}. Thus positivity of norms, the composition law of time evolution, and the existence of conserved charges reproduce all three inequalities.

\subsubsection{Translation to potential bounds}
Finally, we translate the three inequalities into bounds on the potential in lower-dimensional Planck units, using $W(\beta,\phi,a)=-\Vol\VSS(\rho,\phi,a)$ and the dictionary of Section~\ref{subsec:frames}. By \eqref{eq:W-densities}, the three inequalities are the positivity of $s$, $c_V$, and $\chi$, and the translation reproduces the thermodynamic bounds of Section~\ref{subsec:thermo-bounds}, now derived from unitarity.

For the slope bound, since \eqref{eq:log-slope-bound-W} and \eqref{convex} are homogeneous in $W$ and invariant under rescalings of $\beta$, we may write them in higher-dimensional Planck units as
\begin{equation}
\left(1-\bhat\partial_{\bhat}\right)\hVSS<0 ,\qquad \bhat^2\partial^2_{\bhat}\hVSS<0 .
\label{eq:bounds-hatV}
\end{equation}
Using $\hVSS=\ee^{\frac d2c_d\rho}\cVSS$ and $\bhat\partial_{\bhat}=\alpha_d^{-1}\partial_{\rho}$ from \eqref{eq:phi-def}, the first becomes
\begin{align}
\left(1-\bhat\partial_{\bhat}\right)\hVSS&=\left(1-\alpha_d^{-1}\partial_\rho\right)\left(\ee^{\frac d2c_d\rho}\,\cVSS\right)=\ee^{\frac d2c_d\rho}\left[\cVSS-\alpha_d^{-1}\Bigl(\tfrac d2c_d\,\cVSS+\partial_\rho\cVSS\Bigr)\right]\nonumber\\
&=-\ee^{\frac d2c_d\rho}\,\alpha_d^{-1}\left(\partial_{\rho}\cVSS+c_d\,\cVSS\right)<0 ,
\label{eq:slope-translation}
\end{align}
where in the last step we used $\alpha_d-\frac d2c_d=\alpha_d\bigl(1-\frac{d}{d-2}\bigr)=-c_d$. Therefore,
\begin{equation}
\boxed{\partial_{\rho}\cVSS>-c_d\,\cVSS}\,,
\label{eq:slope-bound}
\end{equation}
which is the slope bound \eqref{eq:slope_bound}, and thus \eqref{eq:log-slope-bound-W} is equivalent to positivity of entropy.

Note that this bound is not a statement about an arbitrary scalar direction. It is a sharp statement about the canonically normalized Scherk--Schwarz radion, with the sign convention in which $\rho$ increases with the circle size. For $\cVSS>0$, it bounds the rate at which the potential can decrease towards decompactification, $-\partial_\rho\cVSS/\cVSS<c_d$; for $\cVSS<0$, it requires the potential to increase towards decompactification at a rate $\partial_\rho\cVSS/|\cVSS|>c_d$. Equivalently, \eqref{eq:slope-bound} states that
\begin{equation}
F(\rho)\equiv\ee^{c_d\rho}\,\cVSS(\rho)\quad\text{is increasing in }\rho .
\label{eq:F-monotonic}
\end{equation}
By \eqref{eq:planck-normalized-dictionary}, $F=\fhat$ is the free-energy density in higher-dimensional Planck units, and since $\partial_\rho=-\alpha_d\that\partial_{\that}$, $\partial_\rho F=\alpha_d\that\,\shat$, so \eqref{eq:F-monotonic} is the statement that the free-energy density decreases with temperature. In fact, the finite form \eqref{replicaineq} together with its extension to all real $n>1$ through the R\'enyi entropies gives directly that $W(\beta)/\beta=-\Vol f$ is non-increasing in $\beta$, i.e., that $F$ is non-decreasing, without any differentiability assumption.

For the curvature bound, we use
\begin{equation}
\bhat^2\partial_{\bhat}^2=(\bhat\partial_{\bhat})^2-\bhat\partial_{\bhat}=\alpha_d^{-2}\partial_\rho^2-\alpha_d^{-1}\partial_\rho
\end{equation}
acting on $\hVSS=\ee^{\frac d2c_d\rho}\cVSS$ to find
\begin{align}
\bhat^2\partial^2_{\bhat}\hVSS&=\ee^{\frac d2c_d\rho}\,\alpha_d^{-2}\Bigl[\bigl(\partial_\rho+\tfrac d2c_d\bigr)^2-\alpha_d\bigl(\partial_\rho+\tfrac d2c_d\bigr)\Bigr]\cVSS\nonumber\\
&=\ee^{\frac d2c_d\rho}\,\alpha_d^{-2}\Bigl[\partial_\rho^2+\bigl(d\,c_d-\alpha_d\bigr)\partial_\rho+\tfrac d2c_d\bigl(\tfrac d2c_d-\alpha_d\bigr)\Bigr]\cVSS\nonumber\\
&=\ee^{\frac d2c_d\rho}\,\alpha_d^{-2}\Bigl[\partial_\rho^2\cVSS+\tfrac{d+2}{2}c_d\,\partial_\rho\cVSS+\tfrac d2c_d^2\,\cVSS\Bigr]<0 ,
\label{eq:curvature-translation}
\end{align}
where we used $\frac d2c_d-\alpha_d=c_d$ and $d\,c_d-\alpha_d=\frac{d+2}{2}c_d$. Therefore,
\begin{equation}
\boxed{\partial_{\rho}^2\cVSS+\frac{d+2}{2}c_d\,\partial_{\rho}\cVSS+\frac{d}{2}c_d^2\,\cVSS<0}\,,
\label{eq:curvature-bound-unitarity}
\end{equation}
which is the curvature bound \eqref{eq:curvature-bound}, and thus \eqref{convex} is equivalent to positivity of specific heat.

In terms of $F$, substituting $\cVSS=\ee^{-c_d\rho}F$, $\partial_\rho\cVSS=\ee^{-c_d\rho}(F'-c_dF)$, and $\partial^2_\rho\cVSS=\ee^{-c_d\rho}(F''-2c_dF'+c_d^2F)$ into \eqref{eq:curvature-bound-unitarity}, the terms proportional to $F$ cancel and
\begin{equation}
F''+\Bigl(\tfrac{d+2}{2}-2\Bigr)c_dF'=F''+\alpha_dF'<0\quad\Longleftrightarrow\quad\bigl(F'\ee^{\alpha_d\rho}\bigr)'<0 .
\label{eq:F-curvature}
\end{equation}
Since $\that=\ee^{-\alpha_d\rho}$, $F'\ee^{\alpha_d\rho}=\alpha_d\,\shat$, so \eqref{eq:F-curvature} is the statement that the entropy density increases with temperature. Together with \eqref{eq:F-monotonic}, this is a convenient way to remember the two radion bounds: $F$ is increasing, and $F'\ee^{\alpha_d\rho}$ is decreasing. The slope and curvature bounds can also be written as the chain
\begin{equation}
\boxed{\frac{2}{d+2}\,\partial^2_{\rho}\cVSS+\frac{d}{d+2}c_d^2\,\cVSS<-c_d\,\partial_{\rho}\cVSS< c_d^2\,\cVSS}\,,
\label{eq:combined-bounds}
\end{equation}
which is the most convenient form for the discussion of critical points.

For the axion bound, $\partial_a\partial_aW=-\Vol\,\partial_a\partial_a\VSS$, so \eqref{eq:W-aa-negative} gives
\begin{equation}
\boxed{\left.\frac{\partial^2\VSS}{\partial a^I\partial a^J}\right|_{a=0}\succ0}\, ,
\label{eq:axion-hessian-bound}
\end{equation}
which is the axion bound \eqref{eq:hessian-a}, and thus \eqref{eq:W-aa-negative} is equivalent to positivity of charge susceptibility. Since the kinetic matrix $K_{IJ}$ of \eqref{eq:axion-kinetic} is positive definite, the physical axion mass matrix $K^{-1}\partial_I\partial_J\VSS$, whose eigenvalues are those of $K^{-1/2}(\partial_I\partial_J\VSS)K^{-1/2}$, has positive eigenvalues. The Wilson-line axions of the Scherk--Schwarz circle are not tachyonic at trivial holonomy.

A comment on the choice of basis is in order when the gauge kinetic matrix $(1/g^2)_{IJ}$ is not diagonal. The variables $a^I$ are periodic, with periodicities fixed by the charge lattice of the parent theory, and the linear change of variables that diagonalizes $K_{IJ}$ generally maps the periodic $a^I$ to combinations that are not periodic, so the canonically normalized axions need not be periodic fields. This does not affect the conclusion. The statement that the mass matrix has positive eigenvalues is a statement about the pair of quadratic forms $(K,\partial\partial\VSS)$ at the single point $a=0$, and it is invariant under any linear change of basis of the axions, whether or not the new basis respects the periodicities. At the point where the Wilson lines are turned off, all axions have positive real masses squared, in whatever basis one chooses to describe them locally. Moreover, \eqref{eq:Z-a-bound} gives, wherever the potential is real,
\begin{equation}
\VSS(\rho,\phi,a)\geq\VSS(\rho,\phi,0)\quad\text{for all }a ,
\label{eq:global-minimum}
\end{equation}
and where $Z(\beta,a)$ is complex, the same holds for the real part of the potential.

At fixed radius and fixed remaining moduli, the trivial holonomy is the global minimum of the potential over all real holonomies. A Wilson line can only raise the potential of a Scherk--Schwarz compactification at fixed radius; in particular the familiar mechanism by which Wilson lines flip the sign of the Casimir energy, by effectively exchanging the boundary conditions of charged bosons and fermions, always costs energy relative to $a=0$. This is the compactification counterpart of the statement that the free energy at imaginary chemical potential is minimal at vanishing chemical potential~\cite{Roberge:1986mm}. The statement \eqref{eq:axion-hessian-bound} is local. It does not constrain the shape of the periodic axion potential away from $a=0$, which cannot be globally convex unless it is flat.

\subsection{Perturbative and non-perturbative potentials}
\label{subsec:pfromnp}

The arguments of Section~\ref{subsec:unitarity-bounds} apply to the logarithm of a positive thermal trace, or of a reflection-positive Euclidean path integral. In their Hilbert-space form, they require a Hermitian operator $H$, bounded below, such that $-\Vol\VSS=\log\Tr\,\ee^{-\beta H}$. For the exact potential, $H$ is the full Hamiltonian of the Lorentzian higher-dimensional theory on $\RR^{1,d}$. What one computes in practice, however, is the perturbative 1PI potential, and it is this potential, rather than the exact one, that describes homogeneous states in the regions where the exact potential is flat (Appendix~\ref{app:potentials}). In this subsection, we show that the perturbative potential also has a Hilbert-space interpretation: it is the logarithm of the thermal trace over a smaller Hilbert space, limited to perturbative states. The bounds therefore apply to it for the same reason as to the exact potential, and they are strictly satisfied.

Suppose $g$ is a coupling that we can use to organize the perturbative expansion, such as the string coupling of a string theory or the loop-counting parameter of a quantum field theory coupled to gravity. Perturbation theory is an expansion around a homogeneous semiclassical state $|\Omega_i\rangle$, where $i$ labels the homogeneous states; in the thermal channel, $|\Omega_i\rangle$ is a homogeneous vacuum of the parent theory around the background, and its thermal excitations at temperature $T$ form a phase of the parent theory. We define the perturbative Hilbert space $\HH_i$ as the space of states that can be reached from $|\Omega_i\rangle$ by processes whose Euclidean action, measured relative to that of $|\Omega_i\rangle$, is polynomially bounded for small $g$,
\begin{equation}
\HH_i=\overline{\operatorname{span}}\bigl\{|\psi\rangle\,:\,S_E[\Omega_i\to\psi]\ \text{is polynomially bounded as}\ g\to0\bigr\},
\label{eq:pert-hilbert}
\end{equation}
where $S_E[\Omega_i\to\psi]$ is the smallest such action of a process that takes $|\Omega_i\rangle$ to $|\psi\rangle$. These are the multiparticle states of the perturbative quanta around $|\Omega_i\rangle$, which are prepared by acting on it with products of the fields, together with everything they evolve into through the interactions of perturbation theory. Non-perturbative processes are excluded: creating a soliton, such as a magnetic monopole or a D-brane, a domain wall, or a bubble of another homogeneous state, or tunneling through an instanton, costs an action that grows as an inverse power of the coupling, $S_E\propto g^{-k}$ with $k>0$, so its amplitude vanishes faster than any power of $g$,
\begin{equation}
g^{-N}\,\ee^{-S_E}\to0\quad\text{as}\ g\to0,\ \text{for every}\ N .
\label{eq:np-amplitude}
\end{equation}
The Hamiltonian of the perturbative states is the restriction of $H$ to $\HH_i$, $H_i\equiv P_iHP_i$, where $P_i$ is the projector onto $\HH_i$. It is Hermitian and bounded below, since $\langle\psi|H_i|\psi\rangle=\langle\psi|H|\psi\rangle$ for every $|\psi\rangle\in\HH_i$, and since $H$ connects $\HH_i$ to its complement only through non-perturbative processes, $H_i$ generates the time evolution of perturbative states up to effects of the form \eqref{eq:np-amplitude}. If a field that enters the loops of the perturbative expansion is tachyonic, the expansion is around a saddle that does not define such a state: the Hamiltonian of its quadratic fluctuations is not bounded below, the trace over them diverges, and the perturbative series, defined by analytic continuation, is asymptotic to a complex function rather than to the logarithm of a positive trace. This is the case excluded throughout this paper and analyzed in the companion paper~\cite{PartII}.

The perturbative potential around the state $i$ is the potential of the thermal ensemble of perturbative states,
\begin{equation}
\VSS^{\rm pert}=-\lim_{\Vol\to\infty}\frac{1}{\Vol}\log\Tr_{\HH_i}\ee^{-\beta H_i} .
\label{eq:Vpert-sector}
\end{equation}
In the Euclidean path integral, the trace over $\HH_i$ is the integral over the fluctuations around the homogeneous saddle whose action is polynomially bounded, which is what perturbation theory computes diagram by diagram. Its expansion in $g$ is therefore the perturbative series,
\begin{equation}
\VSS^{\rm pert}(\rho,\phi;g)\sim\sum_{n\geq0}g^n\,\VSS^{(n)}(\rho,\phi),\qquad g\to0 .
\label{eq:asymptotic-expansion}
\end{equation}
This is an asymptotic expansion in $g$. The series generally has zero radius of convergence, and the precise statement is that, for every $N$, the truncation $\VSS^{[N]}\equiv\sum_{n=0}^{N}g^n\,\VSS^{(n)}$ obeys
\begin{equation}
\bigl|\VSS^{\rm pert}-\VSS^{[N]}\bigr|\leq C_N\,g^{N+1}
\label{eq:asymptotic-remainder}
\end{equation}
for all sufficiently small $g$, with $C_N$ independent of $g$. Effects of the form \eqref{eq:np-amplitude} are smaller than $C_Ng^{N+1}$ for every $N$, and are therefore invisible in \eqref{eq:asymptotic-expansion}. Resumming lower-order corrections into the propagators, as in Appendix~\ref{app:perturbative}, reorganizes the terms of order higher than $N$ and does not affect the statements below. Since $\VSS$ and $\beta f$ are the same Euclidean quantity, their expansions coincide term by term, $\VSS^{(n)}=\beta f^{(n)}$, which is \eqref{eq:order-by-order}.

The perturbative Hilbert space is smaller than the full one, and the difference between the two potentials is non-perturbative. Since $H_i$ is the restriction of $H$ to a subspace, the min-max principle bounds its $n$-th lowest eigenvalue from below by the $n$-th lowest eigenvalue of $H$, so $\Tr_{\HH_i}\ee^{-\beta H_i}\leq\Tr\,\ee^{-\beta H}$, and
\begin{equation}
\VSS=\VSS^{\rm pert}+\VSS^{\rm np},\qquad \VSS^{\rm np}\leq0 ,
\label{eq:pert-np}
\end{equation}
where $\VSS^{\rm pert}$ is analytic in the background fields and has the asymptotic expansion \eqref{eq:asymptotic-expansion}, while $\VSS^{\rm np}$ contains what the expansion misses. It has two sources. The first is the states outside $\HH_i$ and the non-perturbative processes that connect $\HH_i$ to them, which are invisible in \eqref{eq:asymptotic-expansion}. If the homogeneous state is only metastable, these processes make it decay through the nucleation of bubbles at a rate that is exponentially small at weak coupling, which gives the potential of the metastable state an imaginary part~\cite{Coleman:1977py,Callan:1977pt}, while \eqref{eq:Vpert-sector}, which does not include them, is real. The second is the competition between different homogeneous states. Transitions between them require domain walls whose area grows with the volume, so in the infinite-volume limit the perturbative Hilbert spaces of the different homogeneous states become superselection sectors, and, up to the contributions of states that contain non-perturbative excitations,
\begin{equation}
\Tr\,\ee^{-\beta H}=\sum_i\Tr_{\HH_i}\ee^{-\beta H_i} .
\label{eq:sector-decomposition}
\end{equation}
In infinite volume, \eqref{eq:sector-decomposition} is dominated by the sector of lowest free energy, so the full potential is the minimum of the perturbative parts of the different sectors: $\VSS^{\rm np}$ vanishes to all orders in $g$ where the state $i$ dominates, and the full potential is non-analytic where two sectors exchange dominance, as at a first-order phase transition. At fixed expectation value of the moduli, rather than fixed background, the same competition produces the Maxwell construction of Appendix~\ref{app:nonperturbative}.

The bounds apply to the perturbative potential for the same reason as to the exact one. On $\HH_i$, $\ee^{-\beta H_i}$ is a positive operator, it obeys the composition law $\ee^{-\beta_1H_i}\ee^{-\beta_2H_i}=\ee^{-(\beta_1+\beta_2)H_i}$, and its trace counts every perturbative state with weight one. The charges that preserve the sector, which include the charges of every symmetry that leaves $|\Omega_i\rangle$ invariant, since a symmetry transformation costs no action, commute with $P_i$ and therefore with $H_i$, so the trace over $\HH_i$ has the charge decomposition \eqref{eq:charge-decomposition}. The thermal trace over $\HH_i$ is the canonical ensemble of the perturbative spectrum, so the correspondence also holds for the perturbative potential, $\VSS^{\rm pert}=\beta f^{\rm pert}$, with $f^{\rm pert}$ the free-energy density of the homogeneous thermal state built around the background, and every argument of Section~\ref{subsec:unitarity-bounds} applies to \eqref{eq:Vpert-sector} verbatim, with $H$ replaced by $H_i$. The perturbative part of the potential obeys all three bounds wherever it is real; the only difference from the exact potential is that the trace is taken over a smaller Hilbert space. These are statements about the function \eqref{eq:Vpert-sector}, which is the logarithm of a positive trace, and not about the individual coefficients of \eqref{eq:asymptotic-expansion} or its truncations $\VSS^{[N]}$, which are not in general logarithms of positive traces and do not correspond to Hamiltonians of their own.

Finally, the inequalities are strictly satisfied by the perturbative potential. At finite volume, the three inequalities are strict whenever more than one state contributes to the ensemble and the spectrum contains states of different energies and different charges, respectively. In the infinite-volume limit, which is the one relevant for a potential in $d\geq3$ noncompact dimensions, the inequalities are statements about densities, $s\geq0$, $c_V\geq0$, and $\chi\succeq0$, and the question is whether they can be saturated. For both the perturbative and non-perturbative potentials, they cannot. 

The perturbative potential at a background $\phi$ is the free energy of a homogeneous semiclassical state built around that background, whose entropy, specific heat, and charge susceptibility are extensive in the elementary sense: they grow in proportion to the volume, and the densities of a state in a large box are, up to boundary effects, identical to the densities in any of its sub-boxes. Concretely, the states of $\HH_i$ are multiparticle states of the perturbative quanta, whose energies $E_s$ add up to the energy of the state up to corrections suppressed by powers of $g$, so the thermal ensemble over $\HH_i$ is a weakly interacting gas in which every mode fluctuates independently. The specific heat is then the sum of the energy variances of the modes,
\begin{equation}
c_V=\beta^2\sum_s\int\frac{\dd^dp}{(2\pi)^d}\frac{E_s^2\,\ee^{\beta E_s}}{(\ee^{\beta E_s}\mp1)^2}+\ldots ,
\label{eq:gas-cv}
\end{equation}
where the dots are suppressed by powers of $g$, and the susceptibility is the sum of their charge variances, as computed in Section~\ref{subsec:thermo-bounds}. Every mode contributes a strictly positive amount at any nonzero temperature, so $c_V>0$, and since $s(0)\geq0$,
\begin{equation}
s(T)=s(0)+\int_0^T\frac{\dd T'}{T'}\,c_V(T')>0 .
\end{equation}
Similarly, $\chi\succ0$ if the charged perturbative spectrum spans every nontrivial charge direction. The charge completeness conjecture states that every charge allowed by the gauge group is represented in the spectrum~\cite{Polchinski:2003bq,Banks:2010zn,Harlow:2018tng}, but not necessarily by perturbative states: a charge carried only by non-perturbative states, such as the Ramond--Ramond charges carried by D-branes in string theory, has a susceptibility that vanishes to all orders in $g$, and the corresponding Wilson-line axion acquires its mass only non-perturbatively. With this qualification for the axion bound, this is why the bounds in Section~\ref{subsec:thermo-bounds} were written as strict inequalities.

For the non-perturbative potential, the corresponding free energy is not necessarily the free energy of a homogeneous semiclassical state. The clearest example is the Maxwell construction of Appendix~\ref{app:potentials}. In the region between two phases, the exact potential at a field value $\phi$ is the free energy of a state that is not homogeneous at all: it is realized only in the infinite-volume limit as the limit of configurations in which the box is divided into two percolating regions, one in each of the two semiclassical phases, with relative volumes fixed by $\phi$ and separated by domain walls whose tension contributes to the free energy an amount that is subleading in the volume. The free energy of such a state is the volume-weighted average of the free energies of the two phases, plus a vanishing domain-wall term. Consequently, the entropy, specific heat, and charge susceptibility are also volume-weighted averages of their values in the homogeneous semiclassical states, for which these quantities are strictly positive. Thus, even when the corresponding free energy does not describe a homogeneous semiclassical state, the bounds hold strictly for non-perturbative potential. 

\subsection{The infinite-volume limit and the absence of higher-derivative inequalities}
\label{subsec:large-volume}

The slope and curvature bounds constrain the first and second derivatives of the potential. Positivity of the Gibbs measure in fact implies an infinite hierarchy of inequalities involving derivatives of all orders, and it is natural to ask whether they give additional constraints on the potential. They do not, and the reason is the infinite volume of the noncompact directions.

Let $H$ be the Hamiltonian of the parent theory on a spatial volume $\Vol$ of $\RR^d$, and let $W(\beta)=\log Z(\beta)=\log\Tr\,\ee^{-\beta H}$. The derivatives of $W$ are the cumulants of the energy with respect to the Gibbs distribution $p_n=\ee^{-\beta E_n}/Z$,
\begin{equation}
\kappa_m\equiv(-\partial_\beta)^mW(\beta),
\label{eq:cumulants}
\end{equation}
so for example,
\begin{equation}
    \kappa_1=\langle E\rangle,\quad\kappa_2=\langle(E-\langle E\rangle)^2\rangle,\quad\kappa_3=\langle(E-\langle E\rangle)^3\rangle,\quad\ldots,
\end{equation}
where $\langle\,\cdot\,\rangle$ denotes the Gibbs average. Positivity of the measure implies that for any polynomial $p$ one has $\langle p(E-\langle E\rangle)^2\rangle\geq0$. Writing $p(x)=\sum_{i=0}^na_ix^i$, this is the statement that the Hankel matrix of central moments $\mu_k=\langle(E-\langle E\rangle)^k\rangle$,
\begin{equation}
\bigl(\mathcal M_n\bigr)_{ij}=\mu_{i+j},\qquad i,j=0,1,\ldots,n ,
\label{eq:hankel}
\end{equation}
is positive semidefinite for every $n$, which is the classical characterization of moment sequences of positive measures~\cite{ShohatTamarkin}. 

In particular, all its leading principal minors are non-negative. Expressing the central moments through the cumulants, $\mu_2=\kappa_2$, $\mu_3=\kappa_3$, $\mu_4=\kappa_4+3\kappa_2^2$, $\mu_5=\kappa_5+10\kappa_3\kappa_2$, $\mu_6=\kappa_6+15\kappa_4\kappa_2+10\kappa_3^2+15\kappa_2^3$, and so on, the first three determinants are
\begin{align}
\det\mathcal M_1&=\kappa_2\;\geq0,
\label{eq:hankel-1}\\
\det\mathcal M_2&=\kappa_2\kappa_4+2\kappa_2^3-\kappa_3^2\;\geq0,
\label{eq:hankel-2}\\
\det\mathcal M_3&=12\kappa_2^6+24\kappa_2^4\kappa_4-24\kappa_2^3\kappa_3^2+2\kappa_2^3\kappa_6+7\kappa_2^2\kappa_4^2-12\kappa_2^2\kappa_3\kappa_5+\ldots-\kappa_4^3\;\geq0 ,
\label{eq:hankel-3}
\end{align}
where the dots in the last line stand for the remaining terms of lower degree in $\kappa_2$. The first of these is the positivity of the energy variance, $\kappa_2=\partial_\beta^2W=\Vol\,T^2c_V\geq0$, which is the curvature inequality. The second constrains the third cumulant, i.e., the third derivative of $W$, in terms of the second and fourth, and so on. At finite volume, there is an infinite tower of inequalities involving higher derivatives of the free energy. Note that the hierarchy is built from the central moments and is therefore invariant under a constant shift of the energy, as the inequalities on a potential must be; the complete-monotonicity inequalities $(-1)^m\partial_\beta^mZ\geq0$, which would follow from the same positivity if the spectrum were non-negative, are not shift invariant and are not the right objects to use.

Now take the volume to infinity. The cumulants of an extensive quantity are extensive,
\begin{equation}
\kappa_m=\Vol\,k_m(\beta),
\qquad
k_m=-(-\partial_\beta)^m\bigl(\beta f\bigr),
\label{eq:extensive-cumulants}
\end{equation}
where $f$ is the free-energy density and the $k_m$ are finite as $\Vol\to\infty$. Substituting into the determinants, each $\det\mathcal M_n$ becomes a polynomial in $\Vol$ whose leading term is easily identified: it is the Hankel determinant of the moments of a Gaussian distribution with variance $\kappa_2$, because in the limit the central moments are dominated by the products of second cumulants, $\mu_{2k}\to(2k-1)!!\,\kappa_2^k$, which is the central limit theorem for the energy of a large system. The Hankel determinants of Gaussian moments are known in closed form from the norms of the Hermite polynomials~\cite{Szego1939}, and one finds
\begin{align}
\det\mathcal M_n&=\Bigl(\prod_{k=1}^{n}k!\Bigr)\kappa_2^{\,n(n+1)/2}\,\bigl[1+O(\Vol^{-1})\bigr]
\nonumber \\&=\Bigl(\prod_{k=1}^{n}k!\Bigr)k_2^{\,n(n+1)/2}\,\Vol^{\,n(n+1)/2}\,\bigl[1+O(\Vol^{-1})\bigr] ,
\label{eq:hankel-large-volume}
\end{align}
as one can check on \eqref{eq:hankel-2} and \eqref{eq:hankel-3}, whose leading terms are $2\kappa_2^3$ and $12\kappa_2^6$. As long as $k_2\geq0$, every determinant with $n\geq2$ is positive for sufficiently large volume regardless of the values of $k_3,k_4,\ldots$. For instance, \eqref{eq:hankel-2} reads
\begin{equation}
k_3^2\leq2\,\Vol\,k_2^3+k_2k_4 ,
\label{eq:hankel-2-density}
\end{equation}
which is a genuine constraint on the third derivative of the free energy at finite volume but is empty as $\Vol\to\infty$. 

The physical reason is the one just stated: in a large system, the energy distribution becomes Gaussian, and a Gaussian saturates none of the higher Hankel inequalities, while its skewness and higher cumulants, which encode the higher derivatives of $f$, are suppressed by powers of $1/\Vol$ relative to the leading terms. The infinite hierarchy of finite-volume inequalities therefore collapses, in the limit relevant for a potential in $d\geq3$ noncompact dimensions, to the single condition $k_2\geq0$, i.e., $c_V\geq0$. There are no inequalities on the third or higher derivatives of the potential along the radion that follow from positivity alone.

The slope bound is not part of this hierarchy: it follows from the replica inequality $W(n\beta)< nW(\beta)$, which uses the trace structure, i.e., the fact that a trace counts every state with weight one, rather than positivity of the spectral measure alone (equivalently, given convexity, it follows from the non-negativity of the zero-temperature entropy, as shown in Section~\ref{subsec:unitarity-bounds}), and it survives the infinite-volume limit as a statement about densities, $s>0$, since both sides of the replica inequality are extensive. Likewise the axion bound, which is the positivity of the charge susceptibility, survives, being also a variance. The complete set of local inequalities on the potential that follow from positivity in infinite volume is therefore $s>0$, $c_V>0$, and $\chi\succ0$, assuming a nontrivial spectrum. 

\subsection{Bounds do not apply outside the Scherk--Schwarz corner}
\label{subsec:counterexample}

We close this section by showing that the curvature inequality is not a general property of scalar potentials in string theory, even in perturbatively controlled and tachyon-free settings, by exhibiting a potential that violates it. The example is the one-loop potential of a non-supersymmetric string theory as a function of the dilaton. 

Consider a tachyon-free non-supersymmetric string theory in $D$ dimensions with a one-loop cosmological constant $\Lambda_1$. In the string frame, the one-loop vacuum energy is independent of the dilaton $\Phi$, since the genus-$g$ contribution to the effective action scales as $\ee^{2(g-1)\Phi}$, so
\begin{equation}
S\supset\frac{1}{2\kappa_D^2}\int\dd^Dx\sqrt{-g_{\rm s}}\;\ee^{-2\Phi}\bigl[R_{\rm s}+4(\partial\Phi)^2\bigr]-\int\dd^Dx\sqrt{-g_{\rm s}}\;\Lambda_1 .
\label{eq:string-frame-action}
\end{equation}
The Einstein frame is reached by the rescaling $g_{{\rm s},\mu\nu}=\ee^{4\Phi/(D-2)}g_{{\rm E},\mu\nu}$, under which $\sqrt{-g_{\rm s}}=\ee^{2D\Phi/(D-2)}\sqrt{-g_{\rm E}}$ and $\ee^{-2\Phi}\sqrt{-g_{\rm s}}\,R_{\rm s}=\sqrt{-g_{\rm E}}\,[R_{\rm E}+\ldots]$, and one obtains the standard result
\begin{equation}
S=\frac{1}{2\kappa_D^2}\int\dd^Dx\sqrt{-g_{\rm E}}\Bigl[R_{\rm E}-\frac{4}{D-2}(\partial\Phi)^2\Bigr]-\int\dd^Dx\sqrt{-g_{\rm E}}\;\Lambda_1\,\ee^{\frac{2D}{D-2}\Phi} .
\label{eq:einstein-frame-dilaton}
\end{equation}
In the normalization of \eqref{eq:radion-kinetic}, in which the canonically normalized field $\varrho$ appears as $\frac{M_D^{D-2}}{2}[R-(\partial\varrho)^2]$, the dilaton is $\varrho=2\Phi/\sqrt{D-2}$, and the potential is the single exponential
\begin{equation}
V(\varrho)=\Lambda_1\,\ee^{\lambda_\Phi\varrho},
\qquad
\lambda_\Phi=\frac{D}{\sqrt{D-2}} ,
\label{eq:dilaton-potential}
\end{equation}
in $D$-dimensional Planck units; weak coupling is $\varrho\to-\infty$. The slope $\lambda_\Phi$ is to be compared with the two constants that appear in the curvature inequality in $D$ dimensions,
\begin{equation}
c_D=\frac{2}{\sqrt{(D-1)(D-2)}},\qquad
\frac D2c_D=\frac{D}{\sqrt{(D-1)(D-2)}},\qquad
\frac{\lambda_\Phi}{\frac D2c_D}=\sqrt{D-1} .
\label{eq:dilaton-slope-comparison}
\end{equation}
The dilaton potential is steeper than $\frac D2c_D$ by the factor $\sqrt{D-1}$ in every dimension: for $D=10$, $\lambda_\Phi=5/\sqrt2\simeq3.54$ against $\frac D2c_D\simeq1.18$ and $c_D\simeq0.24$; for $D=4$, $\lambda_\Phi=2\sqrt2\simeq2.83$ against $\frac D2c_D\simeq1.63$ and $c_D\simeq0.82$.

Now apply the curvature inequality \eqref{eq:curvature-bound}, written for a generic canonically normalized direction $\varrho$, to a single exponential $V=A\ee^{-\lambda\varrho}$ with $\varrho\to+\infty$ the direction in which the potential decays:
\begin{equation}
\begin{aligned}
\partial_\varrho^2V+\frac{D+2}{2}c_D\,\partial_\varrho V+\frac D2c_D^2\,V
&=A\,\ee^{-\lambda\varrho}\Bigl[\lambda^2-\frac{D+2}{2}c_D\lambda+\frac D2c_D^2\Bigr]
\\
&=A\,\ee^{-\lambda\varrho}\,(\lambda-c_D)\Bigl(\lambda-\frac D2c_D\Bigr).
\end{aligned}
\label{eq:exponential-curvature}
\end{equation}
For a positive coefficient $A>0$ the inequality requires this to be negative, i.e.,
\begin{equation}
c_D<\lambda<\frac D2c_D\qquad(A>0),
\label{eq:allowed-window}
\end{equation}
which is the window that the low-temperature expansion of Section~\ref{sec:lowT} will make explicit: a positive exponential must decay towards $\varrho\to\infty$ at a rate between that of a reduced vacuum energy and $\frac D2c_D$, whereas a negative exponential must be steeper than $\frac D2c_D$ or shallower than $c_D$. If instead the potential grows towards $\varrho\to\infty$, $V=A\ee^{+\lambda\varrho}$, the bracket becomes $(\lambda+c_D)(\lambda+\frac D2c_D)>0$, and the inequality is violated for any $A>0$. A positive exponential steeper than $\frac D2c_D$ therefore violates the curvature inequality in either orientation. The dilaton potential \eqref{eq:dilaton-potential} with $\Lambda_1>0$ is of exactly this type: with $\varrho\to-\infty$ the weak-coupling direction in which $V\to0$, its decay rate $\lambda_\Phi=\sqrt{D-1}\,\frac D2c_D$ lies outside the window \eqref{eq:allowed-window}, and with the opposite orientation it is a growing positive exponential. In terms of the thermodynamic variables that the inequality would represent if this were a Scherk--Schwarz radion, it corresponds to a negative specific heat, and, in the orientation where weak coupling is $\varrho\to+\infty$, also to a negative entropy.

The one-loop cosmological constant of the ten-dimensional $SO(16)\times SO(16)$ heterotic string is positive~\cite{AlvarezGaume:1986jb,Dixon:1986iz}, as one expects from the dominance of its massless spectrum with $n_F>n_B$, and the same is true of the recently constructed tachyon-free non-supersymmetric strings in eight, six, and four dimensions~\cite{Baykara:2024nns}, which have a single neutral scalar, the dilaton, and a positive leading-order cosmological constant. In all of these the dilaton potential is the steep positive exponential \eqref{eq:dilaton-potential}, which violates the curvature inequality. There is no contradiction: none of these theories is a Scherk--Schwarz compactification of a supersymmetric parent, the dilaton is not the circumference of an antiperiodic circle, and the arguments of this section never applied to them. What the example shows is that the inequalities are a property of the specific direction in field space that controls the size of a Scherk--Schwarz circle, derived from the specific structure of the Euclidean path integral along that circle, and not a feature of string-theoretic potentials in general. Any attempt to promote them to universal statements about scalar potentials in quantum gravity, for instance as a single-inequality version of the refined de Sitter conjecture~\cite{Ooguri:2018wrx,Garg:2018reu,Andriot:2018mav,Andriot:2018wzk} of the form discussed in Section~\ref{subsec:refined-ds}, would have to contend with these counterexamples. Conversely, the fact that the Scherk--Schwarz corner obeys inequalities that fail elsewhere in the landscape is a first instance of the general theme that motivated this work: restricting attention to a well-understood corner of the landscape allows one to prove sharper statements than those that hold everywhere.

The extent to which the setting itself can be generalized, to periodic spin structures, to circles twisted by other symmetries of the parent, and to internal manifolds more general than a circle, is examined in the companion paper~\cite{PartII}. In brief, the periodic spin structure destroys positivity and leaves only inequalities that relate the potentials of different twists; a generic internal manifold has no modulus that is additive under cutting and gluing, which is what the replica and convexity arguments need; and a circle fibration provides such a modulus only if the circle action is free, in which case, for a Ricci-flat internal space such as the Calabi--Yau manifolds on which supersymmetric parents are most often obtained, the fibration is forced to be trivial up to discrete twists. The bounds are thus a property of Scherk--Schwarz circles rather than of scalar potentials in string theory at large.

\section{The large-radius structure of the potential}
\label{sec:lowT}

\subsection{The two leading contributions at large radius}
\label{subsec:leading}

By Scherk--Schwarz/thermodynamic correspondence, the large-radius contributions to the potential are related to the low-temperature components of the corresponding free-energy density by $\VSS =\beta f$. At low temperatures $T\ll m$ for every massive state of mass $m$ of the parent theory, the free-energy density has the expansion
\begin{equation}
f(T,\phi)=f_0(\phi)-a\,T^{d+1}+\delta f_{\rm massive}(T,\phi),
\label{eq:lowT-expansion-f}
\end{equation}
where the three terms have very different origins. The first, $f_0(\phi)$, is the temperature-independent part: the zero-temperature free-energy density of the parent theory, which may be positive, negative, or zero, and which vanishes for a supersymmetric parent. The second is the thermal free energy of the massless fields, with
\begin{equation}
a=\frac{\Gamma\bigl(\frac{d+1}{2}\bigr)\zeta(d+1)}{\pi^{(d+1)/2}}\Bigl[n_B+\bigl(1-2^{-d}\bigr)n_F\Bigr]>0 
\label{eq:a-coefficient}
\end{equation}
and $n_B$ and $n_F$ the numbers of massless bosonic and fermionic degrees of freedom, respectively; this term is negative because a gas of free particles has positive pressure $p=-f$. The third collects the contributions of the massive states, each of the form $-(m/2\pi)^{d/2}T^{(d+2)/2}\ee^{-m/T}[1+\mathcal O(T/m)]$ for a boson and with the opposite statistics factor for a fermion, and is exponentially suppressed. 

The large radius structure of the corresponding potential in lower-dimensional Planck units is then
\begin{equation}
\cVSS=\that^{2/(d-2)}\fhat=\hat f_0\,\ee^{-c_d\rho}-a\,\ee^{-\lambda_{\rm C}\rho}+\cdots ,
\qquad
\lambda_{\rm C}\equiv\frac{d(d-1)}{d-2}\,\alpha_d=d\sqrt{\frac{d-1}{d-2}} ,
\label{eq:lowT-expansion-V}
\end{equation}
where we used $\that^{2/(d-2)}=\ee^{-c_d\rho}$ and $\that^{2/(d-2)+d+1}=\that^{d(d-1)/(d-2)}=\ee^{-\lambda_{\rm C}\rho}$. The first term is the naive dimensional reduction of the parent zero-temperature free-energy density, 
\begin{equation}
    \cVred = \that^{2/(d-2)} \hat f_0 = \hat f_0 \ee^{-c_d \rho}.
\end{equation}
We have seen in Section~\ref{subsec:frames} that this is the Weyl factor and nothing else. The second is the Casimir energy of the Scherk--Schwarz circle~\cite{Rohm:1983aq,Appelquist:1982zs,Itoyama:1986et}, 
\begin{equation}
    \delta \check V_{\rm light}=\hat T^{2/(d-2)}\delta \hat f_{\rm light}=-a \,\ee^{-\lambda_{\rm C} \rho},
\end{equation}
which is steeper than the reduction term. The two contributions are distinguished by their entropy content. The reduction term carries no entropy or specific heat,
\begin{equation}
\alpha_d \,\cs_{\rm red}=\partial_{\rho}\cVred+c_d\,\cVred=0 , \qquad -\alpha_d^2\,{\check c_{V,{\rm red}}}=\partial_{\rho}^2\cVred +\frac{d+2}{2}c_d\,\partial_{\rho}\cVred+\frac{d}{2} c_d^2\, \cVred=0 ,
\label{eq:tree-saturates}
\end{equation}
because it corresponds to the temperature-independent part of the free energy density. We see that the $\Vtree$ contribution to the potential marginally violates the slope and curvature bounds. The Casimir term carries the entropy and specific heat
\begin{equation}
    \check s_{\rm light}= \frac{a}{\alpha_d}(\lambda_{\rm C}-c_d)\, \ee^{-\lambda_{\rm C} \rho}, \qquad \check c_{V,{\rm light}} = \frac{a}{\alpha_d^2}\left(\lambda_{\rm C}-c_d\right)\left(\lambda_{\rm C}-\frac d2c_d\right)\ee^{-\lambda_{\rm C}\rho},
\end{equation}
which are both positive. Thus, the Casimir energy of the Scherk--Schwarz circle ensures the potential satisfies the slope and curvature bounds.

\subsection{Positivity of the entropy forces a negative correction}
\label{subsec:negative-correction}

Since $\Vtree$ carries zero entropy and specific heat, we consider the finite temperature part of the potential
\begin{equation}
    \delta V\equiv\VSS-\Vtree=\beta\,\delta f,
\end{equation}
where by finite temperature we mean the contribution to the potential from the temperature-dependent part of the free energy density $\delta f$. Plugging $\cVSS = \cVred + \delta \check V$ into the slope and curvature bounds and using \eqref{eq:tree-saturates}, we find
\begin{equation}
    \alpha_d \check s=\partial_{\rho}\delta \check V+c_d\,\delta \check V> 0, \qquad -\alpha_d^2 \check c_V=\partial_{\rho}^2\delta \check V +\frac{d+2}{2}c_d\,\partial_{\rho}\delta \check V+\frac{d}{2} c_d^2\, \delta \check V<0 .
\label{eq:deltaV-ineq}
\end{equation}
Thus, the slope and curvature bounds are really constraints on the finite-temperature part of the potential, or equivalently the genuine Scherk--Schwarz compactification correction.

Suppose that the leading correction at large radius is an exponential,
\begin{equation}
    \delta\check V=\delta \check V_0\,\ee^{-\lambda\rho}+\cdots, \qquad \lambda> c_d,
\end{equation} 
where we consider $\lambda>c_d$ so that this term is subleading with respect to the reduction term. If $\beta \gg m^{-1}$ for every massive state, then this term is simply the Casimir term, $\lambda=\lambda_{\rm C}$. At larger radii, this exponential behavior also describes the Boltzmann-suppressed terms, up to powers of $\rho$. For this leading correction, the slope and curvature bounds give
\begin{equation}
(\lambda-c_d)\,\delta \check V_0<0 , \qquad \delta \check V_0\,(\lambda-c_d)\left(\lambda-\frac{d}{2}c_d\right) < 0.
\end{equation}
Dividing the second inequality by the first, we find
\begin{equation}
    \delta \check V_0 <0 \qquad \text{and} \qquad  \lambda > \frac{d}{2}\,c_d.
    \label{eq:asymptotic-constraints}
\end{equation}
Thus, the slope bound forces the leading correction at large radius to be negative, and the curvature bound forces it to decay faster than $\ee^{-\frac d2c_d\rho}$, regardless of the sign of $f_0$. 

In particular, if the parent zero-temperature free-energy density is positive, $f_0>0$, the potential at large radius is a positive exponential of slope $c_d$ approached from below by a negative, steeper correction. The Casimir coefficient $a$ of \eqref{eq:a-coefficient} is of course positive, but the argument shows that this is not an accident of free-field theory. Any interacting correction that survives at large radius must have the same sign because otherwise the parent theory would have negative entropy. The same argument excludes a positive single exponential altogether. If $\cVSS=\check V_0\ee^{-\lambda_1\rho}$ with $\check V_0>0$ in some real region, the slope bound requires $\lambda_1<c_d$ while the curvature bound requires $c_d<\lambda_1<\frac d2c_d$, a contradiction. A positive potential must contain at least two exponentials, and at large radius, the leading one must be exactly the reduction term $\ee^{-c_d\rho}$, corrected by a negative term with $\lambda>\frac d2c_d$. A negative single exponential is allowed provided $\lambda_1>\frac d2c_d$, which is the thermal-gas form. Note also that since
\begin{equation}
    \frac{\partial_\rho \cVSS}{ \cVSS} = -c_d +(\lambda-c_d)\frac{|\delta \check V_0|}{\check V_0}\,\ee^{-(\lambda-c_d)\rho} + \mathcal{O}\left(\ee^{-2(\lambda-c_d)\rho}\right)
\end{equation}
for $\check V_0=\hat f_0>0$, the logarithmic slope of a positive potential approaches the marginal value $-c_d$ from above as $\rho\to+\infty$: $|\partial_\rho\cVSS|/\cVSS\to c_d$ from below, as required by the bound.

\subsection{Positivity of the specific heat is the stronger bound}
\label{subsec:cv-stronger}

The two radion inequalities are not independent. At fixed $M_{d+1}$, the entropy is the integral of the specific heat from zero temperature,
\begin{equation}
    \shat(\that) = \shat(0) + \int_0^{\that} \frac{\cVhat(\that')}{\that'}\,\dd \that' ,
    \label{eq:s-from-cv}
\end{equation}
which follows from $\cVhat=\that\partial_{\that}\shat$. At zero temperature, the entropy density vanishes for any theory with a non-degenerate ground state, and more generally $\shat(0)\geq0$. This is the statement that at large radius the potential is dominated by the marginal reduction term or is negative. Therefore, if $\cVhat>0$ for all temperatures up to $\that$, then $\shat(\that)>0$. Conversely, as the temperature is raised from zero, if either positivity is going to fail, the specific heat fails first as long as $\shat(0)\geq0$. For the entropy to become negative, it must first decrease, $\partial_{\that}\shat<0$, at which point the specific heat is already negative. 

In this sense, positivity of the specific heat is the stronger of the two radion bounds, and positivity of the entropy is its integrated consequence. The Weyl factors that convert $\shat$ and $\cVhat$ to $\cs$ and $\ccV$ are positive and do not affect this ordering. This ordering is confirmed explicitly in the companion paper~\cite{PartII}, where the formal specific heat of the heterotic string is found to change sign before the formal entropy as the Hagedorn region~\cite{Hagedorn:1965st,Atick:1988si} is entered. At the level of the unitarity argument, the same statement reads: once the trace counts every state with weight one, convexity of $\log Z$ implies the slope bound, since the entropy $(1-\beta\partial_\beta)W$ is then non-increasing in $\beta$ and bounded below by the logarithm of the ground-state degeneracy (Section~\ref{subsec:unitarity-bounds}), and this uses convexity at all larger radii, i.e., that the potential is real all the way down to $T=0$.

\subsection{A radion critical point from the large-radius expansion}
\label{subsec:lowT-critical}

Suppose that the parent zero-temperature free-energy density is positive and that we trust the two leading terms of \eqref{eq:lowT-expansion-V} as the temperature is raised,
\begin{equation}
\cVSS\simeq\hat f_0\,\ee^{-c_d\rho}-a\,\ee^{-\lambda_{\rm C}\rho},\qquad \hat f_0>0 .
\label{eq:two-term-potential}
\end{equation}
This function vanishes as $\rho\to+\infty$ from above, and tends to $-\infty$ as $\rho\to-\infty$ because $\lambda_{\rm C}>c_d$. It therefore has a maximum, at
\begin{equation}
\partial_\rho\cVSS=-c_d\hat f_0\ee^{-c_d\rho}+\lambda_{\rm C}\,a\,\ee^{-\lambda_{\rm C}\rho}=0
\;\Longrightarrow\;
\rho_c=\frac{\log\bigl(\lambda_{\rm C}\,a/c_d\hat f_0\bigr)}{\lambda_{\rm C}-c_d} .
\label{eq:rho-c}
\end{equation}
In terms of the temperature, using $\ee^{-(\lambda_{\rm C}-c_d)\rho}=\that^{d+1}$, the critical point is at
\begin{equation}
a\,\that_c^{d+1}=\frac{c_d}{\lambda_{\rm C}}\,\hat f_0=\frac{2}{d(d-1)}\,\hat f_0 ,
\label{eq:Tc}
\end{equation}
i.e., where the thermal energy of the massless gas is a fraction $2/d(d-1)$ of the zero-temperature free-energy density. This is a useful consistency check: the critical point occurs where the correction is still a small fraction of the leading term, so the two-term expansion is self-consistent as long as $\that_c$ is below the mass of the lightest massive state, $f_0/a\ll m^{d+1}$. 

The value of the potential and its curvature at the maximum are
\begin{equation}
\begin{aligned}
\cVSS(\rho_c)&=\hat f_0\ee^{-c_d\rho_c}\Bigl(1-\frac{c_d}{\lambda_{\rm C}}\Bigr)=\frac{(d-2)(d+1)}{d(d-1)}\,\hat f_0\ee^{-c_d\rho_c}>0 ,
\\
\left.\partial_\rho^2\cVSS\right|_{\rho_c}&=-c_d\bigl(\lambda_{\rm C}-c_d\bigr)\hat f_0\ee^{-c_d\rho_c}<0 ,
\end{aligned}
\end{equation}
so that
\begin{equation}
\left.\frac{\partial_\rho^2\cVSS}{\cVSS}\right|_{\rho_c}=-c_d\lambda_{\rm C}=-\frac{2d}{d-2}.
\label{eq:eta-at-max}
\end{equation}
The maximum is thus a fast-roll tachyon in Hubble units: for $d=4$, $m_\rho^2=-4\cVSS M_4^2=-12H^2$, where $H^2=\cVSS M_4^2/3$. One checks that the general identities hold: $\cs(\rho_c)=\alpha_d^{-1}c_d\cVSS(\rho_c)=\frac{2}{d-2}\cVSS(\rho_c)$ agrees with $\shat=(d+1)a\that^d$ evaluated at \eqref{eq:Tc}, and $\partial_\rho^2\cVSS=-\frac{d-2}{d-1}\ccV-\frac{d}{d-1}\cs$ agrees with $\cVhat=d(d+1)a\that^d$. The lesson of this exercise is that a positive parent vacuum energy does not produce a runaway Scherk--Schwarz potential, as one might have expected from the reduction term alone, but a potential barrier, and that the barrier is generated by the thermal contribution of the massless fields that every gravitational theory contains. This is the simplest instance of the general statement of Section~\ref{subsec:tachyonic-radion}.

\section{Implications}
\label{sec:implications}

\subsection{Scherk--Schwarz critical points are unstable}
\label{subsec:tachyonic-radion}

The existence of a radion critical point does not depend on the two-term approximation used in Section~\ref{subsec:lowT-critical}. Rather, it is a consequence of the slope and curvature bounds. Recall from \eqref{eq:F-monotonic} and \eqref{eq:F-curvature} that
\begin{equation}
    F(\rho)= \cVSS\, \ee^{c_d \rho} ,\qquad F'=\alpha_d\ee^{c_d\rho}\cs>0, \qquad \bigl(F'\ee^{\alpha_d\rho}\bigr)'=-\alpha_d^2\ee^{(c_d+\alpha_d)\rho}\ccV<0 ,
    \label{eq:F-bounds}
\end{equation}
where the primes denote partial derivatives with respect to $\rho$. Note that the function $F$ also depends on moduli other than $\rho$. However, since we are interested in its $\rho$-dependence, we simply use the notation $F(\rho)$. Integrating the slope bound from $\rho$ to $\rho_0>\rho$ gives $F(\rho)<F(\rho_0)$, or equivalently
\begin{equation}
    \cVSS(\rho) < \cVSS(\rho_0)\,\ee^{c_d(\rho_0-\rho)},\qquad (\rho<\rho_0).
\end{equation}
As $\rho$ decreases, the potential cannot grow faster than the reduction term. Integrating the curvature bound from $\rho$ to $\rho_0$ gives $F'(\rho) > F'(\rho_0)\,\ee^{\alpha_d (\rho_0-\rho)}$, and integrating once more, we find
\begin{equation}
    F(\rho) < F(\rho_0)-\frac{F'(\rho_0)}{\alpha_d}\left(\ee^{\alpha_d (\rho_0-\rho)}-1\right),\qquad (\rho<\rho_0).
    \label{eq:F-integrated-bound}
\end{equation}

Suppose $\cVSS(\rho_0)>0$, so $F(\rho_0)>0$. By the slope bound, $F'(\rho_0)>0$, so the right-hand side of \eqref{eq:F-integrated-bound} decreases without bound as $\rho$ decreases and vanishes at $\rho=\rho_0-\Delta\rho(\rho_0)$, where
\begin{equation}
    \Delta \rho(\rho_0)= \frac{1}{\alpha_d}\log\left(1+\alpha_d\frac{F(\rho_0)}{F'(\rho_0)} \right)= \frac{1}{\alpha_d}\log\left(1+\frac{\alpha_d}{c_d + \frac{\partial_\rho\cVSS(\rho_0)}{\cVSS(\rho_0)}} \right).
    \label{eq:delta-rho}
\end{equation}
The denominator is positive by the slope bound. Since $F$ has the same sign as $\cVSS$, then $\cVSS$ becomes negative somewhere in the interval $(\rho_0-\Delta\rho(\rho_0),\rho_0]$, assuming the bounds hold throughout this interval. 

Now consider a point $\rho_d$ where the potential is positive and decreasing towards decompactification,
\begin{equation}
    \cVSS(\rho_d)>0, \qquad \partial_\rho\cVSS(\rho_d)<0,
\end{equation}
as occurs at sufficiently large radius for $\hat f_0 >0$. Moving from $\rho_d$ to smaller radius, the potential initially increases. Since it must become negative within a radion distance $\Delta\rho(\rho_d)$, the potential must first have a positive local maximum.
\begin{center}
\textit{A positive Scherk--Schwarz potential that decreases towards decompactification reaches a maximum within a radion distance $\Delta\rho(\rho_d)$ towards smaller radius, as long as the bounds hold. At that maximum, the radion is tachyonic.}
\end{center}

This is the general form of the statement of Section~\ref{subsec:lowT-critical}. If we are in the interior of the moduli space such that $-\frac{\partial_\rho\cVSS}{\cVSS}(\rho_d)$ has $\mathcal{O}(1)$ deviation from its asymptotic value of $c_d$, the distance $\Delta\rho(\rho_d)$ would be of order one in Planck units.
\begin{equation}
 \Delta\rho(\rho_d)=\frac{1}{\alpha_d}\log\left(1+\frac{\alpha_d}{c_d + \frac{\partial_\rho\cVSS(\rho_d)}{\cVSS(\rho_d)}}\right)\sim \mathcal{O}(1),
\end{equation}
For the two-term potential \eqref{eq:two-term-potential}, one can check that the maximum \eqref{eq:rho-c} indeed lies within $\Delta\rho(\rho_d)$ of any point at larger radius. 

Conversely, if $\cVSS(\rho_0)<0$, then $F(\rho)<F(\rho_0)<0$ for all $\rho<\rho_0$ at which the potential is real, so the potential stays negative towards small radius, and the slope bound $\partial_\rho \cVSS>-c_d\cVSS>0$ shows that it decreases monotonically towards small radius. Thus, a negative potential has no critical point on the small-radius side of any of its points. In particular, a supersymmetric parent theory, for which the potential at large radius is the negative Casimir term, gives a potential that decreases monotonically all the way down, as long as the bounds hold.

The result can be turned into a construction. Given any theory with a positive vacuum energy and a real potential, obtained for instance from one of the existing constructions of de Sitter vacua or of positive potentials in string theory, its Scherk--Schwarz compactification on a circle has a positive potential at large radius that decreases towards decompactification, and the theorem guarantees a maximum of the potential, i.e., an unstable de Sitter critical point of the lower-dimensional theory, within a radion distance $\Delta\rho(\rho_d)$ of order one, without any further computation. The critical point is more robust than the original construction in the sense that its existence follows from the inequalities alone rather than from the details of the potential, and it is an honest, if unstable, de Sitter critical point of the full lower-dimensional potential in the radion direction. There is one caveat, discussed in the companion paper~\cite{PartII}: if before the maximum is reached a tachyonic state appears that exists only in the compactified theory, as the winding tachyon of string theory does at sufficiently small radius, the potential ceases to be real and the integrated bounds no longer apply. The maximum is then guaranteed only if $\Delta\rho(\rho_d)$ brings the radius to the maximum before it reaches the radius at which such a state appears.

Let $\rho=\rho_c$ be a radion critical point, so $\partial_\rho\cVSS(\rho_c)=0$. In real regions of the potential, the slope and curvature bounds then give
\begin{equation}
\cVSS(\rho_c)>0 , \qquad \partial_{\rho}^2\cVSS(\rho_c)<-\frac d2c_d^2\,\cVSS(\rho_c)<0 .
\label{eq:critical-point}
\end{equation}
Thus, every radion critical point of a real Scherk--Schwarz potential occurs at positive potential and is unstable along the radion direction. The radion mass squared there is negative and bounded from above, 
\begin{equation}
    m_\rho^2=M_d^2\,\partial_\rho^2\cVSS <-\frac d2c_d^2\cVSS M_d^2<0.
\end{equation}
For $d=4$, 
\begin{equation}
    m_\rho^2<-\frac43\cVSS M_4^2=-4H^2,
\end{equation}
so the instability is fast in Hubble units.\footnote{For a scalar of mass $m^2=-|m^2|$ in $d=4$ de Sitter space with Hubble rate $H$, the growing mode of the homogeneous field behaves as $\ee^{\gamma Ht}$ with $\gamma=-\frac32+\sqrt{\frac94+|m^2|/H^2}$, which equals $1$ for $|m^2|= 4H^2$; the field grows by a factor $\ee$ or more per Hubble time.} 

Indeed, a genuine lower-dimensional vacuum must be critical with respect to all scalar fields, including the radion. If the potential is real around such a critical point, then \eqref{eq:critical-point} implies the radion is tachyonic. If the potential is complex around such a critical point, its imaginary part is the signal of a tachyon in one of the fields that enter its computation, so the real component of the potential must be perturbatively unstable at that point. Hence:
\begin{center}
\textit{In any theory whose potential is defined around a Minkowski background and with Wilson-line axions set to zero, no perturbatively stable Scherk--Schwarz vacuum can occur. Every critical point of a Scherk--Schwarz potential is perturbatively unstable in some direction.}
\end{center}

The first qualification is essential and delimits the scope of the theorem. Our arguments use the potential as a function of constant backgrounds, computed around $\RR^{1,d-1}\times S^1_\beta$ whether or not that background solves the equations of motion, so they apply to theories that possess such an off-shell formulation: quantum field theories coupled to gravity in the effective-theory sense and string theories for which string field theory~\cite{Sen:2014pia,Sen:2024nfd} provides the off-shell 1PI effective action. This is the case for backgrounds of the form $\RR^{1,d}\times M$ with $M$ a Calabi--Yau or other Ricci-flat manifold, including, perturbatively, in the presence of fluxes. They do not apply to string theories whose internal manifold is curved, such as the Freund--Rubin backgrounds~\cite{Freund:1980xh} $AdS_5\times S^5$~\cite{Maldacena:1997re}, for which there is no worldsheet theory around $\RR^{1,4}\times S^5$ and hence no potential defined around Minkowski space. The companion paper ~\cite{PartII} discusses this distinction, which is also the difference between anti-de Sitter vacua of the KKLT type~\cite{Kachru:2003aw}, which are within the scope of the theorem, and those of the Freund--Rubin type, which are not.

\topic{The role of tachyons}
\label{subsec:tachyons-remark}
The bounds used above are conditional on the potential being real, and their conclusion is that a real potential necessarily leads to a tachyonic radion. These statements are compatible. The one-loop potential is computed with tree-level propagators and can therefore be real even where its curvature makes the radion, which is massless at tree level, tachyonic. The one-loop potential is the free energy of the free gas of the tree-level spectrum, and hence itself the logarithm of a positive trace, so it obeys the bounds, although, by Section~\ref{subsec:pfromnp}, truncations of the perturbative series need not obey them in general. We will address the role of tachyons carefully in the companion paper~\cite{PartII}, but it is worth stating here what happens next. Suppose the potential computed through $n$ loops gives the radion a negative mass squared. We form the resummed radion propagator by gluing together arbitrarily many 1PI two-point insertions, each computed through $n$ loops. A closed loop with this propagator gives an imaginary contribution to the potential upon analytic continuation (Appendix~\ref{app:perturbative}). The corresponding vacuum diagrams span infinitely many orders of the strict loop expansion. The imaginary part is physical: it is the decay rate of the homogeneous background. 

In the companion paper~\cite{PartII}, we generalize the results of this paper to the real part of the complex potentials that result from regulating such tachyonic infrared divergences, and we show that if the only tachyons are the radion and the massless scalars of the parent, the inequalities still apply to the real part of the potential, under the assumption that on scales much shorter than the Hubble scale the thermal state of the parent theory is described by a microscopic thermal ensemble. The reason is that a tachyonic radion, like a tachyonic massless scalar of the parent, is a gravitational instability of the thermal state at long wavelengths---the metric fluctuation along the circle changes the local temperature, and the free energy can be lowered by making the temperature inhomogeneous on scales of order the Jeans length~\cite{Gross:1982cv}---whereas the positivity of the entropy and of the specific heat are properties of the thermal state on short scales, where the sound speed $c_s^2=s/c_V$ must be positive for the fluid to be stable at all. The other tachyons that can appear in a Scherk--Schwarz theory, a winding tachyon above the Hagedorn temperature, a tachyon of the parent theory, and a tachyonic Wilson line, are of a different nature, and the companion paper~\cite{PartII} shows how the first two destroy the thermodynamic interpretation; the last cannot arise for trivial holonomy, by \eqref{eq:axion-hessian-bound}.

\subsection{Dark energy is time-varying}
\label{subsec:fading-de}

The most direct implication of the instability theorem is cosmological. If our universe lies in the Scherk--Schwarz corner of the landscape, the present dark energy cannot be a cosmological constant. A stable de Sitter critical point is excluded, so dark energy must be time-varying.

One might have interpreted the upper bound on the radion slope, $|\partial_\rho\cVSS|/\cVSS<c_d$ for a positive potential that decreases towards decompactification, as suggesting that the evolution of dark energy can become arbitrarily slow or even settle to a constant. That conclusion would be incorrect. The slope is bounded above, but a vanishing slope is a critical point, and critical points are unstable. Dark energy in the Scherk--Schwarz landscape must be dynamical, and for a quintessence field without additional couplings, it must decrease.

\topic{The slope of the potential and the data}
\label{subsec:fading-dm}
The rolling that the theorem requires is also slow enough to be compatible with observation. The entropy inequality shows that, in Scherk--Schwarz compactifications, the radion direction is sufficiently shallow. This observation is useful for cosmological model building since a common challenge in string theory is to obtain sufficiently shallow potentials. The dimensional reduction of a vacuum energy produces an exponential of slope $c_d$, and the Casimir corrections are steeper still, but the bounds show that these corrections can only make the total logarithmic slope of a positive potential smaller than $c_d$, never larger. 

A natural setting is the dark dimension scenario~\cite{Montero:2022prj}, in which a single mesoscopic extra dimension of micron size, whose Kaluza--Klein gravitons can constitute the dark matter~\cite{Gonzalo:2022jac}, is accompanied by a rolling radion. As the radion rolls towards larger radius, the Kaluza--Klein masses decrease. This is the fading dark matter scenario~\cite{Agrawal:2019dlm}, in which the dark matter mass decreases in time and which was proposed as a way to relieve the $H_0$ tension. If the dark dimension is a Scherk--Schwarz circle, the rolling field is its radion of Section~\ref{sec:thermal-ss}, and its potential obeys our bounds: it decreases towards larger radius no faster than $\ee^{-c_4\rho}$, and it does so with the reduction term dominating and the Casimir term approaching zero from below.

To make this discussion more quantitative, we note that the string-motivated evolving-dark-sector model of~\cite{Bedroya:2025fwh}, which combines a rolling quintessence field with fading dark matter, provides a strong fit to the recent DESI results~\cite{DESI2025} combined with calibrated supernova data, with a preferred slope $|\nabla V/V|\in[0.61,0.82]$ that is consistent with Swampland conjectures~\cite{Obied:2018sgi,Bedroya:2019snp,AgrawalEtAl2018,BhattacharyaEtAl2024}. This range is remarkably consistent with our upper bound of $c_4=\sqrt{2/3}\simeq 0.82$. The observed slope is $|\nabla V/V|\simeq c_d$, which is exactly the value that a positive Scherk--Schwarz potential approaches from below at large radius, where it is dominated by the dimensional reduction of a positive parent vacuum energy. In this corner of the landscape, therefore, the shallowness required by the data is not a tuning but a theorem, and the value of the slope singled out by the data is the marginal value of the bound.

The same identification does not, however, account for the second parameter of the fit. In the fading dark matter scenario, the dark-matter mass depends on the rolling field, and the fits of~\cite{Bedroya:2025fwh} prefer a coupling $|\nabla m/m|$ that is much smaller than the slope of the potential. If the dark matter consists of Kaluza--Klein modes of a Scherk--Schwarz circle and the rolling field is its radion, the coupling is not free: the Kaluza--Klein masses scale as $1/\beta$, and in $d$-dimensional Planck units 
\begin{equation}
    \frac{m_{\rm KK}}{M_d}\propto \frac{T}{M_d}=\exp\left[-\sqrt{(d-1)/(d-2)}\,\rho\right]
\end{equation}
by the dictionary of Section~\ref{subsec:frames}, so
\begin{equation}
    |\partial_\rho\log m_{\rm KK}|=\sqrt{(d-1)/(d-2)}=\sqrt{3/2}\simeq1.22
\end{equation}
for $d=4$, larger than the slope of the potential itself and far larger than the preferred value. The small preferred coupling therefore suggests that the direction in field space that is largely aligned with the radion is in fact massive, so  the field that rolls is not the radion of a Scherk--Schwarz circle. Thus, Scherk--Schwarz compactification may not be the correct picture for the dark dimension, even though it accounts for the slope. We leave a more complete confrontation of the Scherk--Schwarz corner with the data to future work.

\subsection{No inflation}
\label{subsec:inflation}

The curvature bound also constrains the early universe. Consider slow-roll inflation in $d=4$ driven by a potential $V>0$, with slow-roll parameters (in units $M_4=1$)
\begin{equation}
\epsilon=\frac12\left(\frac{V'}{V}\right)^2,\qquad \eta=\frac{V''}{V},
\qquad
n_s-1=2\eta-6\epsilon,\qquad r=16\epsilon ,
\end{equation}
where primes denote derivatives along the direction of steepest descent on the potential, which we refer to as the inflaton direction. The observed scalar spectral index, $n_s=0.9649\pm0.0042$ from the Planck 2018 analysis~\cite{Planck:2018jri}, and the upper bound on the tensor-to-scalar ratio, $r<0.036$ at 95\% confidence from the combined BICEP/Keck and Planck data~\cite{BICEP:2021xfz}, give $\epsilon<0.00225$, $|V'/V|<0.067$, and, allowing for the $2\sigma$ range of $n_s$,
\begin{equation}
-0.022\lesssim\eta\lesssim-0.007 .
\label{eq:eta-observed}
\end{equation}

Suppose that the inflaton is the Scherk--Schwarz radion. The curvature bound for $d=4$ reads
\begin{equation}
\eta=\frac{\cVSS''}{\cVSS}<-3c_4\,\frac{\cVSS'}{\cVSS}-\frac43 .
\end{equation}
Since $|\cVSS'/\cVSS|=\sqrt{2\epsilon}<0.067$, then
\begin{equation}
\boxed{\eta<3c_4\sqrt{2\epsilon}-\frac43<-1.17 }\, .
\label{eq:eta-bound}
\end{equation}
The radion direction is always a fast-roll tachyon during any would-be inflationary phase, with $|\eta|>1$, in conflict with \eqref{eq:eta-observed} by a factor of more than fifty. Note that this is a problem even without the measured tilt. Any slow-roll inflation requires $|\eta|\ll1$, and the curvature bound forbids it. \textit{Given the observed tilt and the upper bound on the tensor-to-scalar ratio, the Scherk--Schwarz radion cannot be the inflaton.}

Suppose next that we are in the Scherk--Schwarz corner but inflation proceeds along another direction of field space, a unit vector $\hat n$ in the canonically normalized field space with $\hat n\cdot\hat\rho=\cos\theta$. In this case, the slow-roll parameters can be written as 
\begin{equation}
    \epsilon=\frac12\left(\frac{\partial_n \cVSS}{\cVSS}\right)^2,\qquad \eta=\hat n\cdot\mathcal H\cdot\hat n=\frac{\partial^2_n \cVSS}{\cVSS},
\end{equation} 
where $\mathcal H_{ij}=\partial_i\partial_jV/V$ is the Hessian in units of $V$. Since the bound on $\epsilon$ constrains the direction of steepest descent, it also constrains the shallower radion direction such that $|\partial_\rho\cVSS/\cVSS|<\sqrt{2\epsilon}<0.067$, so by the curvature bound, we know that $\mathcal H_{\rho\rho}<-1.17$. By the Rayleigh bound, $\mathcal H$ has an eigenvalue $\lambda_-\leq\mathcal H_{\rho\rho}<-1.17$, with eigenvector $\hat e_-$, and decomposing $\hat n$ in the eigenbasis,
\begin{equation}
\eta=\lambda_-\cos^2\theta_-+\sum_{i\neq-}\lambda_i\,(\hat n\cdot\hat e_i)^2 ,\qquad\cos\theta_-\equiv\hat n\cdot\hat e_- .
\end{equation}
For $\eta$ to satisfy \eqref{eq:eta-observed} while the other eigenvalues are of slow-roll size, the overlap must satisfy $\cos^2\theta_-\lesssim0.03/1.17$, i.e., $|\cos\theta_-|\lesssim0.15$: the inflaton must be nearly orthogonal to the tachyonic direction, which is nearly aligned with the radion. This alignment is not protected by any symmetry, and it is not enough. 

During inflation, the tachyonic direction has $|m^2|/H^2=3|\lambda_-|\geq3.5$, so any displacement along it grows as $\ee^{\gamma N}$ with $\gamma=-\frac32+\sqrt{\frac94+3|\lambda_-|}\geq0.90$ per e-fold. Over the $N\simeq60$ e-folds required to solve the horizon problem, an initial displacement is amplified by $\ee^{54}\sim10^{23}$, and the quantum fluctuations $\delta\rho\sim H/2\pi$ that are inevitably generated grow to Planckian size within $\gamma^{-1}\log(M_4/H)\simeq13$ e-folds for $H\sim10^{13}\,$GeV. Inflation along $\hat n$ would therefore terminate through the radion after $\mathcal O(10)$ e-folds, unless the initial displacement and the quantum fluctuations of the radion are both tuned away, which no choice of initial conditions can achieve. 

\textit{Inflation in the Scherk--Schwarz corner requires the inner product of the inflaton direction with the radion to be tuned small and the radion to be held at its maximum for tens of e-folds against its own quantum fluctuations: a severe fine tuning and an exponentially unlikely fluctuation history.} The only way out is for the potential to be complex during inflation for a reason other than the radion and the massless scalars of the parent, i.e., for the compactification to have a winding or parent tachyon, since the companion paper~\cite{PartII} shows that, under the assumption of small-scale thermodynamics, the imaginary parts generated by the radion and by the massless scalars of the parent at higher orders do not affect the bounds on the real part of the potential; such a tachyon is outside the regime of the theorem and is in any case an instability of its own.

\subsection{Refined de Sitter conjecture}
\label{subsec:refined-ds}

The de Sitter conjecture~\cite{Obied:2018sgi} proposed that the slope of a positive potential in quantum gravity is bounded below by an order-one constant, and its refined form~\cite{Ooguri:2018wrx,Garg:2018reu} allows the alternative of a sufficiently tachyonic direction: either $|\nabla V|\geq C_1V$ or $\min\mathrm{eig}(\nabla\nabla V)\leq-C_2V$. It was subsequently suggested~\cite{Andriot:2018mav,Andriot:2018wzk} that the two alternatives might be combined into a single inequality involving the potential and its first and second derivatives. The curvature bound proves the refined de Sitter conjecture for compactifications with a Scherk--Schwarz circle, in the region where the potential is real and Wilson-line axions are set to zero, and it does so precisely by providing such a single inequality, with the ``or'' form following from it. 

At every point in a real region of the potential with $a=0$, the curvature bound reads
\begin{equation}
    \partial_{\rho}^2\cVSS +\frac{d+2}{2}c_d\,\partial_{\rho}\cVSS+\frac{d}{2} c_d^2\, \cVSS<0 .
\end{equation}
Choose any constant $0< \gamma < \frac{d}{2}c_d^2$ and split the last coefficient as $\frac d2c_d^2=\gamma+(\frac d2c_d^2-\gamma)$:
\begin{equation}
    \Bigl(\partial_{\rho}^2\cVSS +\gamma\,\cVSS\Bigr)+\frac{d+2}{2}c_d\,\partial_{\rho}\cVSS+\Bigl(\frac{d}{2} c_d^2-\gamma\Bigr)\cVSS<0 .
\end{equation}
Now suppose $\cVSS>0$. If the first bracket is nonnegative, i.e., if the radion is not tachyonic enough, $\partial_\rho^2\cVSS\geq-\gamma\cVSS$, then the remaining terms must be negative, which requires
\begin{equation}
    -\partial_\rho \cVSS > \frac{2}{(d+2)c_d}\Bigl(\frac{d}{2}c_d^2-\gamma\Bigr)\cVSS\equiv C_1(\gamma)\,\cVSS ,
    \qquad C_1(\gamma)=\frac{d\,c_d}{d+2}-\frac{2\gamma}{(d+2)c_d}>0 .
\end{equation}
Therefore, when $\cVSS>0$, either
\begin{equation}
    \partial_\rho^2 \cVSS < -\gamma\, \cVSS \qquad \text{or} \qquad |\partial_\rho \cVSS| > C_1(\gamma)\, \cVSS .
    \label{eq:refined-ds-radion}
\end{equation}

Since $\rho$ is a unit vector in the canonically normalized field space, the smallest eigenvalue of the Hessian of $\cVSS$ is at most $\partial_\rho^2\cVSS$, and the norm of the gradient is at least $|\partial_\rho\cVSS|$. Hence \eqref{eq:refined-ds-radion} implies the weaker statement
\begin{equation}
    \min\,\mathrm{eig}\bigl(\nabla\nabla\cVSS\bigr) < -C_2\, \cVSS \qquad \text{or} \qquad |\nabla\cVSS| > C_1\, \cVSS ,
\end{equation}
with $C_2=\gamma$ and $C_1=C_1(\gamma)$, for any $\gamma\in(0,\frac d2c_d^2)$; for instance, $\gamma=\frac d4c_d^2$ gives $C_2=\frac d4c_d^2$ and $C_1=\frac{d\,c_d}{2(d+2)}$, which for $d=4$ are $C_2=\frac23$ and $C_1=\frac{\sqrt{2/3}}{3}\simeq0.27$. This is precisely the form of the refined de Sitter conjecture~\cite{Ooguri:2018wrx,Garg:2018reu}, here derived rather than conjectured, and with order-one constants fixed by the dimension. Note that the ``or'' is essential: the bounds allow a positive potential that is shallow in the radion direction, but only at the price of a tachyonic radion, and they allow a non-tachyonic radion only at the price of a slope of order $c_d$. The critical-point theorem of Section~\ref{subsec:tachyonic-radion} is the special case $\partial_\rho\cVSS(\rho_c)=0$. 

Two remarks are in order. First, the single inequality from which the ``or'' statement follows, the curvature bound itself, is a combined constraint on the zeroth, first, and second derivatives of the potential of the type envisaged in~\cite{Andriot:2018mav,Andriot:2018wzk}; we have derived it for Scherk--Schwarz potentials along the radion. Second, this particular inequality is not generally correct outside the Scherk--Schwarz corner; as we show in Section~\ref{subsec:counterexample}, the one-loop dilaton potentials of non-supersymmetric strings violate it, so it should not be promoted to a general conjecture in this form.

\subsection{Anti-Trans-Planckian Censorship}
\label{subsec:atcc}

For negative potentials, the Trans-Planckian Censorship Conjecture (TCC)~\cite{Bedroya:2019snp} takes the form of the Anti-Trans-Planckian Censorship Conjecture (ATCC)~\cite{Andriot:2022xjh}, which implies the asymptotic bound 
\begin{equation}
    (|\nabla V|/|V|)_\infty\geq c_d.
\end{equation}
For $\cVSS<0$, our slope bound implies 
\begin{equation}
    \partial_{\rho}\cVSS>-c_d \cVSS=c_d|\cVSS| \quad \Longrightarrow \quad |\partial_{\rho}\cVSS|/|\cVSS|>c_d,
\end{equation}
so the ATCC slope bound is automatically satisfied. Our inequality is, however, stronger in an important respect, since it is not restricted to the asymptotic regime but applies to all points in the interior of scalar field space for which our assumptions hold. In the strict asymptotic limit, either the potential is dominated by the dimensional reduction of a higher-dimensional potential, in which case $(|\partial_{\rho}V|/|V|)_\infty=c_d$, or the higher-dimensional potential vanishes and the large-radius behavior is dominated by the Casimir energy, in which case $(|\partial_{\rho}V|/|V|)_\infty=\lambda_{\rm C}=d\sqrt{(d-1)/(d-2)}$, which again satisfies the ATCC bound. 

The two bounds together also imply a curvature statement for negative potentials. Dividing the curvature bound by $\cVSS<0$ reverses the inequality,
\begin{equation}
    \frac{\partial_\rho^2\cVSS}{\cVSS}>-\frac{d+2}{2}c_d\,\frac{\partial_\rho\cVSS}{\cVSS}-\frac d2c_d^2 ,
\end{equation}
and since $\partial_\rho\cVSS/\cVSS<-c_d$ by the slope bound, the first term on the right exceeds $\frac{d+2}{2}c_d^2$, so
\begin{equation}
    \boxed{\frac{\partial_\rho^2\cVSS}{\cVSS}>c_d^2\qquad(\cVSS<0)}\, ,
\end{equation}
i.e., $\partial_\rho^2\cVSS<c_d^2\cVSS<0$. A negative Scherk--Schwarz potential is concave in the radion direction wherever it is real and $a=0$, with a curvature at least as large as that of the marginal exponential $\ee^{-c_d\rho}$. 

For positive potentials, the TCC implies that the average slope in the interior of moduli space satisfies $|\nabla V/V|\geq c_d$ along the steepest direction~\cite{Bedroya:2019snp,Bedroya:2024zta}, whereas our slope bound gives $|\partial_\rho V/V|<c_d$ along the radion when $\partial_\rho V<0$. The two statements are compatible: they constrain different directions, and the TCC is an integrated constraint on sufficiently long accelerated expansion. Taken together, they imply that when the potential is positive, there must be another scalar direction along which the gradient is steep enough, or the accelerated phase must be short-lived.

\section{Conclusions and future directions}
\label{sec:conclusions}

The main lesson of this paper is that Scherk--Schwarz compactification is much less flexible than one might expect. From the point of view of lower-dimensional effective field theory, a radion-dependent potential could seemingly have anti-de Sitter, Minkowski, or de Sitter critical points, or more complicated structures, depending on the spectrum of the compactification. But in a Scherk--Schwarz compactification, the radion is not just another scalar. It controls the size of the circle around which bosons and fermions obey different boundary conditions, and in the Euclidean continuation, the same circle can be interpreted as a thermal circle. This additional structure turns the unitarity of the higher-dimensional theory, or equivalently the ordinary thermodynamics of its canonical ensemble, into constraints on the scalar potential.

The starting point was the correspondence
\begin{equation}
    \VSS=\beta f
\end{equation}
between the Scherk--Schwarz potential and the free-energy density of the parent thermal theory. This identity holds because both quantities are determined by the same Euclidean path integral on $S^1_\beta\times\RR^d$ with antiperiodic fermions, order by order in any expansion around a Minkowski background and non-perturbatively whenever such a path integral is well defined. This Scherk--Schwarz/thermodynamic correspondence also extends to nontrivial holonomies, which map to imaginary chemical potentials in the parent thermal theory. Wherever the potential is real and Wilson-line axions are set to zero, we derived three bounds: the slope bound
\begin{equation}
    \partial_\rho\VSS>-c_d\VSS,
\end{equation} 
the curvature bound
\begin{equation}
    \partial_\rho^2\VSS+\frac{d+2}{2}c_d\partial_\rho\VSS+\frac d2c_d^2\VSS<0,
\end{equation} 
and the positivity of the mass matrix of the Wilson-line axions. 

We gave two independent derivations of these bounds. The first uses ordinary thermodynamics, and the three bounds are consequences of the positivity of entropy, specific heat, and charge susceptibility of the corresponding canonical ensemble. The second follows from unitarity. In its most general form, it uses only the positivity of the inner products of states prepared by the Euclidean path integral, so it applies also when the algebra of observables is of type II or III, with the normalization of the trace, which the slope bound requires, fixed at finite volume before the infinite-volume limit is taken. We rephrased it within the Euclidean path integral, as the positivity of the Euclidean evolution kernel together with its composition under gluing, and in the Hilbert space of a unitary Lorentzian theory, as the positivity of $\ee^{-\beta H}$ and of the density of states. Together, these forms make clear why the antiperiodic spin structure for fermions is essential. That two arguments of such different origin give the same bounds is a strong consistency check. 

We also made precise the sense in which the bounds apply to perturbative potentials. If $g$ is a coupling that organizes the perturbative expansion, the perturbative states around a homogeneous semiclassical state are those that can be reached from it by processes whose Euclidean action is polynomially bounded as $g\to0$, and the perturbative potential is the potential of the thermal ensemble over the Hilbert space that they span. It is the logarithm of a positive trace over this smaller Hilbert space, so it obeys the bounds strictly, just as the exact potential does. 

Finally, the radius, and with it the temperature, is defined such that the action for the radion matches the dimensional reduction of the Einstein action, normalized at large radius where the Kaluza--Klein masses make it sharp, with $\partial_\rho$ the tangent of the geodesic of the moduli space that originates at the large-radius limit along $-\nabla m_{\rm KK}$, the direction in which the Kaluza--Klein masses decrease fastest, and is followed from there into the interior. Local higher-dimensional corrections do not change this definition, and it passes a calibration that holds to all orders in the loop expansion: the reduction of Minkowski space in polar coordinates, whose temperature is the Unruh temperature, is an exact solution of the loop-corrected lower-dimensional theory.

We studied the consequences of these bounds at large radius and at critical points. At large radius, the two leading contributions to the potential are the dimensional reduction of the parent vacuum energy, which marginally violates both radion inequalities, and the Casimir energy of the light fields, which the bounds require to be negative and steep. For a positive parent vacuum energy, the potential consequently has a maximum at a computable radius, provided these two terms dominate. More generally, the integrated form of the inequalities shows that a positive real potential followed towards smaller radius must reach a maximum, and thus develop a tachyonic radion, typically within a radion distance of order one in Planck units.

At any critical point $\rho_c$ of a real potential, the slope and curvature bounds imply
\begin{equation}
    \VSS(\rho_c)=\frac{d-2}{2}s(\rho_c)>0,\qquad   \partial_\rho^2\VSS(\rho_c)=-\frac{d-2}{d-1}c_{V}(\rho_c)-\frac{d}{d-1}s(\rho_c)<0.
\end{equation}
Therefore, in every unitary theory whose potential is defined around a Minkowski background, no perturbatively stable Scherk--Schwarz vacuum exists, whether anti-de Sitter, Minkowski, or de Sitter. This class includes quantum field theories coupled to gravity and string theories on Calabi--Yau and other Ricci-flat backgrounds, for which string field theory provides the off-shell formulation, but does not include string theories on curved internal manifolds such as $AdS_5\times S^5$, for which no such formulation exists. The result applies in particular to the critical points recently found in Scherk--Schwarz compactifications of M-theory~\cite{Baykara:2026jzs}, for which it predicts a negative radion component of the Hessian wherever the potential is real, consistently with what was found there. 

For cosmology, dark energy in this corner of the landscape cannot be a cosmological constant and must be time-varying. For positive potentials, the slope $|\partial_\rho\VSS|/\VSS<c_4\simeq0.82$ lies at the upper end of the range preferred by recent fits to evolving dark energy and fading dark matter~\cite{DESI2025,Bedroya:2025fwh}, in which case the rolling field would naturally be the radion of a mesoscopic dimension~\cite{Montero:2022prj}. However, the small preferred coupling of the dark-matter mass to the rolling field is not accounted for by this identification. The radion cannot be the inflaton, and inflation along any other direction requires severe fine-tuning. The curvature bound proves the refined de Sitter conjecture~\cite{Ooguri:2018wrx,Garg:2018reu} along the radion with explicit constants, in a single-inequality form of the kind anticipated in~\cite{Andriot:2018mav,Andriot:2018wzk}, and the slope bound proves the Anti-Trans-Planckian Censorship bound~\cite{Andriot:2022xjh} in the interior of moduli space.

The bounds are specific to the Scherk--Schwarz corner. We showed that the steep one-loop dilaton potentials of non-supersymmetric strings violate the curvature inequality, so it is not a general property of string-theoretic potentials. The companion paper~\cite{PartII} explains the ways in which the bounds fail to generalize beyond the antiperiodic circle: the periodic spin structure destroys positivity, leaving only inequalities that relate the potentials of different twists; the argument requires an additive modulus, which only a free circle action provides; and a compact Ricci-flat internal space, as in the family of supersymmetric parents obtained from Calabi--Yau compactifications, forces such a circle to be a direct factor up to discrete twists.

The companion paper~\cite{PartII} extends these results to complex potentials and shows they are non-trivially satisfied in weakly-coupled string theory. We classify the ways a Scherk--Schwarz compactification can develop a tachyon and explain what each type of instability means thermodynamically: (i) a winding tachyon, an instability of the canonical ensemble due to an exponential growth of the density of states; (ii) a parent tachyon, an instability of the parent vacuum that leads to oscillating real parts of $c_V$ and $s$ that violate the bounds; (iii) a massless scalar of the parent that becomes tachyonic, a positive-temperature, thermodynamic instability; (iv) a tachyonic radion, a gravitational instability in which a variation of the local temperature lowers the free energy; and (v) a tachyonic Wilson-line axion, a charge instability. We then assume that, in the absence of the first two types, the thermal state of the parent theory is described on scales much shorter than the Hubble scale by a microscopic thermal ensemble, which entails the positivity of the entropy, specific heat, and charge susceptibility. Under this assumption, axionic tachyons do not occur at trivial holonomy, and we show that, when the only tachyons are the radion and the massless scalars of the parent, the potential at higher loops can become complex while the inequalities continue to apply to its real part. We motivate the assumption by noting that the only known obstructions to a canonical ensemble are the ultraviolet and infrared spectrum of the parent theory, which correspond to the first two types, and that a violation would require the real part of $c_V$ to turn negative while that of $s$ is positive, i.e., a negative sound speed squared and hence a Jeans instability at all length scales. We verify all of this explicitly in the heterotic, type IIA, and type IIB strings through the Hagedorn transition, review examples of axion masses for trivial holonomy, and derive inequalities that mix compactifications with different twists.

Two directions seem worth pursuing. The first is methodological. General Swampland conjectures try to capture lessons that hold across the entire landscape, and they are correspondingly hard to prove and weak in their constants. Here we have used much more information, namely the microscopic structure of the Scherk--Schwarz compactification, the spin structure around the circle, the Einstein-frame dictionary, and the thermodynamics of the parent theory, and the conclusion is correspondingly stronger: sharp inequalities with explicit constants, valid in the interior of moduli space, and an instability theorem that holds even where the potential cannot be computed. The one-loop potential computed in Section~\ref{subsec:counterexample} shows that this strength is not available for arbitrary potentials. This suggests studying other well-understood corners of the landscape, such as orientifold, freely acting orbifold, and flux compactifications with known microscopic structure, with the aim of deriving corner-specific constraints that are sharper than the general conjectures. 

The second direction reverses the logic of this paper. We have used thermodynamics to constrain potentials. Conversely, one can use Swampland constraints on potentials to constrain the thermodynamics of quantum gravity theories. The identities of Section~\ref{sec:bounds} express the entropy, specific heat, and charge susceptibility of the parent thermal theory in terms of the potential and its derivatives, so any constraint on the potential of a Scherk--Schwarz compactification, from holography or the de Sitter, Trans-Planckian Censorship, or distance conjectures, translates into a constraint on the canonical and grand-canonical ensembles of the parent theory. Since the Swampland constraints are formulated for the full scalar field space rather than for the radion direction alone, extracting their thermodynamic content requires combining them with information about the other directions, and we leave this to future work. Turning the Scherk--Schwarz/thermodynamic correspondence around in this way may be its most useful application: it offers a rare bridge between the constraints that quantum gravity places on low-energy potentials and the thermodynamic properties of the same theories at finite temperature.

\section*{Acknowledgements}
This work is supported in part by the U.S. Department of Energy under grant number DE-FG02-91ER40671, by the Simons Foundation under grant number 654561,  and the support of Grant 63749 from the John Templeton Foundation. NP is also supported by the National Science Foundation Graduate Research Fellowship Program under Grant No. DGE-2444107. The opinions expressed in this publication are those of the author(s) and do not necessarily reflect the views of the John Templeton Foundation or the National Science Foundation.

LLMs have been used extensively as editorial assistants to improve the cohesion and presentation of the results and ensure correctness in part I and part II given their long combined lengths. LLMs were also used to carry out some of the concrete guided calculations. However, we can confidently state that the ideas, definitions, bounds on the potentials, exceptions to those bounds, generalizations and all conceptual points and novelties come from the authors.

\appendix
\section{Different effective potentials}
\label{app:potentials}

The word ``effective potential'' is used in the main text for several different objects, and the bounds apply to all of them, but for slightly different reasons and with a different strength. This appendix defines the objects, recalls the convexity theorem that constrains the exact one, and explains the sense in which the perturbative one is a good approximation to a different physical quantity. Then we explain why all of them can be computed in a flat background that does not solve the equations of motion, which is what allows the Scherk--Schwarz/thermodynamic correspondence to relate a Lorentzian potential to a thermal free-energy density.

\subsection{The non-perturbative 1PI effective potential and its convexity}
\label{app:nonperturbative}

Let $\varphi$ collectively denote the fields of a Euclidean theory on a spacetime of finite volume $\mathcal V_E$, and let $J$ be a constant source coupled to a scalar field $\phi$ among them. The generating functional of connected correlators and the 1PI effective action are
\begin{equation}
W[J]=\log\int\mathcal D\varphi\;\ee^{-S_E[\varphi]+J\int\dd^{D}x\,\phi},
\qquad
\Gamma[\phi_c]=\sup_J\Bigl[J\,\mathcal V_E\,\phi_c-W[J]\Bigr],
\label{eq:app-W-Gamma}
\end{equation}
where we have restricted both to constant sources and constant classical fields, which is all that is needed for a potential. The effective potential is
\begin{equation}
    V_{\rm eff}(\phi_c)=\Gamma[\phi_c]/\mathcal V_E.
\end{equation}
Differentiating twice with respect to the source,
\begin{equation}
\frac{\partial^2W}{\partial J^2}=\Bigl\langle\Bigl(\int\dd^Dx\,\phi-\Bigl\langle\int\dd^Dx\,\phi\Bigr\rangle\Bigr)^2\Bigr\rangle_J\geq0 ,
\label{eq:app-W-convex}
\end{equation}
because the Euclidean measure $\ee^{-S_E}$ is positive, so $W$ is a convex function of $J$. Since the Legendre--Fenchel transform of a convex function is convex, $\Gamma$ and $V_{\rm eff}$ are convex functions of $\phi_c$~\cite{Symanzik:1969ek,Iliopoulos:1974ur,Haymaker:1983ep,Fujimoto:1983ep,ORaifeartaigh:1986cep}. Positivity of the measure is the only input; reflection positivity is not needed for this statement.

Convexity has a well-known physical meaning~\cite{Weinberg:1987vp}. In a region where the naive (say, tree-level or perturbative) potential is not convex, the state of lowest energy with a prescribed spatial average $\langle\phi\rangle=\phi_c$ is not a homogeneous state but a mixture of two homogeneous phases separated by domain walls, whose energy density in infinite volume is the linear interpolation between the energy densities of the two phases. The exact $V_{\rm eff}$ is the convex hull of the potential of homogeneous states, and it is flat between the two phases. This is the Maxwell construction. The exact effective potential therefore never has a local maximum, and the information about the homogeneous metastable or unstable configurations in the non-convex region is not contained in it. It is contained instead in the perturbative object of the next subsection and its analytic continuation into the region where it is complex, which is studied in the companion paper~\cite{PartII}.

\subsection{The perturbative 1PI effective potential}
\label{app:perturbative}

The perturbative 1PI effective potential is the loop expansion of $\Gamma$ around a constant background,
\begin{align}
V_{\rm 1PI}(\phi_c)=V^{(0)}(\phi_c)&+\frac{\hbar}{2\,\mathcal V_E}\,\log\det S_E''[\phi_c]\nonumber\\
&+\hbar^2\,\bigl(\text{two-loop 1PI vacuum diagrams}\bigr)+\cdots ,
\label{eq:app-1PI-expansion}
\end{align}
in which $S_E''[\phi_c]$ is the fluctuation operator at the background, the propagators of all diagrams carry the background-dependent masses, and only 1PI vacuum diagrams are kept~\cite{Coleman:1973jx,Jackiw:1974cv}. In string theory, the analogous expansion is the genus expansion of the one-point functions, and the constant background is the closed-string background; the precise off-shell definition is provided by string field theory, as discussed in the companion paper~\cite{PartII}. At any finite order, the expansion \eqref{eq:app-1PI-expansion} is not convex in general: the Coleman--Weinberg potential can have local maxima and false minima, and it is precisely these features, invisible in the exact convex potential, that are relevant for metastability, inflation, and the fate of a homogeneous field displaced from its minimum. The perturbative potential should therefore not be thought of as an approximation to the exact $V_{\rm eff}$ in the non-convex region, but as an approximation to a different physical quantity: the energy density of the homogeneous state built around the background $\phi_c$ at the given order, which is a legitimate state as long as it is not tachyonic. In the language of Section~\ref{subsec:pfromnp}, the perturbative potential is the potential of the thermal ensemble over the perturbative Hilbert space of that state, and \eqref{eq:app-1PI-expansion} is its asymptotic expansion.

The determinant in \eqref{eq:app-1PI-expansion} involves the tree-level fluctuation operator $S_E''[\phi_c]$. For a non-tachyonic tree-level spectrum, the one-loop potential can be real even where its own curvature makes a field tachyonic. Let $G_{[n]}$ be the propagator obtained by resumming the 1PI two-point insertions through $n$ loops. If $G_{[n]}^{-1}$ has a negative eigenvalue over a range of Euclidean momenta, the Gaussian integral corresponding to closing this resummed propagator into a loop fails to converge. Analytic continuation of the resummed determinant gives an imaginary contribution to the potential, discussed in the companion paper~\cite{PartII}. Note that this imaginary contribution comes from resumming infinitely many loop contributions to the scalar potential. The associated decay rate per unit volume of the homogeneous state is $-2\imag V$~\cite{Weinberg:1987vp}.

Where the potential is real, the discussion of Section~\ref{subsec:pfromnp} shows that the perturbative potential is the logarithm of a positive thermal trace over the perturbative Hilbert space, so the inequalities hold for it, and strictly. They are statements about this function, and not about the individual terms of \eqref{eq:app-1PI-expansion} or its truncations, which are not in general logarithms of positive traces and need not obey them.

Two examples illustrate the difference between the perturbative potential and its truncations. At one loop, the massless fields contribute to $\VSS$ the Casimir term $-\beta aT^{d+1}$, for which both radion inequalities are strict, as computed in Section~\ref{sec:lowT}. At tree level, on the other hand, the potential is the dimensional reduction of the parent vacuum energy alone, and both radion inequalities are marginally violated. This is the statement that a classical vacuum energy carries neither entropy nor specific heat, and it is the reason why the bounds start to be informative only when the one-loop term, or more generally the temperature-dependent part of the free energy, is included.

The relation between the exact and the perturbative potential is illustrated by a familiar example in the companion paper~\cite{PartII}: for a scalar with a Mexican-hat tree-level potential, the perturbative expansion about the stable minimum, continued analytically, reconstructs the complex potential of the unstable region, including its imaginary part, whereas the exact potential is flat there.

\subsection{Off-shell backgrounds and the Wick rotation}
\label{app:offshell}

The potential $\VSS(\rho,\phi)$ is a function of constant backgrounds that, generically, are not solutions of the equations of motion. This is true already in the compactified theory: when the potential is nonzero, the flat geometry $\RR^{1,d-1}\times S^1_\beta$ does not solve the Einstein equations since vacuum energy curves spacetime, and a constant modulus $\phi$ that is not at an extremum of the potential is not a static solution either. In a quantum field theory, this causes no difficulty because the effective action is a functional of arbitrary field configurations, on shell or not, and its value at a constant configuration is computed by the path integral with the corresponding constant background: the potential is a function on the space of backgrounds, and the equations of motion are the statement that its gradient vanishes. 

The same is true in the gravitational theory, provided one has an off-shell definition of the effective action, and this is what the Euclidean path integral of Section~\ref{sec:thermal-ss} provides at the level of quantum field theory coupled to gravity, treated in the effective-theory sense with a cutoff below the Planck scale. In string theory, the worldsheet formulation only defines amplitudes around backgrounds that are conformal, i.e., on shell, and the one-loop vacuum amplitude around a Scherk--Schwarz background computes the potential at the on-shell point $V=0$, or more precisely its first nontrivial correction; going beyond that requires string field theory~\cite{Sen:2014dwa,Sen:2014pia,Sen:2024nfd}, which supplies the off-shell 1PI effective action whose genus expansion reproduces the loop expansion of $\VSS$ order by order. 

This is the precise sense in which the correspondence \eqref{eq:Veqbetaf} holds to all orders in the genus expansion, as discussed in the companion paper~\cite{PartII}. The construction requires a worldsheet theory around $\RR^{1,d}\times M$ to start from, and this is what delimits the class of string theories to which our results apply: compactifications on Calabi--Yau and other Ricci-flat manifolds have such a worldsheet theory, and string field theory extends it off shell, including, at present perturbatively, in the presence of fluxes. Backgrounds with a curved internal space, such as $AdS_5\times S^5$, have no worldsheet theory around $\RR^{1,4}\times S^5$, even in the absence of fluxes, and no potential defined around Minkowski space. The companion paper~\cite{PartII} discusses this distinction and its consequence that anti-de Sitter vacua of the KKLT type, obtained from a potential defined around Minkowski space, and of the Freund--Rubin type, which are not, stand on a different footing with respect to our arguments.

Given an off-shell definition, the Wick rotation is the following statement: the Scherk--Schwarz potential is a Lorentzian quantity, the energy density of the vacuum of the $d$-dimensional theory on $\RR^{1,d-1}$, as a function of the constant backgrounds $\rho$, $a^I$, and $\phi^i$. It is computed by the Euclidean path integral on $\RR^d\times S^1_\beta$, obtained by rotating the time direction of $\RR^{1,d-1}$, with the value $-\log Z/\mathcal V_E$ per unit Euclidean volume. The free-energy density $f$ of the parent theory at temperature $1/\beta$ is computed by the same Euclidean path integral, now with $S^1_\beta$ regarded as the Euclidean time direction and $\RR^d$ as space, with the value $-\log Z/(\beta\Vol)$. The two interpretations differ only in which direction is called Euclidean time, and both are legitimate as long as the Euclidean path integral is reflection positive with respect to reflections in both directions, which is the case for a Lorentz-invariant parent theory with the antiperiodic spin structure: the Euclidean action and the measure are invariant under rotations that exchange the two directions, and the fermion boundary condition around the circle is the thermal one. 

This is the same channel duality that underlies modular invariance in string theory and the open/closed duality of the cylinder amplitude, applied to the torus $S^1_\beta\times S^1_L$ in the limit $L\to\infty$ in which the second circle becomes the noncompact time of one channel and a noncompact spatial direction of the other. In the first interpretation, $\log Z=-\VSS\,\Vol$, where $\Vol$ is the volume of $\RR^d$, the Euclidean-time extent times the $(d{-}1)$-dimensional spatial volume of the lower-dimensional theory; in the second, $\log Z=-\beta f\,\Vol$, with the same $\Vol$ now the spatial volume of the parent theory. Equating the two gives $\VSS=\beta f$, which is \eqref{eq:Veqbetaf}. 

When the Euclidean path integral converges, so that the potential is real, the identity holds as stated. When it does not converge, some mode is tachyonic in one of the two channels. Then, the path integral has to be defined by analytic continuation, and the two channels are related by the continuation of a complex function. This is the subject of the companion paper~\cite{PartII}.

\section{Dimensional reduction and the normalization of the radion}
\label{app:reduction}

In this appendix, we derive the relations of Section~\ref{subsec:frames} in Planck units
in each dimension. 

Let $G_{MN}=M_{d+1}^2 g^{(d+1)}_{MN}$ be the metric in $(d+1)$-dimensional Planck units.
Setting the Kaluza--Klein vector to zero, we write
\begin{equation}
\dd s_G^2=\gamma_{\mu\nu}(x)\dd x^\mu\dd x^\nu+\bhat^2(x)\dd\theta^2,
\qquad \theta\sim\theta+1,\qquad \bhat=\beta M_{d+1},
\label{eq:app-metric}
\end{equation}
where $\gamma_{\mu\nu}=M_{d+1}^2\hat g_{\mu\nu}$ and $\hat g_{\mu\nu}$ is the induced
metric. Had we chosen a compact coordinate $y=L\theta$ and parametrize the metric in that direction as $g^{(d+1)}_{yy}=\ee^{2\sigma}$, only the
combination $\beta=L\ee^\sigma$ would enter the reduction. For \eqref{eq:app-metric}, we
have~\cite{Pope:KK}
\begin{equation}
\sqrt{-G}=\bhat\sqrt{-\gamma},\qquad
R[G]=R[\gamma]-2\bhat^{-1}\Box_\gamma\bhat .
\label{eq:app-ricci}
\end{equation}
The factor of $\bhat$ in the measure makes the second term a total derivative in the
action. Integrating over the circle and dropping the boundary term gives
\begin{equation}
S_{\rm EH}=\frac12\int\dd^{d+1}x\sqrt{-G}\,R[G]
=\frac12\int\dd^dx\sqrt{-\gamma}\,\bhat R[\gamma].
\label{eq:app-reduced-EH}
\end{equation}

We now look for the Einstein metric $g_{\mu\nu}=M_d^2\tilde g_{\mu\nu}$ in
$d$-dimensional Planck units. If $\gamma_{\mu\nu}=\ee^{2\omega}g_{\mu\nu}$, the
coefficient of $R[g]/2$ is $\bhat\ee^{(d-2)\omega}$. Setting it to one gives
\begin{equation}
\boxed{g_{\mu\nu}=\bhat^{2/(d-2)}\gamma_{\mu\nu},
\qquad M_d^2\tilde g_{\mu\nu}=(\beta M_{d+1}^{d-1})^{2/(d-2)}\hat g_{\mu\nu}}\,.
\label{eq:app-invariant-metric}
\end{equation}
Using $\omega=-\log\bhat/(d-2)$ in the Weyl transformation, we find
\begin{equation}
\sqrt{-\gamma}\,\bhat R[\gamma]=\sqrt{-g}\left[
R[g]+\frac{2(d-1)}{d-2}\Box_g\log\bhat
-\frac{d-1}{d-2}(\partial\log\bhat)^2\right].
\label{eq:app-weyl}
\end{equation}
Dropping the total derivative gives
\begin{equation}
S_{\rm EH}=\frac12\int\dd^dx\sqrt{-g}
\left[R[g]-\frac{d-1}{d-2}(\partial\log\bhat)^2\right].
\label{eq:app-sigma-kinetic}
\end{equation}
Choosing the radion to increase with the circumference and to vanish at
$\beta=M_{d+1}^{-1}$, we find
\begin{equation}
\rho=\frac{1}{\alpha_d}\log\bhat,\qquad
\beta=M_{d+1}^{-1}\ee^{\alpha_d\rho},\qquad
\alpha_d=\sqrt{\frac{d-2}{d-1}},\qquad c_d=\frac{2\alpha_d}{d-2}.
\label{eq:app-canonical}
\end{equation}
In terms of the canonically normalized radion $\rho$, the action takes the form
\begin{equation}
S_{\rm EH}=\frac12\int\dd^dx\sqrt{-g}\left[R[g]-(\partial\rho)^2\right].
\label{eq:app-rho-kinetic}
\end{equation}

\topic{The relation between the two Planck scales}
Substituting \eqref{eq:app-invariant-metric} and \eqref{eq:app-canonical} into
\eqref{eq:app-metric}, we find
\[
M_{d+1}^2\dd s_{d+1}^2
=\ee^{-c_d\rho}M_d^2\dd\tilde s_d^2+\ee^{2\alpha_d\rho}\dd\theta^2 .
\]
Consider a particle of mass $m$ with no momentum along the circle. Denoting its mass in
the lower-dimensional Einstein frame by $m_E$, we can write its worldline action as
\[
-\frac{m}{M_{d+1}}\int\dd\tau_\gamma
=-\frac{m}{M_{d+1}}\int\bhat^{-1/(d-2)}\dd\tau_g
=-\int\frac{m_E}{M_d}\dd\tau_g ,
\]
where $\tau_\gamma$ and $\tau_g$ are the proper times measured with $\gamma$ and $g$,
respectively. Thus, $m_E/M_d=\bhat^{-1/(d-2)}m/M_{d+1}$. Applying this conversion to the
higher-dimensional Planck scale itself, we find
\begin{equation}
\boxed{\frac{M_{d+1}^{(E)}}{M_d}
=\bhat^{-1/(d-2)}=\ee^{-c_d\rho/2}}\,.
\label{eq:app-planck}
\end{equation}
Here $M_{d+1}^{(E)}$ and $M_{d+1}$ are the same energy scale measured with $\tilde g$ and
$\hat g$, respectively. Similarly, if $\beta_E$ is the circumference in Einstein-frame
units, then $\beta_E M_{d+1}^{(E)}=\beta M_{d+1}=\bhat$. It follows from
\eqref{eq:app-planck} that
\[
M_d^{d-2}=\bhat\bigl(M_{d+1}^{(E)}\bigr)^{d-2}
=\beta_E\bigl(M_{d+1}^{(E)}\bigr)^{d-1}.
\]
This is precisely \eqref{eq:planck-relation} with all quantities expressed in the same
units. For example, if we choose $\tilde g=\hat g$ at some $\beta=\beta_0$, then
$M_d^{d-2}=\beta_0 M_{d+1}^{d-1}$. In this convention, \eqref{eq:app-invariant-metric} gives
$\hat g_{\mu\nu}=\ee^{-2\delta\sigma/(d-2)}\tilde g_{\mu\nu}$, where
$\delta\sigma=\log(\beta/\beta_0)$. Changing $\beta_0$ at fixed $\beta$ rescales $M_d$
and $M_{d+1}^{(E)}$ by the same factor, leaving \eqref{eq:app-planck} unchanged.

Similarly, writing $\that=T/M_{d+1}=\bhat^{-1}$ and $T_E=\beta_E^{-1}$, we find
\begin{equation}
\frac{T_E}{M_d}=\frac{T}{M_{d+1}}\frac{M_{d+1}^{(E)}}{M_d}
=\that^{\frac{d-1}{d-2}}=\ee^{-\sqrt{\frac{d-1}{d-2}}\,\rho}.
\label{eq:app-T}
\end{equation}
At large radius, the Kaluza--Klein spacing in units of $M_d$ is
$2\pi T_E/M_d=2\pi(M_{d+1}^{(E)}/M_d)^{d-1}$. Throughout the paper, we express all dimensionful quantities in the lower-dimensional Einstein frame unless otherwise stated, and therefore omit the superscript $E$.

\topic{The Scherk--Schwarz potential}
In writing $\VSS=\beta f$, we used the same noncompact volume on both sides. In their
own Planck units, the parent theory measures this volume with $\gamma$ and the reduced
theory with $g$. For constant fields, equating the two Euclidean actions gives
\begin{equation}
\sqrt{g}\,\cVSS=\sqrt{\gamma}\,\bhat\fhat
=\sqrt{g}\,\bhat^{-d/(d-2)}\bhat\fhat ,
\label{eq:app-potential-reduction}
\end{equation}
where $\fhat=f/M_{d+1}^{d+1}$ and $\cVSS=\VSS/M_d^d$ in the Einstein frame. Thus,
\begin{equation}
\boxed{\cVSS=\bhat^{-2/(d-2)}\fhat
=\that^{2/(d-2)}\fhat
=\ee^{-c_d\rho}\fhat(\ee^{-\alpha_d\rho},\phi)}\,.
\label{eq:app-VE}
\end{equation}
Since $s$ and $c_V$ have mass dimension $d$, \eqref{eq:app-planck} similarly gives
\begin{equation}
\cs=\shat\,\that^{d/(d-2)},\qquad
\ccV=\cVhat\,\that^{d/(d-2)}.
\label{eq:app-thermal-weights}
\end{equation}

\renewcommand{\bibfont}{\small}
\bibliographystyle{unsrtnat}
\bibliography{references}

\end{document}